\documentclass[aps,pre,amsmath,amssymb,superscriptaddress,showpacs,showkeys]{revtex4-2}

\usepackage{graphicx}
\usepackage{dcolumn}
\usepackage{enumitem}
\usepackage{bm}
\usepackage{CJKutf8}
\usepackage{amsmath}
\usepackage{amssymb}
\usepackage{xcolor}
\usepackage{tikz}
\usepackage{tikz-cd}

\makeatother

\begin{document}



\title{Solvent evaporation into a vapor--carrier-gas mixture: a thermodynamically consistent diffuse-interface framework and evaporation regimes}


\author{Min Gao}
\affiliation{School of General Studies, Guangzhou College of Technology and Business, 5 Guangming Road, Guangzhou, Guangdong 510850, China}



\author{Xinpeng Xu}\thanks{Corresponding author}
\email{xu.xinpeng@gtiit.edu.cn}
\affiliation{Department of Physics and MATEC Key Lab, Guangdong Technion - Israel Institute of Technology, 241 Daxue Road, Shantou, Guangdong 515063, China}
\affiliation{Technion – Israel Institute of Technology, Haifa 3200003, Israel}


\date{\today}
\begin{abstract}
We develop a thermodynamically consistent diffuse-interface framework for isothermal evaporation of a pure liquid into a mixture of its vapor and an inert carrier gas. Using Onsager's variational principle, we derive equations coupling quasi-incompressible two-phase flow, vapor transport (including Stefan flow), and finite-rate interfacial mass transfer. Sharp-interface analysis recovers the interfacial mass balances and the Stefan relation. An independent two-sided sharp-interface model incorporates Hertz--Knudsen-type kinetics and the Kelvin effect. For slow evaporation with dilute vapor and negligible forced and buoyancy-driven gas convection, we identify four limiting evaporation regimes. The Damk\"ohler number compares gas diffusion and interfacial kinetic resistances, while the Kelvin number compares the contributions of curvature and ambient undersaturation to the chemical potential difference. For cylindrical droplets, we derive the four corresponding shrinkage laws, retaining a prescribed linear curvature correction and the logarithmic diffusion resistance of a finite gas domain. The squared radius decreases linearly with time when curvature drives evaporation and interfacial kinetics controls the rate. Diffusion-limited evaporation driven by ambient undersaturation yields a similar law with a logarithmic correction. An apparent squared-radius law alone therefore cannot identify the rate-controlling mechanism. Gas diffusion resistance per unit interfacial area increases as a planar film recedes but decreases as a sufficiently small cylindrical droplet shrinks. At a high liquid-to-gas density ratio, simulations of both geometries reproduce the main trends in evaporation flux and interface recession predicted by the quasi-steady sharp-interface model.
\end{abstract}


\maketitle 


\section{Introduction}\label{sec:intro}

Evaporation of a volatile liquid couples interfacial phase change to mass and momentum transport in both the liquid and the surrounding gas. It underpins coating, inkjet printing, and the solution processing of functional materials~\cite{Derby2010,ZhouDoi2017,DingEtAl2024Inkjet}. The rate and spatial distribution of solvent loss influence internal flow and the redistribution of particles, polymers, and other solutes, thereby shaping deposited patterns and microstructure~\cite{Larson2014}. In a drying colloidal suspension, nanoparticles accumulating at the liquid--gas interface can in turn reduce the local evaporation rate~\cite{QinFei2023}. Predicting these outcomes requires an understanding of how phase change, bulk transport, interface geometry, and ambient conditions act together~\cite{BrutinStarov2018,WilsonDAmbrosio2023}.

For a pure liquid evaporating into its vapor and an inert carrier gas, solvent must cross the interface and then be transported through the gas. Competition between finite-rate interfacial transfer, commonly described by a Hertz--Knudsen-type relation~\cite{Persad2016HK}, and gas-phase transport determines which process limits the evaporation rate. The inert carrier gas cannot cross the liquid--gas interface: its zero normal flux relative to the moving interface couples vapor diffusion to gas motion (Stefan flow), even without imposed convection~\cite{Stefan1873,Sugimoto2021}. The widely studied diffusion-limited evaporation regime assumes negligible interfacial resistance and local interfacial equilibrium. Finite interfacial resistance can instead substantially modify the evaporation rate and its spatial distribution~\cite{Hartmann2023Gap,LiZhaoQian2026}. For sufficiently small spherical droplets evaporating into air, the vapor adjacent to the interface can be appreciably undersaturated~\cite{Benilov2023Maxwell}

Ambient undersaturation and interfacial curvature determine the thermodynamic driving force for evaporation. Relative to a planar interface, the Kelvin effect raises the equilibrium vapor chemical potential above a convex liquid surface and lowers it above a concave one~\cite{Thomson1871}. Curvature can therefore matter even for a small absolute shift when the ambient vapor is close to saturation. The interface geometry and the location of the external vapor reservoir also determine the gas-transport resistance. As a droplet shrinks, both this resistance and the curvature-dependent driving can evolve.
Sharp-interface models impose mass, stress, and kinetic conditions directly at the liquid--gas interface. Their numerical implementation must represent the evolving geometry and impose the interfacial conditions consistently. Diffuse-interface methods instead represent the interface through a continuous field~\cite{Anderson1998,Lowengrub1998}. Here we examine planar films and suspended cylindrical droplets, for which phase change and vapor transport can be compared with independent reference solutions.
  
In one class of thermodynamic diffuse-interface models, density serves as the phase field and an equation of state describes liquid--vapor coexistence. Examples include dynamic van der Waals theory~\cite{Onuki2007} and formulations based on the Peng--Robinson equation of state~\cite{KouSun2018PR}. Such formulations couple phase change to hydrodynamics and boundary thermodynamics~\cite{XuLiuQian2012}, and have been applied to thermal transport, Leidenfrost phenomena, and boiling~\cite{XuQian2012Thermal,XuQian2013Leidenfrost,XuQian2014Boiling}. A recent review surveys continuum, lattice Boltzmann, and molecular dynamics approaches to thermally driven boiling and condensation~\cite{AbuFarah2026PhaseChange}.
Evaporation into air additionally requires a separately conserved carrier species. Far from criticality, the large liquid-to-gas density contrast and the coupling between bulk thermodynamics and interfacial properties pose considerable numerical challenges. In particular, introducing a computationally accessible interface thickness requires careful preservation of phase coexistence, surface tension, and the balance between non-ideal pressure and 
capillary stresses~\cite{XuQian2012Thermal,LiLuoLi2012Forcing,Guo2021WellBalanced}. 
Another approach evolves a phase-field parameter together with a separate vapor-concentration field and transfers mass through interfacial source terms. The local evaporation flux may be determined from vapor transport subject to
interfacial equilibrium, or from a finite-rate law relating phase change to departures from equilibrium. Such models can include evaporation-induced gas motion~\cite{Safari2014,Sugimoto2021}, and finite-rate formulations with sharp-interface analyses are available~\cite{Ghosh2025Evaporation}. Lattice Boltzmann studies have also examined interfacial heat and mass transfer~\cite{ChenZhan2026} and the effect of contact-angle hysteresis on particle deposition during droplet evaporation~\cite{QinFei2026}. Studies of porous media cover non-isothermal evaporation in micropores~\cite{Qin2019MicroPores} and isothermal evaporation into a mixture of vapor and a noncondensable gas~\cite{FeiQin2023Isothermal}.  
Thermodynamically consistent descriptions with an additional gas species~\cite{FabrizioGrandiMolari2016,Benilov2023WaterAir} and variational models of coupled phase-change and vapor-diffusion resistances~\cite{Hartmann2023Gap,LiZhaoQian2026} provide related approaches to evaporation and transport.
Quantitative use of these models requires a physical interpretation of their transfer and relaxation parameters. In particular, curvature-dependent phase change must be distinguished from interface motion caused by auxiliary phase-field relaxation, which restores the diffuse profile. The challenge addressed here is to make this distinction explicit within a coupled description of phase change, vapor transport, and two-phase flow.

We consider a pure Newtonian liquid with a clean interface, dilute vapor, and an insoluble inert carrier gas. Intrinsic phase densities and bulk transport properties are constant, and temperature is prescribed and uniform. This approximation requires sufficient heat supply to keep the cooling-induced change in equilibrium vapor concentration small compared with the concentration difference driving evaporation. Temperature variations along the interface must also produce negligible thermal Marangoni flow~\cite{Dunn2009Thermal,Ristenpart2007,Diddens2017JFM}. A laterally uniform thin film on a temperature-controlled substrate with low thermal resistance provides a concrete example. The suspended-drop calculations are prescribed-temperature benchmarks; applying them to physical droplets requires a separate assessment of heat supply. 
Within this setting, we use Onsager's variational principle~\cite{Doi2011,WangQianXu2021OVP} to construct a common free-energy and dissipation description of two-phase flow, capillarity, vapor transport, and finite-rate phase change, building on variational treatments of film dynamics and boundary processes~\cite{XuThieleQian2015,XuQian2017Boundary}. By adopting the liquid volume fraction rather than density as the phase field, we can independently prescribe the bulk phase densities, surface tension, and diffuse-interface thickness. The evaporation flux is determined self-consistently by the local thermodynamic driving force and the evolving phase and vapor fields, without 
prescribing the vapor concentration at a particular selected interfacial contour. In the continuum constituent balances, the same evaporation flux governs liquid mass loss, vapor production, and the associated volume expansion that gives rise to Stefan flow.

We relate the constitutive parameters to interfacial transfer and curvature driving, and distinguish three levels of description: the full variational continuum model, the reduced concentration-based equations used in the computations, and an independent two-sided sharp-interface (SI) comparison model. Integrated constituent balances connect the diffuse source to the Stefan conditions under stated matching assumptions for regular vapor fields, vanishing outer relative phase fluxes, and negligible tangential phase transport within the diffuse-interface layer. Surface-energy convergence does not by itself establish the full viscous or dissipative SI limit. The comparisons below use the same prescribed phase-change law in the DI and SI transport problems.
A systematic dimensional analysis organizes the relevant transport and relaxation timescales. For slow evaporation with dilute vapor and negligible imposed or buoyancy-driven gas convection, two dimensionless numbers describe the leading regime structure: (i) the Damk\"ohler number $\mathrm{Da}=\tau_{\mathrm{diff}}/\tau_{\mathrm{pc}}$, where
$\tau_{\mathrm{diff}}$ and $\tau_{\mathrm{pc}}$ are the gas-phase diffusion and interfacial exchange timescales for the same planar reference domain; and (ii) the Kelvin number $\mathrm{Ke}$, which compares the curvature-induced shift in equilibrium vapor chemical potential with the deficit imposed by ambient undersaturation. For convex interfaces in an undersaturated environment, these comparisons distinguish four limiting evaporation regimes: interfacial or diffusive rate control, each combined with ambient- or curvature-dominated driving. The
$(\mathrm{Da},\mathrm{Ke})$ map separates these two physical competitions and identifies conditions for geometry-dependent crossovers during evaporation. 
The question addressed by the retained benchmarks is how interfacial resistance, gas-transport geometry, and curvature-dependent driving can be distinguished using evaporation flux, interfacial vapor fraction, and interface recession together. Planar-film and suspended cylindrical-drop calculations are compared with quasi-steady SI predictions. The analysis retains the logarithmic gas resistance of the cylindrical geometry and derives the four limiting recession laws. The finite-parameter numerical tests assess the implemented linear phase-change law; they do not establish general accuracy of weak liquid-flow fields. Wetting and contact-line transport are reserved for the outlook.

The remainder of the paper is organized as follows. Section~\ref{Sec:DI} presents the diffuse-interface formulation, nondimensionalization, and numerical method. Section~\ref{Sec:SharpLimit} develops the interfacial-balance analysis and evaporation regime map. Section~\ref{Sec:Benchmark} presents the planar and cylindrical benchmarks. Section~\ref{sec:summary} summarizes the results, limitations, and outlook. Appendix~\ref{Sec:App-SI} states the sharp-interface comparison model, and Appendix~\ref{Sec:EvaporationRegimes1D} derives the quasi-steady reference solutions.
 
\begin{figure}[h]
\centering
\includegraphics[width= \textwidth]{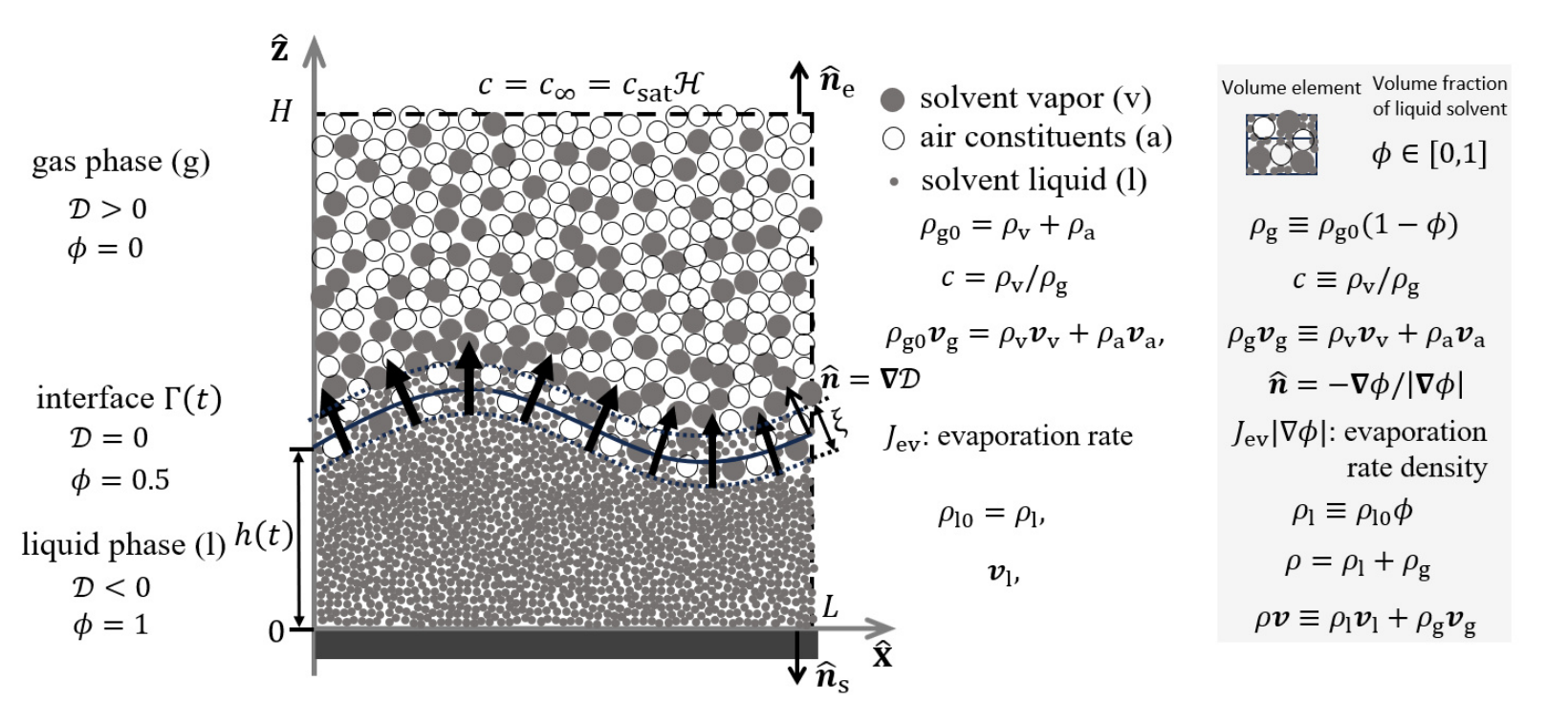}
\caption{Schematic illustration of the evaporation of a pure-solvent liquid into a binary gas mixture composed of solvent vapor and inert carrier air. The two chemical species form three phase constituents: liquid solvent, solvent vapor, and the carrier air. Solvent crosses the moving interface, whereas the carrier air has zero normal flux relative to it. The resulting gas motion is the Stefan flow. 
In the two-phase, three-constituent system, the partial mass densities and velocities of the liquid solvent, solvent vapor, and carrier air are denoted by $(\rho_{\mathrm l},\boldsymbol v_{\mathrm l})$, $(\rho_{\mathrm v},\boldsymbol v_{\mathrm v})$, and $(\rho_{\mathrm a},\boldsymbol v_{\mathrm a})$, respectively. The ambient vapor fraction is $c_\infty=c_{\mathrm{sat}}\mathcal H$, prescribed by the ambient relative humidity $0\leqslant \mathcal{H} \leqslant 1$, and the interfacial mass flux is closed by a kinetic law (finite $k_{\mathrm{ev}}$) together with species conservation in the gas. 
$\kappa=\nabla\cdot\hat{\boldsymbol n}$ is twice the mean curvature, with $\hat{\boldsymbol n}$ pointing from liquid to gas. For small interfacial slopes, $\kappa\approx-\nabla_\parallel^2h$. The interface velocity is decomposed as $\boldsymbol v_{\mathrm{int}} =V_{\mathrm{int}}\hat{\boldsymbol n}+\boldsymbol v_{\mathrm{int},\tau}$, where $V_{\mathrm{int}}$ is the normal speed and $\boldsymbol v_{\mathrm{int},\tau}$ is the tangential velocity.
The phase field $\phi$ gives the local liquid volume fraction, and $J_{\mathrm{ev}}|\nabla\phi|$ distributes phase change through the diffuse interface. Note that the circles are schematic representations of the constituents and are not drawn to molecular scale.} 
\label{Fig:Schematic}
\end{figure}  

\section{Diffuse-interface (DI) formulation and numerical method}\label{Sec:DI}

We consider a pure (one-component) Newtonian liquid evaporating into a binary gas mixture of its vapor and an inert carrier air, as illustrated in Fig.~\ref{Fig:Schematic} for a liquid film on a solid substrate. Although the system contains only two chemical species, we distinguish three constituents: liquid solvent (l), solvent vapor (v), and inert
carrier air (a). Their partial mass densities (mass per unit mixture volume) and velocities are denoted by 
$(\rho_{\mathrm l},\boldsymbol v_{\mathrm l})$,
$(\rho_{\mathrm v},\boldsymbol v_{\mathrm v})$, and
$(\rho_{\mathrm a},\boldsymbol v_{\mathrm a})$, respectively. We adopt the following physical assumptions throughout this work.

\emph{(i) Phase composition and interfacial properties.}
The liquid consists of pure solvent, while the gas phase is a binary mixture of solvent vapor and an inert carrier air gas. The carrier gas is assumed to be insoluble in the liquid, and no chemical reactions 
are considered. Phase change transfers solvent between the liquid  and vapor constituents, while the liquid--gas interface is impermeable to the carrier gas. The interface is assumed to be clean, with a constant surface tension $\gamma$.

\emph{(ii) Constant intrinsic densities and material properties.}
The intrinsic mass densities of the bulk liquid and gas phases are denoted by $\rho_{\mathrm{l0}}$ and $\rho_{\mathrm{g0}}$, respectively, and are assumed constant. This approximation neglects density variations due to pressure and gas composition, which are small under the low-Mach-number and dilute-vapor conditions considered 
here, with pressure variations much smaller than the atmospheric reference pressure $p_{\mathrm{atm}}$. For simplicity, we assume that the solvent and carrier molecules have the same molecular mass $m$ and share a constant molecular volume $\nu_{\mathrm g}=m/\rho_{\mathrm{g0}}$ in the gas phase, whereas the solvent molecules in the liquid phase have a constant molecular volume $\nu_{\mathrm l}=m/\rho_{\mathrm{l0}}$. 
Under these assumptions, the vapor mass and mole fractions coincide. For mixtures of species with unequal molecular masses, these two fractions must be distinguished even when gas-density variations are negligible. The dynamic viscosities of the liquid and gas phases, $\eta_{\mathrm l}$ and $\eta_{\mathrm g}$, respectively, and the diffusivity of solvent vapor in the gas phase, $D_{\mathrm v}$, are also assumed to be constant.

\emph{(iii) Isothermal approximation.}
The temperature is prescribed as a spatially uniform and constant value $T$. Evaporation consumes latent heat; insufficient heat supply cools the liquid--gas interface, reducing its equilibrium vapor concentration, while nonuniform interfacial cooling can induce thermal Marangoni flow. For water evaporating from a heated conical funnel, Duan and Ward~\cite{DuanWard2009Flux} found that the local evaporation flux increased from the center of the interface to the rim. The isothermal approximation is appropriate when (a) heat supply from the surroundings limits evaporative cooling such that the resulting shift in equilibrium vapor concentration is small compared with the concentration difference driving evaporation, and (b) temperature gradients along the interface generate negligible thermal Marangoni stresses~\cite{Dunn2009Thermal,Ristenpart2007}. Rapid thermal diffusion facilitates heat redistribution but does not by itself guarantee isothermal conditions. 
A favorable setting is a laterally uniform liquid film on a temperature-controlled substrate with low thermal resistance. Conduction across a film of thickness $h$ supplies the latent-heat flux with a temperature drop $\Delta T_{\mathrm i}\sim L_{\mathrm v}J_{\mathrm{ev}}h/\lambda_{\mathrm l}$, where $L_{\mathrm v}$ is latent heat per unit mass and $\lambda_{\mathrm l}$ is the liquid thermal conductivity. A sufficient consistency condition is $|\partial_T c_{\mathrm{sat}}|\Delta T_{\mathrm i}\ll c_{\mathrm{sat}}-c_\infty$. Planar symmetry also excludes tangential temperature gradients and thermal Marangoni stresses. Prescribed-temperature suspended-drop benchmarks require a separate heat-supply assessment before application to a physical droplet.

\subsection{Conservation laws and variational formulation}
\label{Sec:DI-Dyn}

We develop a quasi-incompressible diffuse-interface (DI) model~\cite{Lowengrub1998} for simulating the evaporation of liquid films and droplets into air. Following Onsager's variational principle (OVP)~\cite{Doi2011,WangQianXu2021OVP} and the procedure described in Ref.~\cite{Xu2026DDM}, we first specify the state variables, their balance
laws, and the independent rate variables. We then construct the free energy and dissipation functionals and derive the constitutive relations by minimizing the constrained Rayleighian.

\emph{(i) State variables and conservation laws.}
In a fixed computational domain $\Omega$, we introduce the phase field $\phi(\boldsymbol r,t)$ as the local liquid volume fraction (see Fig.~\ref{Fig:Schematic}), where $\boldsymbol r$ denotes position and $t$ denotes time. The bulk values are $\phi=1$ in the liquid and $\phi=0$ in the gas. Under the assumptions of constant intrinsic phase densities $\rho_{\mathrm{l0}}$ and $\rho_{\mathrm{g0}}$, the partial mass densities, measured per unit mixture volume, are
\begin{equation}\label{eq:Diffuse-rholg}
\rho_{\mathrm l}=\rho_{\mathrm{l0}}\phi,\qquad
\rho_{\mathrm g}=\rho_{\mathrm v}+\rho_{\mathrm a}
=\rho_{\mathrm{g0}}(1-\phi),
\end{equation}
and the total mass density is
\begin{equation}\label{eq:Diffuse-rho}
\rho(\phi)=\rho_{\mathrm l}+\rho_{\mathrm g}
=\rho_{\mathrm{l0}}\phi+\rho_{\mathrm{g0}}(1-\phi).
\end{equation}
The gas composition is described by the vapor mass fraction $c=\rho_{\mathrm v}/\rho_{\mathrm g}$, so that the vapor and carrier mass densities are
$\rho_{\mathrm v}=\rho_{\mathrm{g0}}c(1-\phi)$ and
$\rho_{\mathrm a}=\rho_{\mathrm{g0}}(1-c)(1-\phi)$, respectively. 
For the variational construction, we define the vapor-content variable $q\equiv c(1-\phi)=\rho_{\mathrm v}/\rho_{\mathrm{g0}}$ and take $(\phi,q)$ as the independent thermodynamic fields.
The gas composition $c=q/(1-\phi)$ has physical meaning only where gas is present. The admissible states satisfy $0\leq\phi\leq1$ and $0\leq q\leq1-\phi$; the gas thermodynamics introduced below is specified in the dilute-vapor limit.

The constituent mass balances are given by
\begin{equation}\label{Eq:DI-rhoit}
\partial_t \rho_{\mathrm{l}} + \nabla \cdot \left(\rho_{\mathrm{l}} \boldsymbol{v}_{\mathrm{l}} \right)=-J_{\mathrm{ev}}\delta_\epsilon, \quad
\partial_t \rho_{\mathrm{v}} + \nabla \cdot \left(\rho_{\mathrm{v}} \boldsymbol{v}_{\mathrm{v}} \right)=J_{\mathrm{ev}}\delta_\epsilon, \quad
\partial_t \rho_{\mathrm{a}}+ \nabla \cdot \left(\rho_{\mathrm{a}} \boldsymbol{v}_{\mathrm{a}} \right)=0.
\end{equation} 
Here, $J_{\mathrm{ev}}\delta_\epsilon$ is the mass-transfer rate per unit volume. $J_{\mathrm{ev}}(\boldsymbol r,t)$ denotes the local phase-change mass flux per unit interfacial area, represented as a field in the diffuse layer. The same symbol $J_{\mathrm{ev}}$ is used for the diffuse-interface representation and its sharp-interface value; the spatial arguments distinguish them, with the relation specified in Eq.~\eqref{Eq:SharpLimit-IntegratedSource}. It is positive for evaporation and has units $\mathrm{kg\,m^{-2}\,s^{-1}}$. $\delta_\epsilon=|\nabla\phi|$ is the regularized surface delta function, with units $\mathrm{m^{-1}}$, and it localizes phase change to the diffuse interface~\cite{Xu2026DDM}.  
The opposite source terms in Eq.~\eqref{Eq:DI-rhoit} transfer solvent between liquid and vapor without changing its total mass; the carrier has no phase-change source. 
 
For convenience, we rewrite Eq.~\eqref{Eq:DI-rhoit} in terms of the total density $\rho$, the phase field $\phi$, and the vapor-content variable $q=\rho_{\mathrm v}/\rho_{\mathrm{g0}}$ as
\begin{subequations}\label{Eq:DI-rhoit2}
\begin{equation}\label{Eq:DI-rhoit2-rhot}
\partial_t \rho+\nabla \cdot(\rho \boldsymbol{v})=0,
\end{equation}
\begin{equation}\label{Eq:DI-rhoit2-phit}
\partial_t \phi+\nabla \cdot\left(\phi \boldsymbol{v}\right)=-\nabla\cdot \boldsymbol{j}_\phi-\frac{J_{\mathrm{ev}}}{\rho_{\mathrm{l0}}}
\delta_\epsilon,
\end{equation}
\begin{equation}\label{Eq:DI-rhoit2-ct}
\partial_t q + \nabla \cdot (q \boldsymbol{v})=-\nabla \cdot [(1-\phi)\boldsymbol{j}_{\mathrm{c}}]+\frac{J_{\mathrm{ev}}}{\rho_{\mathrm{g0}}}
\delta_\epsilon,
\end{equation}
\end{subequations} 
where the mass-averaged velocities of the liquid-gas mixture and the vapor-carrier gas, together with the relative transport fluxes, are defined by 
\begin{equation}\label{Eq:DI-rhovavg}
\rho \boldsymbol{v} \equiv \rho_{\mathrm l} \boldsymbol{v}_{\mathrm{l}} +\rho_{\mathrm{g}} \boldsymbol{v}_{\mathrm{g}}, \quad
\rho_{\mathrm{g}} \boldsymbol{v}_{\mathrm{g}}\equiv \rho_{\mathrm{v}} \boldsymbol{v}_{\mathrm{v}} +\rho_{\mathrm{a}} \boldsymbol{v}_{\mathrm{a}}, \quad
\boldsymbol{j}_\phi \equiv \phi(\boldsymbol{v}_{\mathrm{l}}-\boldsymbol{v}), \quad
\boldsymbol{j}_{\mathrm{c}} \equiv c(\boldsymbol{v}_{\mathrm{v}}-\boldsymbol{v}).
\end{equation}
Both $\boldsymbol j_\phi$ and $\boldsymbol j_{\mathrm c}$ have units of velocity. Their corresponding diffusive mass fluxes relative to $\boldsymbol v$ are $\rho_{\mathrm{l0}}\boldsymbol j_\phi$ and
$\rho_{\mathrm{g0}}(1-\phi)\boldsymbol j_{\mathrm c}$. In the bulk gas, $\boldsymbol v=\boldsymbol v_{\mathrm g}$, so $\boldsymbol j_{\mathrm c}$ reduces to the vapor-fraction diffusion
flux relative to the gas mass-averaged velocity.
The flux $\boldsymbol j_\phi$ describes transport of the liquid constituent relative to the mixture motion, whereas $J_{\mathrm{ev}}$ describes its conversion into vapor.  

Combining $\rho=\rho(\phi)$ in Eq.~\eqref{eq:Diffuse-rho} with the total and liquid mass balances, Eqs.~\eqref{Eq:DI-rhoit2-rhot} and~\eqref{Eq:DI-rhoit2-phit}, gives
\begin{equation}\label{Eq:DI-divv}
\nabla \cdot \boldsymbol{v}
=-\frac{1}{\rho}\frac{d\rho}{dt}
= \alpha_\rho \left(\nabla \cdot \boldsymbol{j}_\phi+\frac{J_{\mathrm{ev}}}{\rho_{\mathrm{l0}}}
\delta_\epsilon\right).
\end{equation}
Here $d/dt=\partial_t+\boldsymbol v\cdot\nabla$ is the material derivative, and  $\alpha_\rho\equiv\rho_{\mathrm{l0}}/\rho_{\mathrm{g0}}-1$ is the density-contrast parameter.  
This volume-fraction description is quasi-incompressible: the intrinsic phase densities remain constant, while phase change and relative phase transport can generate a nonzero divergence of
the mixture velocity. For the overdamped OVP construction, we choose $(\boldsymbol v,\boldsymbol j_\phi,\boldsymbol j_{\mathrm c}, J_{\mathrm{ev}})$ as the independent rate variables, subject to
Eq.~\eqref{Eq:DI-divv}. The balance laws then determine $\partial_t\phi$ and $\partial_t q$.

\emph{(ii) Free energy and thermodynamic forces.}
The free energy contains gas mixing, a double-well contribution separating
the two phases, and a gradient contribution penalizing interfacial
inhomogeneity:
\begin{equation}\label{Eq:DI-F}
\mathcal{F}\left[\phi (\boldsymbol{r}), q(\boldsymbol{r})\right]
=\int_\Omega \left[(1-\phi)f_{\mathrm{g}}(c)+ f(\phi) +\frac{K}{2}\left| \nabla \phi \right|^2\right]dV.
\end{equation}
Here, $c=q/(1-\phi)$ is meaningful only where gas is present ($\phi \neq 1$), $K$ is the interfacial stiffness with units $\mathrm{J\,m^{-1}}$, and the double-well potential takes the form of $f(\phi)=\frac{a}{4}\phi^2(\phi-1)^2$ with $a$ being an energy-density constant. 
The gas free energy density $f_{\mathrm{g}}(c)$ is $f_{\mathrm{g}}(c)=k_{\mathrm B}T \nu_{\mathrm{g}}^{-1}\left[c\ln (c/c_{\mathrm{sat}})-(c-c_{\mathrm{sat}})\right]$,  where $k_{\mathrm{B}}$ is the Boltzmann constant. It is the dilute-vapor approximation to an ideal binary mixture, referenced to planar saturation state at the atmospheric condition of absolute temperature $T$ and pressure $p_{\mathrm{atm}}$~\cite{atkins2018physical}. With the equal molecular masses ($m$) assumed above, the reference saturation fraction of solvent at the atmospheric condition is
$c_{\mathrm{sat}}=p_{\mathrm{sat}}(T)/p_{\mathrm{atm}}$ and the constant molecule volume in the gas phase is
$\nu_{\mathrm g}\equiv {m}/{\rho_{\mathrm g0}}=k_{\mathrm B}T/p_{\mathrm{atm}}$, where
$p_{\mathrm{sat}}(T)$ is the saturation partial pressure of solvent vapor in the gas phase. This approximation assumes $c,c_{\mathrm{sat}}\ll1$ and neglects higher-order carrier-mixing contributions.

For a planar interface at saturation, free-energy minimization gives
\begin{equation}\label{Eq:DI-Profile}
\phi_0(\mathcal D)=\frac12
 \left[1-\tanh\!\left(\frac{\mathcal D}{2\sqrt2\,\epsilon}\right)\right],
\qquad
\epsilon=\sqrt{K/a},\qquad
\gamma=\frac{\sqrt2\,a\epsilon}{12},
\end{equation}
where $\mathcal D$ is the signed normal distance from the $\phi=1/2$ surface, positive toward the gas.
We use $\xi=5\epsilon$ as a characteristic interface thickness; the profile has exponentially decaying tails. Its normalization,
$\int_{-\infty}^{\infty}|\partial_{\mathcal D}\phi_0|\,d\mathcal D=1$,
justifies using $\delta_\epsilon=|\nabla\phi|$ to localize interfacial
mass transfer. A prescribed surface tension $\gamma$ and profile scale $\epsilon$ correspond to $a=6\sqrt2\,\gamma/\epsilon$ and
$K=6\sqrt2\,\gamma\epsilon$.

To identify the forces conjugate to the rate variables, we substitute the balances~\eqref{Eq:DI-rhoit2} into the free-energy rate and integrate by parts:
\begin{equation}\label{Eq:DI-Fdot}
\dot{\mathcal F}=\int_\Omega\Bigg\{
 (\phi\nabla\hat\mu_\phi+\nabla\Pi_{\mathrm c})\cdot\boldsymbol v
 +\nabla(\hat\mu_\phi+\Pi_{\mathrm c})\cdot\boldsymbol j_\phi
 +(1-\phi)\nabla\mu_{\mathrm c}\cdot\boldsymbol j_{\mathrm c}
 +J_{\mathrm{ev}}\delta_\epsilon
 \left[\frac{\mu_{\mathrm c}}{\rho_{\mathrm{g0}}}
       -\frac{\hat\mu_\phi+\Pi_{\mathrm c}}{\rho_{\mathrm{l0}}}\right]
 \Bigg\}dV +\mathcal B_{\mathcal F}.
\end{equation}
Here $\mathcal B_{\mathcal F}$ collects the boundary contributions. Its contribution from a stationary no-slip wall vanishes when $\hat{\boldsymbol n}_{\mathrm s}\cdot\nabla\phi=0$ and the normal relative phase and vapor fluxes vanish. Open boundaries generally contribute a free-energy flux and must be treated with their imposed reservoir conditions. Equation~\eqref{Eq:DI-Fdot} identifies the bulk forces conjugate to flow, relative phase transport, vapor diffusion, and phase change.
The generalized chemical potential $\hat\mu_\phi=f'(\phi)-K\nabla^2\phi$ and the chemical potential of solvent vapor $\mu_{\mathrm c}=f'_{\mathrm{g}}(c)=k_{\mathrm B}T \nu_{\mathrm{g}}^{-1}\ln(c/c_{\mathrm{sat}})$ have units of energy per volume; division by the corresponding intrinsic density gives a specific-energy contribution. The excess osmotic pressure of solvent vapor $\Pi_{\mathrm c}=-f_{\mathrm{g}}+\mu_{\mathrm{c}}c=k_{\mathrm B}T \nu_{\mathrm{g}}^{-1}(c-c_{\mathrm{sat}})$ arises because varying $\phi$ at fixed vapor content $q$ changes the available gas volume and hence its composition. It satisfies $\nabla\Pi_{\mathrm c}=c\nabla\mu_{\mathrm c}$.

\emph{(iii) Dissipation functional.}
We include dissipation from viscous flow, relative phase transport,
vapor diffusion, and interfacial phase change. Neglecting dissipative
cross-couplings between the chosen fluxes, we take
\begin{equation}\label{Eq:DI-Phi} 
\Phi[\boldsymbol{v},\boldsymbol{j}_{\mathrm{\phi}},\boldsymbol{j}_{\mathrm{c}},J_{\mathrm {ev}}]=\int_\Omega\Bigg[
 \frac{\eta(\phi)}4
  \left|\nabla\boldsymbol v+\nabla\boldsymbol v^{\mathrm T}\right|^2
 +\frac{|\boldsymbol j_\phi|^2}{2M(\phi)}+\frac{k_{\mathrm B}T(1-\phi)}{2D_{\mathrm{v}}\nu_{\mathrm g}c}                  |\boldsymbol j_{\mathrm c}|^2
 +\frac{J_{\mathrm{ev}}^2\delta_\epsilon}{2M_{\mathrm{ev}}\rho_{\mathrm{l0}}}
\Bigg]dV.
\end{equation}
The convention is that $2\Phi$ is the dissipated power, and the tensor norm is the Frobenius norm. The mobility coefficients $M(\phi)$ and $M_{\mathrm{ev}}$ describe relative phase transport and phase change,
with units $\mathrm{m^2\,Pa^{-1}\,s^{-1}}$ and
$\mathrm{s\,m^{-1}}$, respectively. The viscosity $\eta(\phi)$,
diffusivity $D_{\mathrm v}$, and mobilities are nonnegative; a zero
mobility constrains its associated flux to vanish. The vapor term is
evaluated where gas and vapor are present, with its zero-content limits
understood through vanishing physical fluxes.

\emph{(iv) Rayleighian and dynamic equations.}
We impose the quasi-incompressibility constraint~\eqref{Eq:DI-divv} with the Lagrange pressure multiplier $P_{\mathrm{var}}(\boldsymbol r,t)$. The Rayleighian is 
\begin{equation}\label{Eq:DI-R}
\mathcal R[\boldsymbol v,\boldsymbol j_\phi,\boldsymbol j_{\mathrm c},J_{\mathrm{ev}}]
=\dot{\mathcal F}+\Phi
-\int_\Omega P_{\mathrm{var}}\left[
\nabla\cdot\boldsymbol v-\alpha_\rho\left(\nabla\cdot\boldsymbol j_\phi+
\frac{J_{\mathrm{ev}}}{\rho_{\mathrm{l0}}}\delta_\epsilon\right)\right]dV.
\end{equation}
At fixed $(\phi,q)$ (with $q=c(1-\phi)$), minimization with respect to $\boldsymbol v$, $\boldsymbol j_\phi$, $\boldsymbol j_{\mathrm c}$ and $J_{\mathrm{ev}}$ gives the overdamped force balance and constitutive relations
\begin{subequations}\label{Eq:DI-Parent}
\begin{align}
\boldsymbol 0={}&-\nabla(P_{\mathrm{var}}+\Pi_{\mathrm c})
+\nabla\cdot[\eta(\phi)(\nabla\boldsymbol v+\nabla\boldsymbol v^{\mathrm T})]
-\phi\nabla\hat\mu_\phi,
\label{Eq:DI-Parent-Momentum}\\
\boldsymbol j_\phi={}&-M(\phi)\nabla(\hat\mu_\phi+\Pi_{\mathrm c}-\alpha_\rho P_{\mathrm{var}}),
\qquad\boldsymbol j_{\mathrm c}=-D_{\mathrm v}\nabla c,
\label{Eq:DI-Parent-Fluxes}\\
\frac{J_{\mathrm{ev}}}{\rho_{\mathrm{l0}}}={}&-M_{\mathrm{ev}}\left[
\frac{\mu_{\mathrm c}+P_{\mathrm{var}}}{\rho_{\mathrm{g0}}}
-\frac{\hat\mu_\phi+\Pi_{\mathrm c}+P_{\mathrm{var}}}{\rho_{\mathrm{l0}}}
\right].
\label{Eq:DI-Parent-J}
\end{align}
\end{subequations} 
The pressure and osmotic forces in Eq.~\eqref{Eq:DI-Parent-Momentum} combine to give $-\nabla P$, where $P\equiv P_{\mathrm{var}}+\Pi_{\mathrm c}$. 
In the bulk gas, $P$ is the mechanical pressure relative to $p_{\mathrm{atm}}$. 
At planar equilibrium with saturated gas at $p_{\mathrm{atm}}$,  $\Pi_{\mathrm c}=0$ and both pressure variables vanish in the gas. In pure liquid, $P$ is determined by the momentum balance without evaluating $c$. Wherever gas is present, substitution into Eqs.~\eqref{Eq:DI-Parent-Fluxes} and~\eqref{Eq:DI-Parent-J} gives the equivalent relations
\begin{subequations}\label{Eq:DI-Pressure-Relations}
\begin{align}
\boldsymbol j_\phi
&=-M(\phi)\nabla\left[
\hat\mu_\phi+(1+\alpha_\rho)\Pi_{\mathrm c}
-\alpha_\rho P\right],
\\
\frac{J_{\mathrm{ev}}}{\rho_{\mathrm{l0}}}
&=-M_{\mathrm{ev}}\left[
\frac{\mu_{\mathrm c}-\Pi_{\mathrm c}+P}
{\rho_{\mathrm{g0}}}
-\frac{\hat\mu_\phi+P}{\rho_{\mathrm{l0}}}
\right].
\end{align}
\end{subequations} 
For the numerical calculations, we retain barycentric inertia in the momentum balance, omit the osmotic contribution to relative phase transport and prescribe an affine dependence of the phase-change flux on the vapor fraction. The resulting equations are
\begin{subequations}\label{Eq:DI-Dyn}
\begin{equation} \label{Eq:DI-Dyn-Stokes}
\rho(\phi)\left(\partial_t \boldsymbol{v} +\boldsymbol{v} \cdot \nabla \boldsymbol{v} \right)
=-\nabla P +\nabla \cdot\left[\eta(\phi) \left(\nabla {\boldsymbol{v}}+\nabla {\boldsymbol{v}}^{\mathrm T} \right)\right]-\phi \nabla \hat{\mu}_{\phi},
\end{equation}
\begin{equation}\label{Eq:DI-phit}
\partial_t \phi+\nabla \cdot\left(\phi \boldsymbol{v}\right)
=\nabla\cdot \left[ M(\phi) \left(\nabla \hat{\mu}_{\phi}-\alpha_\rho \nabla P\right)\right]
-\frac{J_{\mathrm{ev}}}{\rho_{\mathrm{l0}}}|\nabla \phi|,
\end{equation}
\begin{equation}\label{Eq:DI-Dyn-ct}
\partial_t [c(1-\phi)] + \nabla \cdot \left[c(1-\phi) \boldsymbol{v} \right]
=\nabla \cdot [(1-\phi)D_{\mathrm{v}} \nabla c]+\frac{J_{\mathrm{ev}}}{\rho_{\mathrm{g0}}}|\nabla \phi|,
\end{equation}
\begin{equation}\label{Eq:DI-jev}
\frac{J_{\mathrm{ev}}}{\rho_{\mathrm{l0}}}
=-M_{\mathrm{ev}}\left(\frac{\mu_{\mathrm c}^{\mathrm{kin}}}{\rho_{\mathrm{g0}}}
 -\frac{\hat\mu_\phi}{\rho_{\mathrm{l0}}}\right).
\end{equation}
\end{subequations}
Here, $\mu_{\mathrm c}^{\mathrm{kin}}=(k_{\mathrm B}T/\nu_{\mathrm g}) (c/c_{\mathrm{sat}}-1)$ is the first-order expansion of $\mu_{\mathrm c}$ for $|c/c_{\mathrm{sat}}-1|\ll1$. Away from saturation we use Eq.~\eqref{Eq:DI-jev} as a prescribed Hertz--Knudsen-type  law~\cite{Persad2016HK}. The DI and SI benchmarks use the same linear dependence on the vapor mass fraction. 
The pressure transformation is exact. The phase-flux reduction removes $D_\Pi=\nabla\cdot[M(\phi)(1+\alpha_\rho)\nabla\Pi_{\mathrm c}]$ from the right-hand side of the phase equation and $-\alpha_\rho D_\Pi$ from that of Eq.~\eqref{Eq:DI-divv}. To justify this reduction by scale separation, both corrections and any associated boundary flux must be negligible in their respective balances. Diluteness alone gives no such guarantee at large density contrast. Near planar saturation, $\Pi_{\mathrm c}/\mu_{\mathrm c}\to c_{\mathrm{sat}}$. This estimate alone does not bound the phase-flux error. In the original thermodynamic formulation, the Kelvin length $\ell_{\mathrm K}=\gamma\nu_{\mathrm l}/(k_{\mathrm B}T)$ determines the magnitude of the curvature correction $\ell_{\mathrm K}\kappa$ to the normalized equilibrium vapor concentration, as derived in  Sec.~\ref{Sec:SharpLimit-RegimeMap}. With this relation between the Kelvin length and surface tension, the difference between the full and reduced phase-change driving forces, multiplied by $\rho_{\mathrm{l0}}$, is $\Delta A=\alpha_\rho P-(1+\alpha_\rho)\Pi_{\mathrm c}+(1+\alpha_\rho)(\mu_{\mathrm c}-\mu_{\mathrm c}^{\mathrm{kin}})$. A small relative flux error at fixed fields requires $|\Delta A|\ll|(1+\alpha_\rho)\mu_{\mathrm c}^{\mathrm{kin}}-\hat\mu_\phi|$ away from zeros of the reduced driving force. Near equilibrium the relevant measures are the absolute flux difference $M_{\mathrm{ev}}|\Delta A|$ and the shift in the zero-flux condition. In the numerical benchmarks, we prescribe the Kelvin length independently of the mechanical surface tension to isolate the effect of curvature on evaporation, as described in Sec.~\ref{Sec:DI-Dimensionless}.

For the phase mobility and viscosity, we use
\begin{equation}\label{Eq:DI-etaSlip}
M(\phi)=M_0\sqrt{\phi^2(\phi-1)^2},\qquad
\eta(\phi)=\eta_{\mathrm g}
 +(\eta_{\mathrm l}-\eta_{\mathrm g})\phi,
\end{equation}
where $M_0$ sets the phase mobility. This degenerate mobility suppresses relative phase transport in the pure bulk phases. Any use of constant mobility is identified with the corresponding numerical calculation. Equations~\eqref{Eq:DI-Dyn}, together with the constraint~\eqref{Eq:DI-divv} and the boundary conditions below, determine the evolution of the system. They retain the constituent
balances and therefore preserve the local total-mass balance.

For the full overdamped variational system, admissible states in a closed domain with stationary, impermeable, no-slip, neutral walls and no diffusive flux satisfy $\dot{\mathcal F}=-2\Phi\leq0$. If barycentric inertia is retained while keeping the full constitutive relations, the corresponding identity is $d[\mathcal F+\int_\Omega\rho|\boldsymbol v|^2/2\,dV]/dt=-2\Phi$.
This continuum description neglects the kinetic energy of relative constituent motion. These energy identities do not automatically extend to the simplified equations~\eqref{Eq:DI-Dyn}. 
The benchmarks compare evaporation transport and interface recession with SI reference solutions using the same phase-change law; reduced numerical updates, where used, are identified in Sec.~\ref{Sec:Benchmark-2DDroplet}. Since the Newtonian stress is retained throughout the diffuse layer, a thin-interface analysis must also account for viscous contributions associated with the regularized normal-velocity jump~\cite{SchreterFleischhacker2024}.

\emph{(v) Boundary conditions.}
The planar-film benchmark has a stationary impermeable substrate covered by liquid; the liquid--gas interface does not intersect the wall. Let $\hat{\boldsymbol n}_{\mathrm s}$ point out of the fluid domain and into the solid. We impose no slip, zero normal relative mass fluxes, and the neutral natural condition for the phase field:
\begin{subequations}\label{Eq:DI-BC}
\begin{equation}\label{Eq:DI-BC-WallFluxes}
\boldsymbol v=0,\qquad
\hat{\boldsymbol n}_{\mathrm s}\cdot\boldsymbol j_\phi=0,\qquad
\hat{\boldsymbol n}_{\mathrm s}\cdot[(1-\phi)\boldsymbol j_{\mathrm c}]=0.
\end{equation}
\begin{equation}\label{Eq:DI-BC-Neutral}
\hat{\boldsymbol n}_{\mathrm s}\cdot\nabla\phi=0.
\end{equation}
No wall free energy or contact-angle constitutive law is required for these benchmarks. The suspended-drop calculations have no solid boundary.

On a planar open boundary in the gas, vanishing tangential velocity,
zero normal traction, and prescribed ambient composition give
\begin{equation}\label{Eq:DI-BC-Open}
\boldsymbol v_\tau=0,\qquad
-P+2\eta\,\partial_n v_n=0,\qquad
\phi=0,\qquad \partial_n\phi=0,\qquad
c=c_\infty=c_{\mathrm{sat}}\mathcal H.
\end{equation}
\end{subequations}
Here $\hat{\boldsymbol n}_{\mathrm e}$ is the outward unit normal
at the open boundary,
$v_n=\boldsymbol v\cdot\hat{\boldsymbol n}_{\mathrm e}$,
$\boldsymbol v_\tau=\boldsymbol v-v_n\hat{\boldsymbol n}_{\mathrm e}$,
and $\partial_n=\hat{\boldsymbol n}_{\mathrm e}\cdot\nabla$.
The relative humidity is $\mathcal H$ under the adopted ideal-mixture
approximation. The factor two in the normal traction follows from the symmetric viscous stress. The same gas pressure $P$ enters the traction condition in both formulations.


\subsection{Nondimensional equations and control parameters} \label{Sec:DI-Dimensionless}

To obtain a set of dimensionless equations suitable for numerical computations, we scale $\rho$ by $\rho_{\mathrm{l0}}$, length by a reference scale $H$, velocity by a characteristic speed $V_0$, and time by $\tau_0\equiv H/V_0$. Pressure and stress are scaled by $\eta_{\mathrm l}/\tau_0$, the vapor mass fraction $c$ by $c_{\mathrm{sat}}$, the phase-field chemical potential $\hat\mu_\phi$ by $a\epsilon/H$, and the kinetic vapor chemical potential $\mu_{\mathrm c}^{\mathrm{kin}}$ by $k_{\mathrm B}T/\nu_{\mathrm g}$. 
The evaporation flux $J_{\mathrm{ev}}$ is scaled by $\rho_{\mathrm{g0}}V_0c_{\mathrm{sat}}$, viscosity by $\eta_{\mathrm l}$, mobility by $M_0$, and diffusivity by $D_{\mathrm v}$. Dimensionless variables are denoted by the same symbols below.  
The resulting dimensionless governing equations are
\begin{subequations}\label{Eq:DI-Dyn-Dimensionless}
\begin{equation} \label{Eq:DI-Dyn-Dimensionless-Stokes}
\mathrm{Re}_{\mathrm{l}} \rho(\phi)\left(\partial_t \boldsymbol{v} +\boldsymbol{v} \cdot \nabla \boldsymbol{v} \right)
=-\nabla P+\nabla \cdot\left[\eta(\phi) \left(\nabla {\boldsymbol{v}}+\nabla {\boldsymbol{v}}^{\mathrm T} \right)\right]-{\mathrm{Ca}}_{\mathrm{n}}^{-1}\phi \nabla \hat{\mu}_{\phi},
\end{equation}
\begin{equation}\label{Eq:DI-Dyn-Dimensionless-phit}
\partial_t \phi+\nabla \cdot\left(\phi \boldsymbol{v}\right)
=\mathcal{M}\nabla\cdot \left[ M(\phi) \left(\nabla \hat{\mu}_{\phi}-\alpha_\rho{\mathrm{Ca}}_{\mathrm{n}} \nabla P\right)\right]
-\frac{c_{\mathrm{sat}}}{1+\alpha_\rho}J_{\mathrm{ev}}|\nabla \phi|,
\end{equation}
\begin{equation}\label{Eq:DI-Dyn-Dimensionless-ct}
\partial_t [c(1-\phi)] + \nabla \cdot \left[c(1-\phi) \boldsymbol{v} \right]
={\mathrm{Pe}_{\mathrm{n}}^{-1}}\nabla \cdot [(1-\phi) \nabla c]+ J_{\mathrm{ev}} |\nabla \phi|,
\end{equation}
\begin{equation}\label{Eq:DI-Dyn-Dimensionless-jev}
J_{\mathrm{ev}}
=-\frac{\mathrm{Da}_{\mathrm n}}{\mathrm{Pe}_{\mathrm n}}\left(\mu_{\mathrm c}^{\mathrm{kin}}
       -\mathrm{Ke}_{\mathrm n}\hat\mu_\phi\right).
\end{equation}
\end{subequations}
supplemented with the quasi-incompressibility constraint
\begin{equation}\label{Eq:DI-Dimensionless-divv}
\nabla \cdot \boldsymbol{v}
=\alpha_\rho\left\{-\mathcal{M}\nabla \cdot\left[ M(\phi) \left(\nabla \hat{\mu}_{\phi}-\alpha_\rho{\mathrm{Ca}}_{\mathrm{n}} \nabla P\right)\right]
+\frac{c_{\mathrm{sat}}}{1+\alpha_\rho}J_{\mathrm{ev}}|\nabla \phi|\right\},
\end{equation}
and proper boundary conditions at the bottom solid surface and the top open boundary:
\begin{subequations}\label{Eq:DI-Dimensionless-BCs}
\begin{equation}\label{Eq:DI-Dimensionless-BC0}
\boldsymbol v=0,\qquad
\hat{\boldsymbol n}_{\mathrm s}\cdot\nabla\phi=0,\qquad
\hat{\boldsymbol n}_{\mathrm s}\cdot
\left[M(\phi)(\nabla\hat\mu_\phi-\alpha_\rho\mathrm{Ca}_{\mathrm n}\nabla P)\right]=0,
\qquad \hat{\boldsymbol n}_{\mathrm s}\cdot
[(1-\phi)\nabla c]=0. 
\end{equation}
\begin{equation}\label{Eq:DI-Dimensionless-BCH}
\boldsymbol v_\tau=0,\qquad
-P+2\eta\,\partial_n v_n=0,\qquad
\partial_n\phi=0,\qquad \phi=0,\qquad c=\mathcal H.
\end{equation}
\end{subequations}
Here,$\hat\mu_\phi=(\phi-3\phi^2+2\phi^3)/(2\epsilon_*) -\epsilon_*\nabla^2\phi$, with $\epsilon_*\equiv \epsilon/H$, and $\mu_{\mathrm c}^{\mathrm{kin}}=c-1$ is the linear vapor quantity used in the phase-change law of Sec.~\ref{Sec:DI-Dyn}. The interpolated material properties are
\begin{equation}\label{Eq:DI-Dimensionless-etaSlip}
\rho =  (1-\phi)\rho_{\mathrm{g0}}/\rho_{\mathrm{l0}} + \phi, \quad
M(\phi)= \sqrt{\phi^2(\phi-1)^2}, \quad
\eta(\phi)=(1-\phi)\eta_{\mathrm{g}}/\eta_{\mathrm{l}} + \phi. 
\end{equation}
At the planar gas boundary, $v_n=\boldsymbol v\cdot
\hat{\boldsymbol n}_{\mathrm e}$ and
$\partial_n=\hat{\boldsymbol n}_{\mathrm e}\cdot\nabla$. 
Six major dimensionless parameters appear in the above equation system: 
(1) The Reynolds number: $\mathrm{Re}_{\mathrm{l}} \equiv \rho_{\mathrm{l0}} V_{0}H/\eta_{\mathrm{l}}$ is the (liquid) Reynolds number.
(2) The numerical capillary number: $\mathrm{Ca}_{\mathrm n}\equiv\eta_{\mathrm l}V_0/(a\epsilon)
=\eta_{\mathrm l}V_0/(6\sqrt{2}\,\gamma)$.
(3) The mobility parameter: $\mathcal{M}\equiv M_0a\epsilon/(V_0H^2)$ compares the advection time $\epsilon/V_0$ to the relaxation time $\tau_{\phi,H}=H^2/(aM_0)$. Relaxation over the profile scale $\epsilon$ takes a time $\tau_\epsilon\sim\epsilon_*^2\tau_{\phi,H}$, giving $\epsilon/(V_0\tau_\epsilon)\sim \mathcal M/\epsilon_*^2$.
(4) The numerical P\'eclet number: $\mathrm{Pe}_{\mathrm n}\equiv\tau_{\mathrm D}/\tau_0=V_0H/D_{\mathrm v}$ compares the vapor diffusion time $\tau_{\mathrm D}=H^2/D_{\mathrm v}$ with the advection time $\tau_0=H/V_0$.
(5) The numerical Kelvin number:
$\mathrm{Ke}_{\mathrm n}=a\epsilon_*\nu_{\mathrm l}/(k_{\mathrm B}T)
=6\sqrt{2}\,\ell_{\mathrm K}/H$, where the Kelvin length $\ell_{\mathrm K}$ is determined by the surface tension through $\ell_{\mathrm K}=\gamma\nu_{\mathrm l}/(k_{\mathrm B}T)$. 
In the numerical benchmarks, we prescribe $\mathrm{Ke}_{\mathrm n}$ independently of the mechanical surface tension $\gamma$ to isolate the effect of curvature on evaporation. The corresponding Kelvin length $\ell_{\mathrm K}=H\mathrm{Ke}_{\mathrm n}/(6\sqrt{2})$ then determines the magnitude of the linear curvature correction in the phase-change law, allowing us to vary this correction while keeping the mechanical capillary forces unchanged.
(6) The numerical Damk\"ohler number, or mass-transfer Biot number, $\mathrm{Da}_{\mathrm n}\equiv\tau_{\mathrm D}/\tau_{\mathrm{pc}}=k_{\mathrm{ev}}H/(\rho_{\mathrm{g0}}D_{\mathrm v})$, compares the vapor diffusion time with the interfacial phase-change equilibration time $\tau_{\mathrm{pc}}=\rho_{\mathrm{g0}}H/k_{\mathrm{ev}}$ for the same reference gas domain. The interfacial conductance is $k_{\mathrm{ev}}=(1+\alpha_\rho)M_{\mathrm{ev}}k_{\mathrm B}T \nu_{\mathrm g}^{-1}c_{\mathrm{sat}}^{-1}$, as discussed in Eq.~\eqref{Eq:SharpLimit-HK}.



The dimensionless groups for the original thermodynamic model discussed in Sec.~\ref{Sec:SharpLimit-RegimeMap} are related to the numerical
parameters as follows: 
(1) capillary number, $\mathrm{Ca}\equiv\eta_{\mathrm l}U/\gamma =6\sqrt{2}\,\mathrm{Ca}_{\mathrm n}\tilde U$;
(2) gas-phase P\'eclet number, $\mathrm{Pe}\equiv V_{\mathrm g}H_{\mathrm g}/D_{\mathrm v} =\mathrm{Pe}_{\mathrm n}\tilde V_{\mathrm g}\tilde H_{\mathrm g}$; 
(3) Damk\"ohler number, $\mathrm{Da}\equiv k_{\mathrm{ev}}H_{\mathrm g}/(\rho_{\mathrm{g0}}D_{\mathrm v})
=\mathrm{Da}_{\mathrm n}\tilde H_{\mathrm g}$;
(4) evaporation P\'eclet number, $\mathrm{Pe}_{\mathrm{ev}}\equiv J_{\mathrm{ev}}H_{\mathrm g}^2/(D_{\mathrm v}\rho_{\mathrm{l0}}h)=[c_{\mathrm{sat}}/(1+\alpha_\rho)]\mathrm{Pe}_{\mathrm n}\tilde J_{\mathrm{ev}}\tilde H_{\mathrm g}^2/\tilde h$;
(5) evaporation number, $\mathrm{Ev}\equiv J_{\mathrm{ev}}h/\eta_{\mathrm l}=[c_{\mathrm{sat}}/(1+\alpha_\rho)]\mathrm{Re}_{\mathrm l}\tilde J_{\mathrm{ev}}\tilde h$; and
(6) Kelvin number, or curvature-to-dryness ratio, $\mathrm{Ke}\equiv\ell_{\mathrm K}\kappa/(-\ln\mathcal H)
=\mathrm{Ke}_{\mathrm n}\tilde\kappa/[6\sqrt{2}(-\ln\mathcal H)]$.
Here $U$ is a characteristic liquid-flow speed, $V_{\mathrm g}$ is a characteristic gas speed, $H_{\mathrm g}$ is the characteristic vapor-transport length, $h$ is the liquid-film thickness, $J_{\mathrm{ev}}$ is a representative evaporative mass flux, and $\kappa$ is the interfacial curvature. 
The scaled quantities are $\tilde U=U/V_0$, $\tilde V_{\mathrm g}=V_{\mathrm g}/V_0$, $\tilde H_{\mathrm g}=H_{\mathrm g}/H$, $\tilde h=h/H$, $\tilde J_{\mathrm{ev}}=J_{\mathrm{ev}}/(\rho_{\mathrm{g0}} V_0c_{\mathrm{sat}})$, and $\tilde\kappa=H\kappa$. For a cylindrical droplet of radius $R$, $\kappa=1/R$ and hence $\mathrm{Ke}=\mathrm{Ke}_{\mathrm n}/[6\sqrt{2}\,\tilde R(-\ln\mathcal H)]$, where $\tilde R=R/H$. This definition of $\mathrm{Ke}$ applies for $0<\mathcal H<1$; the dry and saturated limits are treated separately. For the linear phase-change law and a first-order Kelvin correction, the curvature-to-ambient concentration ratio is $[-\ln\mathcal H/(1-\mathcal H)]\mathrm{Ke}$, which approaches $\mathrm{Ke}$ near saturation.
For the prescribed affine benchmark law, the same algebra defines diagnostic coordinates using the prescribed values of $\ell_{\mathrm K}$ and $\mathrm{Ke}_{\mathrm n}$. These coordinates locate the imposed response on the schematic regime map and do not by themselves establish thermodynamic calibration.
In addition, some other dimensionless parameters also appear: 
(1) $\alpha_\rho= \rho_{\mathrm{l0}}/\rho_{\mathrm{g0}}-1$, 
(2) saturated vapor fraction $c_{\mathrm{sat}}$, 
(3) the gas-to-liquid viscosity ratio: $\eta_{\mathrm{g}}/\eta_{\mathrm{l}}$, 
(4) the relative humidity in the far air environment: $0\leqslant \mathcal{H}\leqslant 1$. 
For each calculation we prescribe the geometry, intrinsic densities, viscosities, vapor diffusivity, saturation fraction, ambient humidity, interface thickness, and numerical resolution. The numerical groups are related: with common reference scales, $\mathrm{Re}_{\mathrm l}/\mathrm{Pe}_{\mathrm n}=\rho_{\mathrm{l0}}D_{\mathrm v}/\eta_{\mathrm l}$. Estimates of inertia and vapor advection must use the actual liquid and gas velocities and appropriate lengths, not the arbitrary reference speed alone. The values reported in Sec.~\ref{Sec:Benchmark} specify the individual tests; the curvature coefficient in those tests is an independently prescribed input.

\subsection{Discretization and implementation}\label{Sec:DI-Numerics}
 
We advance the phase, vapor, and momentum equations in Eqs.~\eqref{Eq:DI-Dyn-Dimensionless} and~\eqref{Eq:DI-Dimensionless-divv} from $t^n$ to $t^{n+1}=t^n+\Delta t$ using a first-order partitioned scheme. The update proceeds through the phase field, vapor transport, and momentum and pressure projection, with the target divergence specified below. The equations use the dimensionless scales of Sec.~\ref{Sec:DI-Dimensionless} and are written in time-discrete form. With $\mu_{\mathrm c}^{\mathrm{kin}}=c-1$, the phase-change law~\eqref{Eq:DI-Dyn-Dimensionless-jev} reduces to
\begin{equation}\label{Eq:Numerics-Kinetic}
J_{\mathrm{ev}}(c,\hat\mu_\phi)=\frac{\mathrm{Da}_{\mathrm n}}{\mathrm{Pe}_{\mathrm n}} \bigl(1-c+\mathrm{Ke}_{\mathrm n}\hat\mu_\phi\bigr).
\end{equation}
The factor $\lvert\nabla\phi^n\rvert$ localizes the phase-change terms to the
diffuse interface throughout the time step.

\paragraph{Phase-field.} 
We use explicit advection and evaporation in Eq.~\eqref{Eq:DI-Dyn-Dimensionless-phit}. We treat the gradient contribution to $\hat\mu_\phi$ implicitly and linearize the derivative of the bulk free energy, using the stabilization coefficient $S=1.5$~\cite{GaoShi2026MCL}.  With $b(\phi)=\phi(1-\phi)(1-2\phi)/2$, the update is 
\begin{subequations}\label{Eq:Numerics-Phase}
\begin{align}
\frac{\phi^{n+1}-\phi^n}{\Delta t}  +\nabla\cdot(\phi^n\boldsymbol v^n) &=\mathcal M\nabla\cdot  \left[M(\phi^n)\left(\nabla\mu_{\mathrm{st}}^{n+1} -\alpha_\rho\mathrm{Ca}_{\mathrm n}\nabla P^n\right)\right] -\frac{c_{\mathrm{sat}}}{1+\alpha_\rho} J_{\mathrm{ev}}(c^n,\hat\mu_\phi^n)\lvert\nabla\phi^n\rvert,\\
\mu_{\mathrm{st}}^{n+1} &=\frac{b(\phi^n)+S(\phi^{n+1}-\phi^n)}{\epsilon_*} -\epsilon_*\Delta\phi^{n+1}.
\end{align}
\end{subequations}
The diffusive flux involves the degenerate mobility $M(\phi)=|\phi(1-\phi)|$ of Eq.~\eqref{Eq:DI-Dimensionless-etaSlip} and the stabilized potential $\mu_{\mathrm{st}}^{n+1}$. For the capillary force, we use the chemical potential of the original free energy, $\hat\mu_\phi^{n+1}=b(\phi^{n+1})/\epsilon_*-\epsilon_*\Delta\phi^{n+1}$. In the phase and vapor balances, $\lvert\nabla\phi^n\rvert$ localizes phase change to the diffuse interface. 

\paragraph{Vapor transport.} 
For the conserved vapor variable $c(1-\phi)$ in Eq.~\eqref{Eq:DI-Dyn-Dimensionless-ct}, we evaluate advection explicitly and solve a linear equation for $c^{n+1}$: 
\begin{align}
\frac{(1-\phi^{n+1})c^{n+1}-(1-\phi^n)c^n}{\Delta t}
 +\nabla\cdot\bigl[(1-\phi^n)c^n\boldsymbol v^n\bigr]
&=\frac{1}{\mathrm{Pe}_{\mathrm n}}\nabla\cdot
  \bigl[(1-\phi^{n+1})\nabla c^{n+1}\bigr]
  +J_{\mathrm{ev}}(c^{n+1},\hat\mu_\phi^n)\lvert\nabla\phi^n\rvert .
\label{Eq:Numerics-Vapor}
\end{align}
We treat diffusion and evaporation implicitly in $c$ and evaluate the Kelvin correction $\hat\mu_\phi^n$ at $t^n$. With the linear  law~\eqref{Eq:Numerics-Kinetic}, this gives a linear system for $c^{n+1}$. 

\paragraph{Momentum and pressure projection.}
We evaluate $\rho^{n+1}$ and $\eta^{n+1}$ from $\phi^{n+1}$ using the interpolation in Eq.~\eqref{Eq:DI-Dimensionless-etaSlip}. Treating advection explicitly and the viscous stress implicitly in Eq.~\eqref{Eq:DI-Dyn-Dimensionless-Stokes} gives the provisional velocity $\boldsymbol v^*$,
\begin{align}
\mathrm{Re}_{\mathrm l}\rho^{n+1}
  \left(\frac{\boldsymbol v^*-\boldsymbol v^n}{\Delta t}
        +(\boldsymbol v^n\cdot\nabla)\boldsymbol v^n\right)
&=-\nabla P^n+\nabla\cdot
  \left[\eta^{n+1}\left(\nabla\boldsymbol v^*
     +(\nabla\boldsymbol v^*)^{\mathrm T}\right)\right]
 -\frac{\phi^{n+1}}{\mathrm{Ca}_{\mathrm n}}\nabla\hat\mu_\phi^{n+1}.
\label{Eq:Numerics-Momentum}
\end{align}
Imposing the quasi-incompressibility constraint $\nabla\cdot\boldsymbol v^{n+1}=Q$ on the corrected velocity determines the pressure increment $\pi^{n+1}$ through
\begin{subequations}\label{Eq:Numerics-Projection}
\begin{align}
\nabla\cdot\left(\frac{1}{\rho^{n+1}}\nabla\pi^{n+1}\right)
&=\frac{\mathrm{Re}_{\mathrm l}}{\Delta t}
  \bigl(\nabla\cdot\boldsymbol v^*-Q\bigr),\\
\boldsymbol v^{n+1}
&=\boldsymbol v^*-\frac{\Delta t}{\mathrm{Re}_{\mathrm l}\rho^{n+1}}
   \nabla\pi^{n+1},
\qquad P^{n+1}=P^n+\pi^{n+1}.
\end{align}
\end{subequations}
In Eq.~\eqref{Eq:DI-Dimensionless-divv}, phase diffusion and evaporation both contribute to the local rate of volume change. Using the same
flux and source as in Eq.~\eqref{Eq:Numerics-Phase} gives
\begin{equation}\label{Eq:Numerics-Divergence}
\begin{aligned}
Q=-\alpha_\rho\mathcal M\nabla\cdot \left[M(\phi^n)\left(\nabla\mu_{\mathrm{st}}^{n+1}
 -\alpha_\rho\mathrm{Ca}_{\mathrm n}\nabla P^n\right)\right]+\frac{\alpha_\rho c_{\mathrm{sat}}}{1+\alpha_\rho}
 J_{\mathrm{ev}}(c^n,\hat\mu_\phi^n)\lvert\nabla\phi^n\rvert.
\end{aligned}
\end{equation}
For the split update as written, let $G^n=|\nabla\phi^n|$ and $\beta_s=c_{\mathrm{sat}}/(1+\alpha_\rho)$. Adding the phase equation to $\beta_s$ times the vapor equation gives, up to solver tolerances,
\begin{equation}\label{Eq:Numerics-SolventResidual}
\delta_t[\phi+\beta_s(1-\phi)c]+\nabla_h\cdot\boldsymbol F_s
=\beta_s\frac{\mathrm{Da}_{\mathrm n}}{\mathrm{Pe}_{\mathrm n}}(c^n-c^{n+1})G^n,
\end{equation}
where $c$ is scaled by $c_{\mathrm{sat}}$ and $\boldsymbol F_s$ is the sum of the liquid and weighted vapor fluxes in the displayed updates. The projection constraint already includes the phase-diffusion term. The remaining source time-level mismatch therefore requires an integrated solvent budget and time-step assessment; exact discrete solvent conservation is not asserted for this split scheme.
\paragraph{Spatial discretization.}
Following Gao \textit{et al.}~\cite{GaoLiXu2025DRD}, we use finite differences on a uniform rectangular staggered grid with cell-centered
scalars and face-centered normal velocities. Phase advection uses first-order upwinding. For vapor advection, we average the gas fraction
and concentration separately at each face. Diffusion and pressure projection use centered gradients at cell faces. The pressure equation
and velocity correction use the same reciprocal of the face-averaged density.

\paragraph{Boundary conditions.}
We impose Eqs.~\eqref{Eq:DI-Dimensionless-BCs} through ghost-cell and face values. At the solid boundary of the planar-film calculation, the wall face has zero velocity, the phase field satisfies $\hat{\boldsymbol n}_{\mathrm s}\cdot\nabla\phi=0$, and the normal vapor flux vanishes. The relative phase flux satisfies
$\hat{\boldsymbol n}_{\mathrm s}\cdot(\nabla\mu_{\mathrm{st}}^{n+1}-\alpha_\rho\mathrm{Ca}_{\mathrm n}\nabla P^n)=0$.
The pressure-correction boundary condition must preserve the prescribed normal wall velocity. If the provisional normal velocity already vanishes there, Eq.~\eqref{Eq:Numerics-Projection} gives $\partial_n\pi^{n+1}=0$.
At a planar open boundary, Eq.~\eqref{Eq:DI-Dimensionless-BCH} prescribes zero tangential velocity, zero normal traction, $\partial_n\phi=0$, $\phi=0$, and $c=\mathcal H$.

\paragraph{Interface thickness and grid resolution.}
With profile scale $\epsilon$ and interface thickness $\xi=5\epsilon$, $\xi/R$ measures the thickness relative to the droplet radius $R$,
and $\Delta x/\xi$ measures the grid resolution across the interface. The reference grid in Fig.~\ref{fig:regime_Da_Lambda} satisfies
\begin{equation}\label{Eq:Numerics-MeshCriterion}
\frac{\Delta x}{\epsilon}\lesssim 1.2, \qquad\text{equivalently}\qquad
\frac{\Delta x}{\xi}\lesssim0.24, \qquad \Delta x=\Delta z.
\end{equation}
For example, $\epsilon/H=0.0065$ and a $256\times256$ grid on a square of side $2H$ give $\Delta x/H=0.0078125$ and $\Delta x/\xi\simeq0.2404$.
As the droplet shrinks at fixed $\xi$ and $\Delta x$, $\xi/R$ increases while the resolution across the interface remains unchanged.

\section{Sharp-interface comparison and evaporation regimes}\label{Sec:SharpLimit}

\subsection{Formal sharp-interface reduction and interfacial balances}\label{Sec:SharpLimit-SILimit}

We examine the bulk equations and integrated interfacial balances of the DI model and compare them with the two-sided SI model in Appendix~\ref{Sec:App-SI-General}. The inner profile matches $\phi=1$ in the liquid and $\phi=0$ in the gas, with $\boldsymbol j_\phi\cdot\hat{\boldsymbol n}\to 0$ on both sides. We assume regular matched vapor fluxes and no leading integrated contribution from tangential relative phase transport. Under these conditions, formal inner and outer expansions identify the interfacial mass balances~\cite{Anderson1998,Lowengrub1998, XuMeakin2008,AbelsGarckeGruen2012}. We distinguish these conservation results from the additional assumptions required for stress, phase-change kinetics, and convergence of the dissipative functional. Throughout this section $c$ denotes the unscaled vapor mass fraction.


Let $\Gamma(t)$ denote the limiting (sharp) liquid--gas interface, defined as the zero level set of a signed-distance function ${\mathcal D}(\boldsymbol{r},t)$:
\begin{equation}
\Gamma(t)=\{\boldsymbol{r}: {\mathcal D}(\boldsymbol{r},t)=0\}, \qquad 
{\mathcal D}>0 \text{ in gas}, \quad {\mathcal D}<0 \text{ in liquid},
\end{equation}
with $|\nabla {\mathcal D}|=1$ near $\Gamma(t)$. The unit normal pointing from liquid to gas is $\hat{\boldsymbol{n}}=\nabla {\mathcal D}$, and the sum of the principal curvatures is $\kappa=\nabla\cdot \hat{\boldsymbol{n}}$. The normal velocity of the interface satisfies 
\begin{equation}\label{Eq:SharpLimit-vintDt}
V_{\mathrm{int}}\equiv \boldsymbol{v}_{\mathrm{int}}\cdot \hat{\boldsymbol{n}}
= -\partial_t {\mathcal D} \quad \text{on } \Gamma(t).
\end{equation}

\subsubsection{Outer expansion: bulk equations}

In the bulk regions away from $\Gamma(t)$ with $|{\mathcal D}| \gg \xi$, we have $\phi \to 1$ in the liquid, $\phi \to 0$ in the gas, and $|\nabla \phi|\to 0$. The localized phase-change sources therefore vanish. With regular outer fluxes and negligible bulk inertia, the DI equations give the bulk equations~\eqref{Eq:DI-BulkDyns} of the two-sided SI model in Appendix~\ref{Sec:App-SI-General}.
\begin{subequations}\label{Eq:DI-BulkDyns}
\emph{(i) Liquid bulk ($\phi\to 1$):}
$\rho\to\rho_{\mathrm{l0}}$, $\eta\to\eta_{\mathrm{l}}$, and $\boldsymbol{v} \to \boldsymbol{v}_{\mathrm{l}}$. The total mass conservation equation~\eqref{Eq:DI-rhoit2-rhot} and the momentum equation~\eqref{Eq:DI-Dyn-Stokes}, respectively, yield the incompressibility condition and the Stokes equation: 
\begin{equation}
\nabla\cdot \boldsymbol{v}_{\mathrm{l}}=0, \quad
-\nabla P_{\mathrm{l}} + \eta_{\mathrm{l}}\nabla^2 \boldsymbol{v}_{\mathrm{l}} = \boldsymbol{0}.
\end{equation}  

\emph{(ii) Gas bulk ($\phi\to 0$):}
$\rho\to\rho_{\mathrm{g0}}$, $\eta\to\eta_{\mathrm{g}}$, and $\boldsymbol{v}\to\boldsymbol{v}_{\mathrm{g}}$. The total mass conservation equation~\eqref{Eq:DI-rhoit2-rhot} and the momentum equation~\eqref{Eq:DI-Dyn-Stokes}, respectively, yield  
\begin{equation}
\nabla\cdot\boldsymbol{v}_{\mathrm{g}}=0, \quad
-\nabla P_{\mathrm{g}} + \eta_{\mathrm{g}}\nabla^2 \boldsymbol{v}_{\mathrm{g}} = \boldsymbol{0}.
\end{equation}
The species equation~\eqref{Eq:DI-rhoit2-ct} for $c$ becomes the advection--diffusion equation in Eq.~\eqref{Eq:App-SI-rhoit}:
\begin{equation}
\partial_t c + \boldsymbol{v}_{\mathrm{g}}\cdot \nabla c = D_{\mathrm{v}}\nabla^2 c.
\end{equation}
\end{subequations}
The bulk Stokes equations require negligible unsteady and convective inertia in each phase. 
To identify the mechanical pressures entering the bulk equations and the interfacial stress balance, we write the total stress associated with Eq.~\eqref{Eq:DI-Dyn-Stokes} as
\[
\begin{aligned}
\boldsymbol\sigma^{\mathrm{tot}}
&=-P\boldsymbol I
  +\eta(\nabla\boldsymbol v+\nabla\boldsymbol v^{\mathrm T})
  +\boldsymbol\sigma^K,\\
\boldsymbol\sigma^K
&=\left(f+\frac K2|\nabla\phi|^2-\phi\hat\mu_\phi\right)
  \boldsymbol I-K\nabla\phi\otimes\nabla\phi.
\end{aligned}
\]
Here $\boldsymbol\sigma^K$ is the capillary stress, satisfying $\nabla\cdot\boldsymbol\sigma^K =-\phi\nabla\hat\mu_\phi$. The pressure and capillary forces can equivalently be written as
\[
-\nabla P-\phi\nabla\hat\mu_\phi
=-\nabla p+\hat\mu_\phi\nabla\phi,
\qquad
p\equiv P+\phi\hat\mu_\phi.
\]
This pressure redefinition leaves the total stress unchanged and expresses capillarity as a force localized within the diffuse interface. It absorbs the isotropic contribution $-\phi\hat\mu_\phi\boldsymbol I$ into the pressure term. Since $f$ and the gradient contributions vanish in the pure outer phases, the mechanical pressures are
\[
P_{\mathrm l}
=\left.p\right|_{\Omega_{\mathrm l}}
=\left.(P+\hat\mu_\phi)\right|_{\Omega_{\mathrm l}},
\qquad
P_{\mathrm g}
=\left.p\right|_{\Omega_{\mathrm g}}
=\left.P\right|_{\Omega_{\mathrm g}},
\]
where the restrictions denote the corresponding outer limits. These pressures enter the SI interfacial stress balance, which reduces to the Laplace relation $P_{\mathrm l}-P_{\mathrm g}=\gamma\kappa$ at static equilibrium.
The same definition $p=P+\phi\hat\mu_\phi$ applies to the full variational system, since $P$ already includes $\Pi_{\mathrm c}$ wherever gas is present.

\subsubsection{Inner expansion: interfacial conditions}

In the inner region, $\mathcal D=O(\epsilon)$, we introduce the stretched normal coordinate $\zeta=\mathcal D/\epsilon$. Each point in this region is described by $\zeta$ and the tangential coordinates $\boldsymbol s$ of its closest point on $\Gamma(t)$. The interface is assumed smooth on length scales large compared with $\epsilon$. 
For a scalar field $g=g(\zeta,\boldsymbol s,t)$ and a vector field $\boldsymbol A=\boldsymbol A(\zeta,\boldsymbol s,t)$  expressed in the inner coordinates, the differential operators at fixed $\zeta=O(1)$ take the forms
\begin{subequations}\label{Eq:SharpLimit-Operators}
\begin{align}
\nabla g
&=\epsilon^{-1}\hat{\boldsymbol n}\,\partial_\zeta g
  +\nabla_\Gamma g+O(\epsilon),\\
\nabla\cdot\boldsymbol A
&=\epsilon^{-1}\partial_\zeta A_n
  +\kappa A_n+\nabla_\Gamma\cdot\boldsymbol A_\tau
  +O(\epsilon),\\
\nabla^2g
&=\epsilon^{-2}\partial_{\zeta\zeta}g
  +\epsilon^{-1}\kappa\,\partial_\zeta g+O(1),\\
\partial_t g
&=-\epsilon^{-1}V_{\mathrm{int}}\partial_\zeta g+O(1).
\end{align}
\end{subequations}
Here the normal and tangential components of $\boldsymbol A$ are $A_n=\boldsymbol A\cdot\hat{\boldsymbol n}$ and $\boldsymbol A_\tau=\boldsymbol A-A_n\hat{\boldsymbol n}$, and $V_{\mathrm{int}}=\boldsymbol v_{\mathrm{int}}\cdot \hat{\boldsymbol n}$ is the normal interface velocity. The normal, curvature, and interfacial velocity are evaluated at the normal projection onto $\Gamma(t)$, and $\nabla_\Gamma$ acts on the tangential coordinates $\boldsymbol s$ at fixed $\zeta$.
The Laplacian is retained through order $\epsilon^{-1}$; its $O(1)$ remainder includes tangential derivatives and
further geometric corrections. The time derivative separates interface translation from the bounded explicit time dependence and tangential-coordinate motion.

We integrate the leading inner conservation laws across the diffuse layer and match the limits $\zeta\to-\infty$ and $\zeta\to+\infty$ to the liquid and gas outer fields, respectively. For a monotone interfacial profile connecting the bulk values $\phi=1$ and $\phi=0$, the localization $\delta_\epsilon=|\nabla\phi|$ tends to a surface delta distribution concentrated on $\Gamma(t)$ as $\xi\to 0$. The integrated balances relate the jumps in normal mass flux relative to the moving interface to the corresponding integrated phase-change sources. These interfacial mass balances are compared below with the two-sided SI model in Appendix~\ref{Sec:App-SI-General}.
 
\emph{(1) Total mass conservation and Stefan flow (normal-velocity jump).} The leading-order $O(\epsilon^{-1})$ inner balance of Eq.~\eqref{Eq:DI-rhoit2-rhot} reads
\begin{equation}\label{Eq:SharpLimit-RhoInner-Rewrite}
-V_{\mathrm{int}}\partial_\zeta \rho^{\mathrm i}
+\partial_\zeta\!\left(\rho^{\mathrm i}\, v^{\mathrm i}_n\right)=0,
\end{equation}
or equivalently
$\partial_\zeta\!\left[\rho^{\mathrm i}\,(\boldsymbol v^{\mathrm i}-\boldsymbol v_{\mathrm{int}})\!\cdot\!\hat{\boldsymbol n}\right]=0$, where $(\cdot)^{\mathrm{i}}$ denotes an inner field and $v^{\mathrm i}_n=\boldsymbol v^{\mathrm i}\!\cdot\!\hat{\boldsymbol n}$. Thus, $\rho^{\mathrm i}(\boldsymbol v-\boldsymbol v_{\mathrm{int}})\!\cdot\!\hat{\boldsymbol n}$, the normal mass flux relative to the moving interface, is independent of $\zeta$ at leading order. This is the same statement obtained by applying the Reynolds transport theorem to a thin pillbox control volume moving with $\Gamma(t)$. Integrating Eq.~\eqref{Eq:SharpLimit-RhoInner-Rewrite} across the inner layer $\zeta\in(-\infty,+\infty)$ and matching its outer limits gives
\begin{equation}\label{Eq:SharpLimit-JumpMass-Rewrite}
\Big[\rho\,(\boldsymbol v-\boldsymbol v_{\mathrm{int}})\!\cdot\!\hat{\boldsymbol n}\Big]_{-\infty}^{+\infty}=0,
\qquad\text{or,}\qquad
\rho_{\mathrm{g0}}(\boldsymbol v_{\mathrm g}-\boldsymbol v_{\mathrm{int}})\!\cdot\!\hat{\boldsymbol n}
=\rho_{\mathrm{l0}}(\boldsymbol v_{\mathrm l}-\boldsymbol v_{\mathrm{int}})\!\cdot\!\hat{\boldsymbol n}
\equiv j,
\end{equation}
where $j$ is the interfacial mass flux, measured per unit interfacial area and time.

\emph{(2) Liquid mass balance and integrated phase-change flux.}
We use the same symbol for the leading diffuse-layer representation, $J_{\mathrm{ev}}(\zeta,\boldsymbol s,t)$, and its sharp-interface value, $J_{\mathrm{ev}}(\boldsymbol s,t)$. The latter is defined by integrating the localized phase-change source across the layer:
\begin{equation}\label{Eq:SharpLimit-IntegratedSource}
J_{\mathrm{ev}}(\boldsymbol s,t) =\int_{-\infty}^{\infty} J_{\mathrm{ev}}(\zeta,\boldsymbol s,t)
|\phi_0'(\zeta)|\,d\zeta. 
\end{equation}
For a monotone leading profile, $\int_{-\infty}^{\infty}|\phi_0'|\,d\zeta =\phi_0(-\infty)-\phi_0(+\infty)=1$. Thus, an extension that is constant in the normal direction has the same value throughout the layer and on the sharp interface. The integration is through the interface thickness at fixed surface position $\boldsymbol s$. Using the inner operators in Eq.~\eqref{Eq:SharpLimit-Operators},
the phase balance contains the relative normal flux because interface translation contributes $-V_{\mathrm{int}}\epsilon^{-1}\partial_\zeta\phi^{\mathrm i}$. Integrating across the layer, and assuming no leading integrated contribution from tangential relative phase transport, gives 
\begin{equation}\label{Eq:SharpLimit-PhiIntegrated-Rewrite}
\left[\phi(\boldsymbol v-\boldsymbol v_{\mathrm{int}})\cdot\hat{\boldsymbol n}+\boldsymbol j_\phi\cdot\hat{\boldsymbol n}\right]_{-\infty}^{+\infty}=-\frac{1}{\rho_{\mathrm{l0}}}\int_{-\infty}^{\infty}J_{\mathrm{ev}}(\zeta,\boldsymbol s,t)|\phi_0'|\,d\zeta=-\frac{J_{\mathrm{ev}}(\boldsymbol s,t)}{\rho_{\mathrm{l0}}}.
\end{equation}
At leading order, the normal phase-diffusion term contributes through a total $\zeta$-derivative. We assume that the normal phase-diffusion flux vanishes on both the liquid and gas sides when the inner solution matches the bulk fields, i.e., $\boldsymbol j_\phi\cdot\hat{\boldsymbol n}\to0$ as $\zeta\to\pm\infty$. Its contribution to the integrated balance is therefore $[\boldsymbol j_\phi\cdot\hat{\boldsymbol n}]_{-\infty}^{+\infty}=0$. For degenerate mobility, this follows from $M(\phi)\to0$ provided that the outer driving forces remain bounded at the order retained here; the condition must be checked against the chosen mobility and asymptotic scaling~\cite{LeeMunchSuli2016}. For constant mobility, the same zero-flux condition must be established separately from the outer solution and matching.  Under this assumption, the jump on the left of Eq.~\eqref{Eq:SharpLimit-PhiIntegrated-Rewrite} reduces to $-(\boldsymbol v_{\mathrm l}-\boldsymbol v_{\mathrm{int}}) \cdot\hat{\boldsymbol n}$ because $\phi(+\infty)=0$ and $\phi(-\infty)=1$. Hence,
\begin{equation}\label{Eq:SharpLimit-jEvDef-Rewrite}
J_{\mathrm{ev}} =\rho_{\mathrm{l0}} (\boldsymbol v_{\mathrm l}-\boldsymbol v_{\mathrm{int}}) \cdot\hat{\boldsymbol n}.
\end{equation}
Combining Eq.~\eqref{Eq:SharpLimit-jEvDef-Rewrite} with Eq.~\eqref{Eq:SharpLimit-JumpMass-Rewrite} immediately gives the continuity of the phase-change mass flux,
\begin{subequations}\label{Eq:SharpLimit-StefanFlow}
\begin{equation}\label{Eq:SharpLimit-jEvFluxContinuity-Rewrite}
J_{\mathrm{ev}}
=\rho_{\mathrm{l0}}(\boldsymbol v_{\mathrm l}-\boldsymbol v_{\mathrm{int}})\!\cdot\!\hat{\boldsymbol n}
=\rho_{\mathrm{g0}}(\boldsymbol v_{\mathrm g}-\boldsymbol v_{\mathrm{int}})\!\cdot\!\hat{\boldsymbol n},
\end{equation}
which identifies $j\equiv J_{\mathrm{ev}}$ in preceding total-mass jump condition~\eqref{Eq:SharpLimit-JumpMass-Rewrite}. 
Eliminating $\boldsymbol v_{\mathrm{int}}\!\cdot\!\hat{\boldsymbol n}$ yields the Stefan-flow (normal-velocity jump) condition~\eqref{Eq:SI-Jumpv} of the SI model:
\begin{equation}\label{Eq:SharpLimit-StefanFlow-Rewrite}
(\boldsymbol v_{\mathrm g}-\boldsymbol v_{\mathrm l})\!\cdot\!\hat{\boldsymbol n}
=J_{\mathrm{ev}}\left(\frac{1}{\rho_{\mathrm{g0}}}-\frac{1}{\rho_{\mathrm{l0}}}\right).
\end{equation}
\end{subequations} 

\emph{(3) Solvent-vapor balance and Stefan relation.}
Integrating Eq.~\eqref{Eq:DI-Dyn-ct} across the layer with the same source definition gives
\begin{equation}\label{Eq:SharpLimit-cIntegrated}
\left[c(1-\phi)(\boldsymbol v-\boldsymbol v_{\mathrm{int}})\cdot\hat{\boldsymbol n}-(1-\phi)D_{\mathrm v}\nabla c\cdot\hat{\boldsymbol n}\right]_{-\infty}^{+\infty}=\frac{1}{\rho_{\mathrm{g0}}} \int_{-\infty}^{\infty}J_{\mathrm{ev}}(\zeta,\boldsymbol s,t)|\phi_0'|\,d\zeta =\frac{J_{\mathrm{ev}}(\boldsymbol s,t)}{\rho_{\mathrm{g0}}}.
\end{equation}
The liquid-side contribution vanishes provided the flux remains regular as $1-\phi\to0$. On the gas side the concentration matches $c_{\mathrm{int}}$. With the convention in Eq.~\eqref{Eq:SharpLimit-IntegratedSource}, the resulting interface condition is
\begin{equation}\label{Eq:SharpLimit-StefanRelation1}
c_{\mathrm{int}}(\boldsymbol{v}_{\mathrm{g}}  - \boldsymbol{v}_{\mathrm{int}})\cdot \hat{\boldsymbol{n}} - D_{\mathrm{v}}\nabla c\cdot\hat{\boldsymbol{n}}\big|_{\Gamma(t)}=\frac{J_{\mathrm{ev}}}{\rho_{\mathrm{g0}}}.
\end{equation}
Using Eq.~\eqref{Eq:SharpLimit-jEvFluxContinuity-Rewrite}, we obtain the Stefan relation in Eq.~\eqref{Eq:App-SI-StefanRelation} of the SI model:
\begin{equation}\label{Eq:SharpLimit-StefanRelation3}
J_{\mathrm{ev}}
=\frac{-\rho_{\mathrm{g0}}D_{\mathrm{v}}\nabla c\cdot\hat{\boldsymbol{n}}\big|_{\Gamma(t)}}{1-c_{\mathrm{int}}}.
\end{equation}

\emph{(4) Kinematic condition for the interface}. Using Eq.~\eqref{Eq:SharpLimit-jEvFluxContinuity-Rewrite} gives $\boldsymbol{v}_{\mathrm{int}}\cdot \hat{\boldsymbol{n}} = \boldsymbol{v}_{\mathrm{l}}\cdot \hat{\boldsymbol{n}} -{J_{\mathrm{ev}}}/{\rho_{\mathrm{l0}}}$, 
which is the sharp-interface kinematic condition used in the SI model. In the height-function representation $z=h(x,y,t)$ this yields the form of evolution equation~\eqref{Eq:SI-BC3} presented in the Appendix~\ref{Sec:App-SI-General}:
\begin{equation}\label{Eq:SharpLimit-Kinematic}
\partial_t h = \left(\boldsymbol{v}_{\mathrm{l}}\cdot \hat{\boldsymbol{n}} - \frac{J_{\mathrm{ev}}}{\rho_{\mathrm{l0}}}\right)\sqrt{1+|\nabla_\parallel h|^2}.
\end{equation}

\emph{(5) Interfacial stress balance and Korteweg stress.} In the DI momentum equation [Eq.~\eqref{Eq:DI-Dyn-Stokes}], the reversible body-force density $-\phi \nabla \hat{\mu}_{\phi}$ can be regrouped into $\nabla\cdot\boldsymbol\sigma^{K}$
with the capillary (Korteweg-type) stress defined via $\boldsymbol\sigma^{K}
\equiv 
\left(f+\frac{1}{2}K|\nabla\phi|^2-\phi\hat{\mu}_\phi\right)\boldsymbol I
-K\,\nabla\phi\otimes\nabla\phi$.

At fixed physical surface tension,
$a=6\sqrt2\gamma/\epsilon$ and $K=6\sqrt2\gamma\epsilon$.
The leading interfacial capillary stress is therefore
$O(\gamma/\epsilon)$ and integrates to a finite surface stress.
Keeping $K$ fixed while decreasing $\epsilon$ would instead change
the surface tension and would not define this fixed-parameter limit.

Since $\nabla\phi^{\mathrm i}=O(\epsilon^{-1})$ and $K=O(\epsilon)$ at fixed $\gamma$, the leading capillary stress is $O(\gamma/\epsilon)$. For an equilibrated inner profile its integrated contribution gives the capillary surface force~\cite{Anderson1998,Lowengrub1998,AbelsGarckeGruen2012}. The independent two-sided comparison problem neglects inertial recoil and excess interfacial viscous stress and uses the traction balance
\begin{equation}\label{Eq:SharpLimit-TractionJump}
\big[\boldsymbol\sigma\cdot\hat{\boldsymbol n}\big]_{-\infty}^{+\infty}
=\gamma\,\kappa\,\hat{\boldsymbol n}-\nabla_{\tau}\gamma, \qquad \text{or}, \qquad
(\boldsymbol{\sigma}_{\mathrm{g}}-\boldsymbol{\sigma}_{\mathrm{l}})\cdot\hat{\boldsymbol{n}}
=\gamma \kappa \hat{\boldsymbol{n}}-\nabla_\tau \gamma
\end{equation}
where $\boldsymbol\sigma_\alpha=-P_\alpha\boldsymbol I+\eta_\alpha[\nabla\boldsymbol v_\alpha+(\nabla\boldsymbol v_\alpha)^{\mathrm T}]$ for $\alpha\in\{\mathrm l,\mathrm g\}$, and $\gamma=(K/\epsilon)\int_{-\infty}^{\infty}(\partial_\zeta\phi_0)^2\,d\zeta=\sqrt2\,a\epsilon/12$. Here $\kappa$ is the sum of the principal curvatures and $\gamma$ is constant. Neglecting recoil requires $J_{\mathrm{ev}}^2(1/\rho_{\mathrm{g0}}-1/\rho_{\mathrm{l0}})$ to be small compared with the relevant stress scale. This condition must be checked for the prescribed benchmark parameters; it does not follow from a small liquid recession speed alone.

\emph{(6) Tangential velocity continuity.} 
The two-sided SI model requires, in addition to the traction balance, a constitutive statement about interfacial slip. In the present DI formulation, no explicit interfacial-slip mechanism is incorporated. This is consistent with the case of a clean liquid–gas interface in the absence of a distinct surface rheology and a prescribed interfacial friction law. Furthermore, the viscosity field $\eta(\phi)$ remains finite across the entire diffuse interfacial layer.
As a consequence, the leading-order \emph{tangential} inner momentum balance reduces to a one-dimensional shear-diffusion form along the normal coordinate,
$\partial_\zeta\!\big(\eta(\phi^{\mathrm i})\,\partial_\zeta \boldsymbol v^{\mathrm i}_{\tau}\big)=0$,
up to higher-order curvature and tangential-gradient corrections.
Boundedness of the shear stress and the fact that $\partial_\zeta \boldsymbol v^{\mathrm i}_{\tau}\to \boldsymbol 0$ as $\zeta\to\pm\infty$ imply the integration constant is zero, hence $\partial_\zeta \boldsymbol v^{\mathrm i}_{\tau}=0$ at leading order and the tangential velocity approaches the same limit on both sides.
Matching to the outer (bulk) solutions therefore yields the no-slip interfacial condition
\begin{equation}\label{Eq:SharpLimit-TangVel} 
{\boldsymbol v}_{{\mathrm l},\tau}={\boldsymbol v}_{{\mathrm g},\tau}={\boldsymbol v}_{\mathrm{int},\tau}.
\end{equation}
Here, since the tangential component of the geometric interface velocity corresponds to a reparameterization of the surface, we have chosen ${\boldsymbol v}_{\mathrm{int},\tau}$ to coincide with this common value. Note that interfacial slip may become relevant for surfactant-laden interfaces with nontrivial surface rheology, in which case Eq.~\eqref{Eq:SharpLimit-TangVel} should be replaced by an appropriate interfacial constitutive law that can be derived by adding a relevant quadratic term in the dissipation functional $\Phi$. 

\emph{(7) Interfacial kinetics and curvature.}
We distinguish the full constitutive law~\eqref{Eq:DI-Parent-J} from the reduced law~\eqref{Eq:DI-jev} used in the calculations. A capillary contribution to the integrated reduced source can be identified under a locally equilibrated leading profile. In the inner coordinates,
\begin{equation}\label{Eq:SharpLimit-LaplacianExpand}
\nabla^2\phi^{\mathrm i}=\epsilon^{-2}\partial_{\zeta\zeta}\phi^{\mathrm i}
+\epsilon^{-1}\kappa\partial_\zeta\phi^{\mathrm i}+O(1).
\end{equation}
Let $W(\phi)=f(\phi)/a$, $\phi^{\mathrm i}=\phi_0+\epsilon\phi_1+\cdots$, and
$\mathcal L=-\partial_{\zeta\zeta}+W''(\phi_0)$. At fixed $a\epsilon=6\sqrt2\gamma$, the bounded leading chemical potential is
$\hat\mu_{\phi,0}^{\mathrm i}=a\epsilon(\mathcal L\phi_1-\kappa\phi_0')$.
The equilibrium profile satisfies $\mathcal L\phi_0'=0$. Multiplication by $-\phi_0'$ and integration, with matching conditions that make the integration-by-parts boundary terms vanish, therefore yield
\begin{equation}\label{Eq:SharpLimit-GibbsThomson}
\int_{-\infty}^{\infty}\hat\mu_{\phi,0}^{\mathrm i}|\phi_0'|\,d\zeta
=a\epsilon\kappa\int_{-\infty}^{\infty}(\phi_0')^2\,d\zeta
=\gamma\kappa.
\end{equation}
This weighted identity does not generally determine the chemical potential at the $\phi=1/2$ contour. If $c$ has a common leading value $c_{\mathrm{int}}$ throughout the active source layer, integration of the reduced law gives
\[
J_{\mathrm{ev}}=k_{\mathrm{ev}}\left[c_{\mathrm{sat}}(1+\ell_{\mathrm K}\kappa)-c_{\mathrm{int}}\right]
\]
for its thermodynamically linked coefficient. An independently prescribed numerical curvature coefficient requires the corresponding prescribed Kelvin length $\ell_{\mathrm K}$ instead. This inference concerns the integrated source; it does not establish the viscous thin-interface limit. 

For the full thermodynamic comparison, we instead use the independent SI variation in Appendix~\ref{Sec:App-SI-General}. Neglecting normal viscous stresses and recoil gives $P_{\mathrm l}=P_{\mathrm g}+\gamma\kappa$ and
\begin{equation}\label{Eq:SI-jev-Onsager}
J_{\mathrm{ev}}=-\mathcal K_{\mathrm{ev}}\Delta\mu_\Gamma,\qquad
\Delta\mu_\Gamma=\nu_{\mathrm g}(\mu_c-\Pi_{\mathrm c}+P_{\mathrm g})
-\nu_{\mathrm l}(P_{\mathrm g}+\gamma\kappa).
\end{equation}
Here $\mathcal K_{\mathrm{ev}}=M_{\mathrm{ev}}\rho_{\mathrm{l0}}/m$, $\nu_\alpha=m/\rho_{\alpha0}$, and $P_{\mathrm g}$ is the mechanical gas gauge pressure relative to $p_{\mathrm{atm}}$. The affinity is per molecule, with $\mu_c$ and $\Pi_{\mathrm c}$ evaluated at $c_{\mathrm{int}}$. At zero gas gauge pressure $P_{\mathrm g}=0$, the dilute-gas free energy in Eq.~\eqref{Eq:DI-F} gives the equilibrium relation $\ln(c_{\mathrm{int}}/c_{\mathrm{sat}})-(c_{\mathrm{int}}-c_{\mathrm{sat}})=\ell_{\mathrm K}\kappa$.
The classical exponential Kelvin relation follows at leading dilute order after dropping the second term. Neglecting a gauge-pressure correction requires it to be small relative to the driving terms retained.

In particular, the equilibrium condition $\Delta\mu_{\Gamma}=0$ (with $J_{\mathrm{ev}}=0$), using the logarithmic vapor chemical potential, gives the classical curvature-induced Kelvin/Gibbs--Thomson shift of the local saturation condition 
\begin{equation}\label{Eq:SI-csateq-Kelvin}
c_{\mathrm{sat}}^{\mathrm{eq}}(\kappa)
\simeq
c_{\mathrm{sat}}\exp(\ell_{\mathrm K}\kappa),
\end{equation}
that is, a positively curved interface requires a larger vapor fraction to arrest evaporation. Here, we retain the leading dilute-vapor thermodynamics and neglect the gas gauge-pressure correction to the chemical-potential balance. We define the Kelvin length and the dimensionless Kelvin parameter by
\begin{equation}\label{Eq:SharpLimit-KelvinLength}
\ell_{\mathrm K}\equiv \frac{\gamma\nu_{\mathrm l}}{k_{\mathrm B}T},
\qquad
\varepsilon_{\mathrm K}\equiv\ell_{\mathrm K}\kappa,
\end{equation}
with $\ell_{\mathrm K}\simeq 0.5~\mathrm{nm}$ for water at $T\simeq 293~\mathrm K$.
For the reduced phase-change law with the physical Kelvin length, the logarithmic vapor chemical potential is replaced by $\mu_{\mathrm c}^{\mathrm{kin}}=(k_{\mathrm B}T/\nu_{\mathrm g})(c/c_{\mathrm{sat}}-1)$. Under the same profile-equilibration and matching assumptions, its corresponding equilibrium fraction is
\begin{equation}\label{Eq:SI-csateq-Kelvin-linear}
c_{\mathrm{sat}}^{\mathrm{eq,lin}}(\kappa)
=c_{\mathrm{sat}}(1+\ell_{\mathrm K}\kappa)
=c_{\mathrm{sat}}(1+\varepsilon_{\mathrm K}).
\end{equation}
This linear relation agrees with Eq.~\eqref{Eq:SI-csateq-Kelvin} to first order in $\varepsilon_{\mathrm K}$ when $|\varepsilon_{\mathrm K}|\ll1$.
For the logarithmic comparison law, linearization about the local curvature-shifted equilibrium, $c_{\mathrm{int}}\simeq c_{\mathrm{sat}}^{\mathrm{eq}}$, gives to leading order:
\begin{equation}\label{Eq:SharpLimit-HKwithCurvature}
J_{\mathrm{ev}}
\approx \bar{k}_{\mathrm{ev}} \big(c_{\mathrm{sat}}^{\mathrm{eq}}-c_{\mathrm{int}}\big), \qquad
\bar{k}_{\mathrm{ev}}\equiv  (1+\alpha_\rho)M_{\mathrm{ev}}k_{\mathrm{B}} T\,\nu_{\mathrm{g}}^{-1}(c_{\mathrm{sat}}^{\mathrm{eq}})^{-1}
\end{equation}
In the first-order approximation, $|\ell_{\mathrm K}\kappa| \ll 1-\mathcal H$ makes the Kelvin shift small compared with ambient undersaturation. At fixed $c_{\mathrm{int}}$, the relevant comparison is with the local kinetic deficit. For $|\ell_{\mathrm K}\kappa|\ll 1$ and $|c_{\mathrm{sat}}^{\mathrm{eq}}-c_{\mathrm{sat}}| \ll |c_{\mathrm{sat}}-c_{\mathrm{int}}|$, Eq.~\eqref{Eq:SharpLimit-HKwithCurvature} reduces to
\begin{equation}\label{Eq:SharpLimit-HK}
J_{\mathrm{ev}}\approx k_{\mathrm{ev}} (c_{\mathrm{sat}}-c_{\mathrm{int}}),\qquad
k_{\mathrm{ev}}\equiv  (1+\alpha_\rho)M_{\mathrm{ev}}k_{\mathrm{B}} T\,\nu_{\mathrm{g}}^{-1}c_{\mathrm{sat}}^{-1}.
\end{equation}
Here $k_{\mathrm{ev}}$ is a mass-flux conductance, with units $\mathrm{kg\,m^{-2}\,s^{-1}}$. Its conversion from a pressure-based Hertz--Knudsen relation depends on the concentration convention~\cite{Persad2016HK}. For an ideal binary gas with vapor and carrier molar masses $M_{\mathrm v}$ and $M_{\mathrm a}$,
\[
p_{\mathrm v}(c)=p_{\mathrm g}\frac{cM_{\mathrm a}}{M_{\mathrm v}+c(M_{\mathrm a}-M_{\mathrm v})},\qquad
k_{\mathrm{ev}}=\alpha_{\mathrm{ev}}\sqrt{\frac{m_{\mathrm v}}{2\pi k_{\mathrm B}T}}
\left.\frac{dp_{\mathrm v}}{dc}\right|_{c_{\mathrm{sat}}},
\] 
where $p_{\mathrm g}=p_{\mathrm{atm}}+P_{\mathrm g}$ is the absolute total gas pressure, $m_{\mathrm v}$ is the vapor molecular mass, and $\alpha_{\mathrm{ev}}$ is the accommodation coefficient. Thus, $dp_{\mathrm v}/dc\simeq p_{\mathrm g}M_{\mathrm a}/M_{\mathrm v}$ in the dilute limit. The simpler factor $p_{\mathrm g}$ applies to a mole fraction, or to equal molecular masses. The benchmark conductances below are prescribed inputs and are not inferred accommodation coefficients for a calibrated water--air system.

\subsubsection{Sharp-interface reduction of the DI Rayleighian}

We note that the sharp-interface (thin-interface) reduction of our
diffuse-interface (DI) formulation can also be examined directly at
the level of the Rayleighian, $\mathcal R$. Rather than repeating a
full matched-asymptotic expansion of the Euler--Lagrange equations,
we identify the limiting bulk and interfacial contributions to the
free energy, dissipation, and constraints. This gives a variational
interpretation of the two-sided sharp-interface (SI) comparison
model in Appendix~\ref{Sec:App-SI-General}.
Accordingly, we consider the DI Rayleighian $\mathcal R$ in
Eq.~\eqref{Eq:DI-R}, together with $\mathcal F[\phi,q]$ and
$\Phi[\boldsymbol v,\boldsymbol j_\phi,\boldsymbol j_{\mathrm c},
J_{\mathrm{ev}}]$ in Eqs.~\eqref{Eq:DI-F} and~\eqref{Eq:DI-Phi}.
Let $\Gamma(t)$ denote the limiting interface and $\mathcal D$ its
signed-distance function, with $\mathcal D>0$ in the gas and
$\mathcal D<0$ in the liquid. In a tubular neighborhood of the
interface, $|\nabla\mathcal D|=1$. We use the same profile coordinate
$\zeta=\mathcal D/\epsilon$ as in the inner expansion, with
$\xi=5\epsilon$, and assume
\begin{equation}\label{Eq:inner-ansatz}
\phi(\boldsymbol r,t)
=\tilde\phi(\zeta)+O(\epsilon/H),
\end{equation}
where $\tilde\phi(-\infty)=1$ and $\tilde\phi(+\infty)=0$.
For this leading profile, the chain rule gives
$|\nabla\tilde\phi(\mathcal D/\epsilon)|
=\delta_\epsilon(\mathcal D)|\nabla\mathcal D|$, where
$\delta_\epsilon(u)=\epsilon^{-1}|\tilde\phi'(u/\epsilon)|$.
If $\tilde\phi$ is monotone, then
$\int_{-\infty}^{\infty}\delta_\epsilon(u)\,du
=\int_{-\infty}^{\infty}|\tilde\phi'(\zeta)|\,d\zeta=1$.
Thus $|\nabla\phi|\rightharpoonup\delta_\Gamma$ and
$\nabla\phi\rightharpoonup-\hat{\boldsymbol n}\delta_\Gamma$
as $\epsilon/H\to0$.
The reduction of DI volume integrals to SI surface integrals
follows from the coarea theorem. For an integrable function
$g(\boldsymbol r)$,
\begin{equation}\label{Eq:coarea}
\int_\Omega g(\boldsymbol r)|\nabla\mathcal D|\,dV 
=\int_{-\infty}^{\infty}
\left(\int_{\mathcal D=u}g\,dA_u\right)du.
\end{equation}
Applying this identity to the leading profile in
Eq.~\eqref{Eq:inner-ansatz} gives, for a smooth test function $g$,
\begin{subequations}\label{Eq:coarea2}
\begin{equation}\label{Eq:coarea-gradphi}
\int_\Omega g|\nabla\phi|\,dV
\simeq\int_{-\infty}^{\infty}\delta_\epsilon(u)
\left(\int_{\mathcal D=u}g\,dA_u\right)du
\;\xrightarrow[]{\epsilon/H\to0}\;
\int_{\Gamma(t)}g\,dA.
\end{equation}
The bulk matching $1-\phi\to1$ in the gas and $1-\phi\to0$
in the liquid similarly gives
\begin{equation}\label{Eq:coarea-gas}
\int_\Omega g(1-\phi)\,dV
\;\xrightarrow[]{\epsilon/H\to0}\;
\int_{\Omega_{\mathrm g}(t)}g\,dV.
\end{equation}
\end{subequations}
Applying these limits to the DI free energy in
Eq.~\eqref{Eq:DI-F} yields
\begin{equation}
\mathcal F[\phi,q]\;\to\;\mathcal F_{\mathrm{SI}}[c,\Gamma]
=\int_{\Omega_{\mathrm g}(t)}f_{\mathrm g}(c)\,dV
+\gamma\int_{\Gamma(t)}dA.
\end{equation}
Here the surface tension is the one-dimensional interfacial
energy per unit area,
$\gamma=\int_{-\infty}^{\infty}
[f(\tilde\phi)+(K/2)(\partial_{\mathcal D}\tilde\phi)^2]
\,d\mathcal D$.
The equilibrium profile for
$f(\phi)=\tfrac14a\phi^2(\phi-1)^2$ is the tanh profile in
Eq.~\eqref{Eq:DI-Profile}, giving
$\gamma=\sqrt2\,a\epsilon/12$.
The limit is taken at fixed $\gamma$, with
$a=6\sqrt2\gamma/\epsilon$ and $K=6\sqrt2\gamma\epsilon$.
For a leading phase-change flux extended unchanged along the
interface normal, the localized kinetic dissipation reduces to
\begin{equation}
\int_\Omega
\frac{J_{\mathrm{ev}}^2|\nabla\phi|}
{2M_{\mathrm{ev}}\rho_{\mathrm{l0}}}\,dV
\;\to\;
\int_{\Gamma(t)}
\frac{J_{\mathrm{ev}}^2}
{2M_{\mathrm{ev}}\rho_{\mathrm{l0}}}\,dA.
\end{equation}
For concentration fields regular through the interfacial layer,
the gas-diffusion contribution reduces to its integral over
$\Omega_{\mathrm g}(t)$, while the regular outer viscous
contributions split over $\Omega_{\mathrm l}(t)$ and
$\Omega_{\mathrm g}(t)$.
Recovering the complete SI dissipation in
Eq.~\eqref{Eq:App-SI-Dissipation} additionally requires the
relative phase-transport dissipation and excess viscous
dissipation within the shrinking layer to vanish.
For a fixed nonzero Stefan velocity jump and finite positive
viscosity, this interfacial viscous contribution does not vanish
as the layer shrinks~\cite{SchreterFleischhacker2024}.
Finally, integrating the DI quasi-incompressibility constraint
across the interface, with vanishing matched outer relative
phase fluxes, gives the Stefan-flow jump
$(\boldsymbol v_{\mathrm g}-\boldsymbol v_{\mathrm l})
\cdot\hat{\boldsymbol n}
=J_{\mathrm{ev}}(1/\rho_{\mathrm{g0}}-1/\rho_{\mathrm{l0}})$.
The constituent balances also yield the Stefan relation and the interface kinematic condition in
Eqs.~\eqref{Eq:SharpLimit-StefanRelation3}
and~\eqref{Eq:SharpLimit-Kinematic}.
Together with the limiting capillary energy and localized
phase-change dissipation, these relations identify the
mass-transfer correspondence between the DI and SI descriptions.
Appendix~\ref{Sec:App-SI-General} formulates the two-domain SI
Rayleighian independently; its minimization gives the bulk
transport equations, capillary traction balance, and
interfacial kinetic law used for comparison with the DI model.

\subsection{Dimensional analysis and evaporation regimes} \label{Sec:SharpLimit-RegimeMap}

We now identify the dimensionless groups governing the two-sided SI model presented in Appendix~\ref{Sec:App-SI-General} and the reduced kinetic laws used for the benchmarks.


\emph{Timescales and mass-transfer regimes}. 
In the two-sided model for the evaporation or drying dynamics of pure solvent liquid into the binary gas mixture, there exist five major time scales:
(i) $\tau_{\mathrm{diff}}\sim H_{\mathrm{g}}^2/D_{\mathrm{v}}$, the characteristic diffusion time of solvent vapor in the gas region of characteristic dimension $H_{\mathrm{g}}$;
(ii) $\tau_{\mathrm{adv}} \sim H_{\mathrm{g}}/V_{\mathrm{g}}$, the characteristic advection time in the gas, with $V_{\mathrm{g}}$ a
characteristic (externally imposed or evaporation-induced) gas speed;
(iii) $\tau_{\mathrm{pc}}\sim\rho_{\mathrm{g0}}H_{\mathrm g}/k_{\mathrm{ev}}$, the interfacial phase-change equilibration time for the same reference gas domain;
(iv) $\tau_{\mathrm{vis}}\sim \rho_{\mathrm{l0}}h^2/\eta_{\mathrm{l}}$, viscous relaxation time in the liquid of characteristic dimension $h$ (\emph{e.g.}, film thickness or droplet radius);
(v) $\tau_{\mathrm{ev}} \sim \rho_{\mathrm{l0}}h/J_{\mathrm{ev}}$, the characteristic drying time with $J_{\mathrm{ev}}/\rho_{\mathrm{l0}}$ being a characteristic interface (normal) recession speed due to evaporation and $J_{\mathrm{ev}}$ the characteristic evaporation flux.
From the five timescales, four major dimensionless numbers can be defined as follows.
\begin{itemize}
\item The \emph{P{\'e}clet number}, $\mathrm{Pe}\equiv \tau_{\mathrm{diff}}/\tau_{\mathrm{adv}}\sim V_{\mathrm g} H_{\mathrm{g}}/D_{\mathrm{v}}$
(defined in the bulk gas phase). For $\mathrm{Pe} \ll 1$, advection acts on a much longer time than diffusion and the gas-phase
transport of vapor is diffusion-dominated; for $\mathrm{Pe} \gg 1$, diffusion acts on a much longer time than advection and
vapor transport is advection-dominated over the scale $H_{\mathrm g}$.

\item The \emph{Damk\"ohler number}, $\mathrm{Da}\equiv\tau_{\mathrm{diff}}/\tau_{\mathrm{pc}}\sim k_{\mathrm{ev}}H_{\mathrm g}/(\rho_{\mathrm{g0}}D_{\mathrm v})$, is the ratio of gas diffusion resistance to interfacial kinetic resistance. For dilute vapor and quasi-steady, diffusion-dominated gas transport, $\mathrm{Da}\gg1$ indicates rapid interfacial equilibration and diffusion control, while $\mathrm{Da}\ll1$ indicates rapid vapor diffusion and kinetic control. With forced convection the corresponding resistance ratio is $\mathrm{Da}/\mathrm{Sh}$, as discussed below. 
\item The \emph{evaporation P{\'e}clet number}, ${{\mathrm{Pe}}_{\mathrm{ev}}}=\tau_{\mathrm{diff}}/\tau_{\mathrm{ev}}
\sim J_{\mathrm{ev}} H_{\mathrm{g}}^2/(D_{\mathrm{v}}\rho_{\mathrm{l0}}h)$, compares vapor diffusion to interface recession. For ${{\mathrm{Pe}}_{\mathrm{ev}}}\ll 1$, the vapor diffusion is much faster than the interface recession, so the coupled SI problem is quasi-static on $\tau_{\mathrm{diff}}$ (``slow'' evaporation). For ${{\mathrm{Pe}}_{\mathrm{ev}}}\gtrsim 1$, vapor transport and interface recession occur on comparable times and the evolution is intrinsically unsteady (``fast'' evaporation). For typical solvents in ambient air, $\rho_{\mathrm{g0}}/\rho_{\mathrm{l0}} \sim 10^{-3}$ together with $c_{\mathrm{sat}}\ll 1$ often implies ${\mathrm{Pe}}_{\mathrm{ev}}\ll 1$, and we restrict attention to this slow-evaporation limit throughout.
  
\item The \emph{evaporation number}, ${\mathrm{Ev}}=\tau_{\mathrm{vis}}/\tau_{\mathrm{ev}}\sim J_{\mathrm{ev}}h/\eta_{\mathrm l}$, compares liquid momentum diffusion with interface recession. For $\mathrm{Ev}\ll1$, momentum diffusion across the liquid scale $h$ is fast compared with recession; this condition supports a quasi-steady viscous response when convective inertia is also negligible. It does not by itself quantify capillary shape relaxation. For $\mathrm{Ev}\gtrsim1$, unsteady momentum and recession must be considered together.
\end{itemize} 
Taken together, $(\mathrm{Pe}, \mathrm{Da},{\mathrm{Pe}}_{\mathrm{ev}}, {\mathrm{Ev}})$ provides a compact \emph{mass-transfer} classification: $\mathrm{Pe}$ selects diffusion- versus advection-dominated gas transport; $\mathrm{Da}$ selects diffusion- versus kinetic-limited interfacial mass transfer;  ${\mathrm{Pe}}_{\mathrm{ev}}$ and $\mathrm{Ev}$ identify slow and fast evaporation, and select quasi-static versus unsteady coupling through interface recession.

\begin{figure}[t]
\centering
\includegraphics[width=\linewidth]{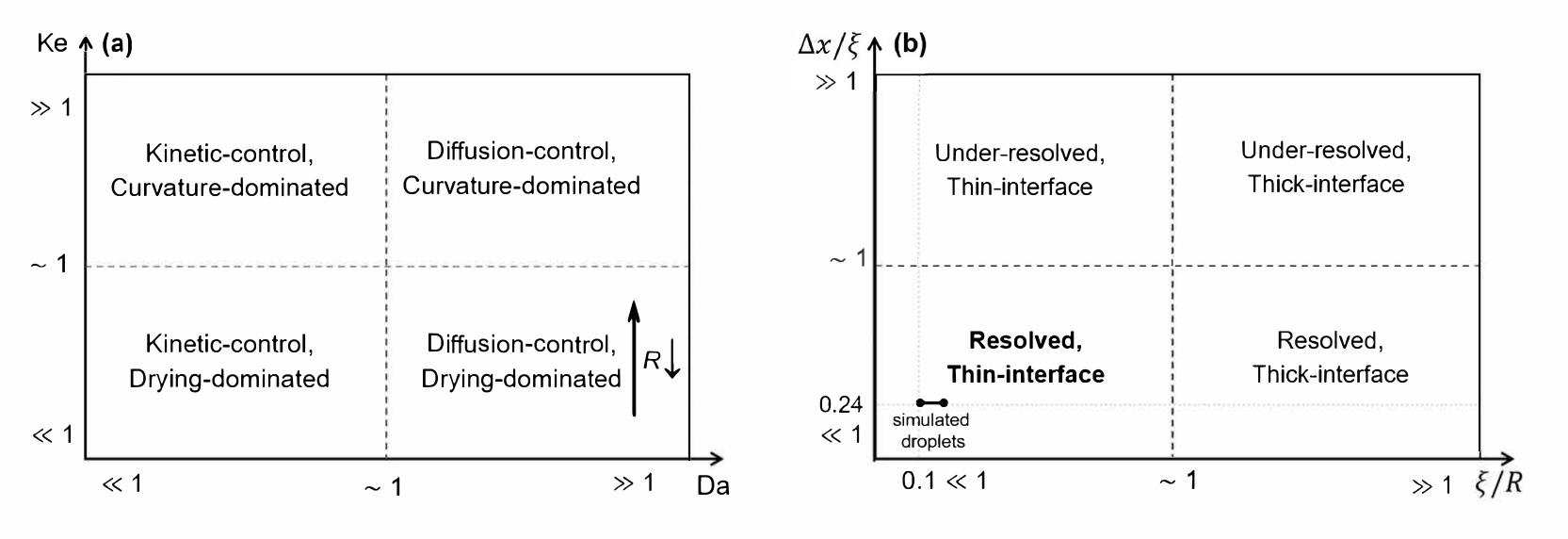}
\caption{Schematic evaporation regimes and numerical resolution for the diffuse-interface model. (a) Four limiting evaporation regimes classified by $(\mathrm{Da},\mathrm{Ke})$ for a convex interface (of curvature radius $R>0$) evaporating into an undersaturated gas ($0<\mathcal H<1$), with quasi-steady vapor transport and negligible imposed gas convection. The limits $\mathrm{Da}\ll1$ and $\mathrm{Da}\gg1$ correspond to interfacial-kinetic-control and gas-diffusion-control evaporation, respectively. The limits $\mathrm{Ke}\ll1$ and $\mathrm{Ke}\gg1$ correspond to drying-dominated (ambient-undersaturation-dominated) and curvature-dominated thermodynamic driving. Dashed lines indicate order-one crossovers. For the reduced concentration law, quantitative curvature effects are measured by $\mathrm{Ke}_c$ in Eq.~\eqref{Eq:Regime-KelvinConcentration}. The $R\downarrow$ arrow marks increasing curvature influence;
it is not the full shrinking-droplet trajectory that also depends on the geometry-dependent $\mathrm{Da}$.
(b) The ratios $\xi/R$ and $\Delta x/\xi$ describe interface thinness and spatial resolution in numerical computations, with $\xi=5\epsilon$ being the characteristic interface thickness. 
The black dashed lines indicate order-one separations between the schematic numerical regimes.
The vertical dotted line at $\xi/R=0.1$ is illustrative, and the horizontal dotted line at $\Delta x/\xi\simeq0.24$ marks the mesh ratio used in the reported cylindrical-droplet simulations; the black segment shows their range $\xi/R\approx0.13$--$0.22$. The quadrant labels are qualitative, and neither guide line
defines a universal accuracy threshold. Mesh and interface-thickness convergence must be assessed separately.}
\label{fig:regime_Da_Lambda}
\end{figure}

\emph{Curvature-sensitive thermodynamic driving.}
Unlike $\mathrm{Pe}$, $\mathrm{Da}$, ${\mathrm{Pe}}_{\mathrm{ev}}$, and ${\mathrm{Ev}}$, which arise as timescale ratios,
interfacial curvature enters through a thermodynamic balance: in the sharp-interface limit, curvature shifts the local equilibrium vapor state via the Kelvin (Gibbs--Thomson) correction (Eq.~\eqref{Eq:SI-csateq-Kelvin})~\cite{Thomson1871,Oron1997}. 
For an open system considered in this work with prescribed ambient humidity $\mathcal{H}$, it is natural to quantify the imposed far-field thermodynamic driving by the vapor chemical-potential offset
\begin{equation}\label{Eq:SharpLimit-Lambda}
\frac{\mu_{\mathrm{sat}}^{\mathrm{eq}}(\kappa)-\mu_{\mathrm{v}}^\infty}{k_{\mathrm B}T}
\approx 
-\ln\!\left[\frac{c_{\infty}}{c_{\mathrm{sat}}^{\mathrm{eq}}(\kappa)}\right]=
- \left(1+ {\mathrm{Ke}}  \right)\ln\mathcal H, 
\end{equation}
where we have used  $\mu_{\mathrm{sat}}^{\mathrm{eq}}(\kappa)=k_{\mathrm B}T \ln\left[c_{\mathrm{sat}}^{\mathrm{eq}}(\kappa)/c_{\mathrm{sat}}\right]$ and $\mu_{\mathrm{v}}^\infty=k_{\mathrm B}T \ln\left(c_\infty/c_{\mathrm{sat}}\right)$ with $c_{\mathrm{sat}}^{\mathrm{eq}}(\kappa)$ given in Eq.~\eqref{Eq:SI-csateq-Kelvin} and $c_\infty=c_{\mathrm{sat}}{\mathcal H}$ (for evaporation, ${\mathcal H} \in (0,1)$ and $\mu_{\mathrm{sat}}^{\mathrm{eq}}(\kappa)>\mu_{\mathrm{v}}^\infty$). The parameter ${\mathrm{Ke}}$ is another major dimensionless parameter: 
\begin{itemize}
\item The \emph{Kelvin number} or the \emph{curvature-to-dryness ratio}, ${\mathrm{Ke}} \equiv {\ell_{\mathrm{K}}\kappa}/{(-\ln\mathcal H)}= R_{\mathrm{K}} \kappa$, the ratio of the \emph{Kelvin radius} $R_{\mathrm{K}}\equiv \ell_{\mathrm K}/(-\ln{\mathcal H})$ to the local curvature radius $\kappa^{-1}$. The Kelvin length $\ell_{\mathrm{K}}$ is defined in Eq.~\eqref{Eq:SharpLimit-KelvinLength} and a Kelvin parameter can be defined via $\varepsilon_{\mathrm{K}}\equiv\ell_{\mathrm{K}}\kappa$. 
    The Kelvin number defined here compares contributions to a logarithmic
thermodynamic affinity. For the reduced concentration-difference law,
the ratio of curvature-induced to ambient concentration driving is
\begin{equation}\label{Eq:Regime-KelvinConcentration}
\mathrm{Ke}_c=
\frac{c_{\mathrm{sat}}^{\mathrm{eq}}-c_{\mathrm{sat}}}
     {c_{\mathrm{sat}}-c_\infty}.
\end{equation}
It equals $(e^{\varepsilon_{\mathrm K}}-1)/(1-\mathcal H)$
for exponential Kelvin equilibrium and
$\varepsilon_{\mathrm K}/(1-\mathcal H)$ for the linear closure.
It approaches $\mathrm{Ke}=\varepsilon_{\mathrm K}/(-\ln\mathcal H)$
when both $|\varepsilon_{\mathrm K}|\ll1$ and
$1-\mathcal H\ll1$.
Thus the thermodynamic regime map remains useful, but small
$\mathrm{Ke}$ alone does not bound the fractional effect of curvature
on a concentration-controlled rate at arbitrary humidity.
Neglecting curvature in that rate requires $\mathrm{Ke}_c\ll1$.
    
The Kelvin number compares contributions to the logarithmic thermodynamic affinity. For $\mathrm{Ke}\ll1$, ambient undersaturation dominates that affinity; neglecting curvature in a concentration-controlled rate additionally requires $\mathrm{Ke}_c\ll1$. The range $\mathrm{Ke}=O(1)$ is a crossover. The upper corners of Fig.~\ref{fig:regime_Da_Lambda}(a) denote $\mathrm{Ke}\gg1$, where curvature dominates the affinity. In the dilute weak-Kelvin, near-saturation limit these classifications agree with the concentration-driving comparison. Outside that limit, $\mathrm{Ke}_c$ must be reported separately.
However, when curvature radii $\kappa^{-1}$ approach nanoscales, one should reassess continuum, ideal-gas, and isothermal assumptions and the possible relevance of neglected physics. 
\end{itemize}


\emph{Evaporation regimes and regime maps.}
The groups $(\mathrm{Pe},\mathrm{Da},\mathrm{Ke},
\mathrm{Pe}_{\mathrm{ev}},\mathrm{Ev})$ organize transport and driving,
while the capillary number $\mathrm{Ca}=\eta_{\mathrm l}U/\gamma$,
density contrast $\alpha_\rho$, viscosity contrast
$\alpha_\eta=\eta_{\mathrm l}/\eta_{\mathrm g}-1$,
$c_{\mathrm{sat}}$, and geometric ratios specify the accompanying
hydrodynamic and geometric conditions. Here $U$ is a characteristic
liquid velocity; for a thin film, a relevant geometric ratio is
$h/L$, where $L$ is the lateral length scale.
For $\mathrm{Pe}_{\mathrm{ev}}\ll1$ and $\mathrm{Ev}\ll1$,
vapor diffusion and liquid momentum diffusion are fast compared with
recession. With negligible convective inertia and the remaining
conditions specified, the leading mass-transfer regimes can be
organized by $(\mathrm{Pe},\mathrm{Da},\mathrm{Ke})$.

Under forced gas convection, the gas-phase mass-transfer coefficient $k_{\mathrm g}$ depends on the imposed flow. For dilute vapor with a negligible Stefan-advection correction, it relates the evaporation mass flux to the gas-side concentration difference through $J_{\mathrm{ev}}\simeq\rho_{\mathrm{g0}}k_{\mathrm g} (c_{\mathrm{int}}-c_\infty)$. The Sherwood number $\mathrm{Sh}=k_{\mathrm g}H_{\mathrm g}/D_{\mathrm v}=k_{\mathrm g}/(D_{\mathrm v}/H_{\mathrm g})$ measures gas-phase mass transfer relative to the diffusion scale $D_{\mathrm v}/H_{\mathrm g}$. With $H_{\mathrm g}=H-h$ for a planar film or $H_{\mathrm g}=R\ln(R_{\mathrm e}/R)$ for the cylindrical reference, pure diffusion gives $k_{\mathrm g}=D_{\mathrm v}/H_{\mathrm g}$ and hence $\mathrm{Sh}=1$. The ratio of interfacial kinetic conductance to gas-phase mass-transfer conductance is $k_{\mathrm{ev}}/(\rho_{\mathrm{g0}}k_{\mathrm g})=\mathrm{Da}/\mathrm{Sh}$. At fixed $k_{\mathrm{ev}}$, increasing $\mathrm{Sh}$ reduces the gas-phase resistance and makes interfacial kinetic resistance relatively more important. The schematic map in Fig.~\ref{fig:regime_Da_Lambda}(a) is restricted to diffusion-dominated gas transfer ($\mathrm{Pe}\ll1$), negligible imposed or buoyancy-driven convection, and it uses the geometry-dependent gas diffusion resistance $H_{\mathrm g}/(\rho_{\mathrm{g0}}D_{\mathrm v})$ (with the dimension of inverse mass flux $J_{\mathrm{ev}}$) for the liquid film or cylindrical-droplet geometry defined above. In contrast, when imposed and buoyancy-driven gas flows are negligible and Stefan
flow supplies the dominant gas velocity, the normal-velocity jump
gives $V_{\mathrm g}\sim J_{\mathrm{ev}}/\rho_{\mathrm{g0}}$ for
$\rho_{\mathrm{l0}}\gg\rho_{\mathrm{g0}}$.
For a dilute, quasi-steady planar gas layer, the interfacial and
diffusive resistances then give
\begin{equation}\label{Eq:Regime-StefanPe}
J_{\mathrm{ev}}\simeq
\frac{\rho_{\mathrm{g0}}D_{\mathrm v}}{H_{\mathrm g}}
\frac{\mathrm{Da}}{1+\mathrm{Da}}
c_{\mathrm{sat}}(1-\mathcal H),
\qquad
\mathrm{Pe}\sim
\frac{J_{\mathrm{ev}}H_{\mathrm g}}{\rho_{\mathrm{g0}}D_{\mathrm v}}
\simeq\frac{\mathrm{Da}}{1+\mathrm{Da}}
c_{\mathrm{sat}}(1-\mathcal H)\ll1.
\end{equation}
Thus Stefan advection is tied to the evaporation flux and does not
supply an independent leading control parameter in this limit.
For a curved interface, the corresponding estimate uses
$c_{\mathrm{eq}}-c_\infty$ from the selected phase-change law
and the gas conductance for that geometry. Diluteness must remain
valid at the interface, including the Kelvin shift.

Under these slow-evaporation conditions, the two comparisons
$(\mathrm{Da},\mathrm{Ke})$ distinguish four limiting regimes:
interfacial or diffusive control of the rate, each combined with
ambient- or curvature-dominated logarithmic driving.
For the affine numerical law, $\mathrm{Ke}_c$ quantifies the
corresponding concentration-driving crossover. Curvature-dominated
evaporation can occur with a small absolute Kelvin shift when the
ambient gas is sufficiently close to saturation.

At fixed ambient and material conditions, droplet shrinkage changes
curvature and may also change the gas-transport conductance.
For the dilute, quasi-steady cylindrical reference problem in
Appendix~\ref{Sec:1D-Diff-quasi1D},
\begin{equation}\label{Eq:Regime-CylindricalTrajectory}
\mathrm{Da}(R)=
\frac{k_{\mathrm{ev}}R\ln(R_{\mathrm e}/R)}
     {\rho_{\mathrm{g0}}D_{\mathrm v}},
\qquad
\mathrm{Ke}(R)=
\frac{\ell_{\mathrm K}}{R(-\ln\mathcal H)}.
\end{equation}
Here $R$ is the droplet radius and $R_{\mathrm e}>R$ is the fixed
outer radius. The length $R\ln(R_{\mathrm e}/R)$ expresses the
diffusive resistance per unit droplet area; it is not the planar
diffusion distance used in the time-scale estimates above.
As $R$ decreases, $\mathrm{Ke}$ increases, whereas $\mathrm{Da}$
decreases only for $R<R_{\mathrm e}/e$ and increases for
$R>R_{\mathrm e}/e$. The trajectory therefore depends on the
outer transport geometry, even when material properties are fixed.

\emph{Numerical sharp-interface fidelity requirements in DI simulations.}
At finite interface thickness and spatial resolution, curvature effects
can be contaminated by diffuse-interface and discretization
errors~\cite{KarmaRappel1998,Echebarria2004,XuMeakin2008,
Jacqmin1999,Yue2004JFM}.
The ratios $\xi\kappa_*$ and $\Delta x/\xi$ characterize geometric
thinness and mesh resolution, respectively, where
$\kappa_*=\max_i|\kappa_i|$ is the largest absolute principal
curvature, whose inverse gives the smallest local radius of curvature.
A thin interface requires $\xi\kappa_*\ll1$, and the mesh must resolve
the interfacial profile.
The grid criterion in Eq.~\eqref{Eq:Numerics-MeshCriterion}
should be assessed by independently refining $\Delta x$ and $\xi$
at fixed physical parameters and checking the evaporation rate
and the radius or volume evolution, with $a$ and $K$ adjusted
together to keep $\gamma$ fixed.
Resolving a Kelvin effect additionally requires the numerical error
in the equilibrium vapor concentration to be small relative to
the Kelvin shift being measured.
For the linearized phase-change law used here, this requires
$|\delta c_{\mathrm{eq}}^{\mathrm{num}}|
\ll c_{\mathrm{sat}}|\ell_{\mathrm K}\kappa|$,
where $\delta c_{\mathrm{eq}}^{\mathrm{num}}$ denotes the
finite-thickness and discretization error relative to the
corresponding SI equilibrium concentration.
A droplet with $R=O(\xi)$ no longer has a thin interfacial layer relative to its size. In Cahn--Hilliard simulations, under-resolved droplets can shrink even in the absence of phase change~\cite{Chen2026PhaseField}.

The phase-field mobility must allow the local interfacial profile
to relax under advection and phase change, while keeping
additional changes in droplet size caused by phase-field diffusion
small on the evaporation time scale.
These requirements concern different length scales: relaxation
across the interface thickness and liquid redistribution over
the droplet scale.
Degenerate mobility alone does not eliminate all curvature-driven
diffusive motion~\cite{LeeMunchSuli2016}.
If vapor-mediated Ostwald ripening is studied, liquid redistribution
through evaporation, vapor transport, and condensation must be
distinguished from coarsening caused by the phase-field flux
$\boldsymbol j_\phi$.

For each mobility and numerical resolution, the liquid-content
balance should also be checked:
\begin{equation}\label{Eq:Regime-LiquidContentBalance}
\frac{d}{dt}\int_\Omega\phi\,dV
=-\frac{1}{\rho_{\mathrm{l0}}}
\int_\Omega J_{\mathrm{ev}}\delta_\epsilon\,dV,
\end{equation}
when the total liquid flux through the external boundary vanishes.
The left-hand side measures the change in liquid volume, while
the right-hand side is the volume loss prescribed by the integrated
phase-change source.
This check complements the radius measured from a selected
phase-field contour: maintaining the interface width alone does
not verify the liquid-volume loss.
Agreement with this balance checks conservation, whereas agreement
with SI predictions must be assessed separately.

\section{Uniform evaporation: Planar and cylindrical benchmarks}
\label{Sec:Benchmark}

\subsection{Evaporation mechanisms and scaling laws}
\label{Sec:Benchmark-Common}

We compare the diffuse-interface (DI) calculations with quasi-steady
sharp-interface (SI) solutions for planar liquid films and suspended
cylindrical droplets. These geometries distinguish the effects of
interfacial phase-change kinetics from those of gas-phase vapor
diffusion and evaporation-induced convection (Stefan flow). As a
planar film recedes, vapor diffuses across a widening gas gap.
For a sufficiently small cylindrical droplet, the gas diffusion
resistance per unit interfacial area instead decreases during
shrinkage, because the area available for radial diffusion increases
with distance from the droplet. The planar-film calculations provide
a zero-curvature reference, while the cylindrical-droplet calculations
combine two values of the interfacial kinetic coefficient
$k_{\mathrm{ev}}$ with two prescribed curvature corrections.

We prescribe a uniform temperature and use
$\rho_{\mathrm{l0}}/\rho_{\mathrm{g0}}\simeq844.28$,
$\eta_{\mathrm l}/\eta_{\mathrm g}\simeq 48.433$, and
$\rho_{\mathrm{l0}}D_{\mathrm v}/\eta_{\mathrm l}\simeq 29.0277$.
We set $c_{\mathrm{sat}}=0.010$ and $\mathcal H=0.50$, giving
$c_\infty=c_{\mathrm{sat}}\mathcal H=0.0050$, and impose no external
gas flow. The saturation fraction and curvature coefficient are
prescribed independently of the mechanical surface tension to test
the numerical model; these inputs do not constitute a material
calibration for water in air. Throughout this section, $c$ denotes
the unscaled vapor mass fraction unless a normalization is specified.
Only its gas-side values describe the gas composition.

For comparison across cases, we use the fixed reference scales
\begin{equation}
\label{Eq:Benchmark-Scales} 
\mathcal B_{\mathrm M}=\frac{c_{\mathrm{sat}}-c_\infty}{1-c_{\mathrm{sat}}}, \quad
J_0=\frac{\rho_{\mathrm{g0}}D_{\mathrm v}}{H}\mathcal B_{\mathrm M}, \quad
v_{\mathrm{g0}}=\frac{\alpha_\rho J_0}{\rho_{\mathrm{l0}}}, \quad 
t_{\mathrm d}=\frac{\rho_{\mathrm{l0}}H}{J_0}. 
\end{equation}
Thus, $t_{\mathrm d}$ is the time for a flat interface to recede a
distance $H$ at the reference evaporation mass flux $J_0$.
The actual evaporation mass flux $J_{\mathrm{ev}}$ varies with
interface position and interfacial kinetics.

The two SI solutions in Appendix~\ref{Sec:EvaporationRegimes1D}
can be written in a common form using the effective gas diffusion
length
\begin{equation}
\label{Eq:Benchmark-GasLength}
H_{\mathrm g}=
\begin{cases}
H-h, & \text{planar liquid film},\\
R\ln(R_{\mathrm e}/R), & \text{cylindrical droplet}.
\end{cases}
\end{equation}
For the cylindrical droplet, $H_{\mathrm g}$ determines the radial
diffusion resistance per unit interfacial area; it is not the radial
gap $R_{\mathrm e}-R$. The SI vapor diffusion equation, Stefan
advection, and interfacial mass balances give the common relation
below. Its planar-film derivation is given in
Appendix~\ref{Sec:1D}, Eq.~\eqref{Eq:AppB-PlanarTransport},
and its cylindrical-droplet derivation in
Appendix~\ref{Sec:1D-Diff-quasi1D},
Eq.~\eqref{Eq:AppB-CylinderTransport}:
\begin{equation}\label{Eq:Benchmark-Transport} 
\frac{J_{\mathrm{ev}}H_{\mathrm g}}{\rho_{\mathrm{g0}}D_{\mathrm v}} =\mathrm{Da} \left(c_{\mathrm{sat}}^{\mathrm{eq,lin}}-c_{\mathrm{int}}\right)=\frac{1+\alpha_\rho}{\alpha_\rho} \ln\!\left[ 1+\frac{\alpha_\rho}{1+\alpha_\rho}\frac{c_{\mathrm{int}}-c_\infty}{1-c_{\mathrm{int}}}\right]. 
\end{equation}
Here, $\mathrm{Da}={k_{\mathrm{ev}}H_{\mathrm g}}/({\rho_{\mathrm{g0}}D_{\mathrm v}})$ and $c_{\mathrm{int}}$ is the gas-side interfacial vapor fraction. For comparison with Eq.~\eqref{Eq:Numerics-Kinetic}, the prescribed interfacial kinetic law is
$J_{\mathrm{ev}}=k_{\mathrm{ev}}
(c_{\mathrm{sat}}^{\mathrm{eq,lin}}-c_{\mathrm{int}})$, with
$c_{\mathrm{sat}}^{\mathrm{eq,lin}}
=c_{\mathrm{sat}}(1+\ell_{\mathrm K}\kappa)$ and fixed
$k_{\mathrm{ev}}$ in each calculation. The curvature is $\kappa=0$
for the planar film and $\kappa=1/R$ for the cylindrical droplet.
The prescribed coefficient $\ell_{\mathrm K}$ is independent of
mechanical capillarity in these tests. The logarithm in
Eq.~\eqref{Eq:Benchmark-Transport} describes the Stefan-advection
correction; it is distinct from the geometrical factor
$\ln(R_{\mathrm e}/R)$ in Eq.~\eqref{Eq:Benchmark-GasLength}.

For dilute vapor, we require
$0\le c_\infty<c_{\mathrm{int}}
<c_{\mathrm{sat}}^{\mathrm{eq,lin}}\ll1$, including any increase
of $c_{\mathrm{sat}}^{\mathrm{eq,lin}}$ caused by curvature.
Expanding Eq.~\eqref{Eq:Benchmark-Transport} under this condition
gives
\begin{equation}
\label{Eq:Benchmark-Resistance}
J_{\mathrm{ev}}\simeq
\frac{c_{\mathrm{sat}}^{\mathrm{eq,lin}}-c_\infty}
 {k_{\mathrm{ev}}^{-1}
  +H_{\mathrm g}/(\rho_{\mathrm{g0}}D_{\mathrm v})},
\end{equation}
as derived for the planar film in Appendix~\ref{Sec:1D},
Eqs.~\eqref{Eq:AppB-PlanarDiluteExpansion}--\eqref{Eq:AppB-PlanarResistances},
and for the cylindrical droplet in Appendix~\ref{Sec:1D-Diff-quasi1D},
Eqs.~\eqref{Eq:AppB-CylinderDiluteExpansion}--\eqref{Eq:AppB-CylinderResistances}.
The numerator is the total concentration difference between the
prescribed interfacial equilibrium and the ambient gas.
The denominator is the sum of the interfacial kinetic resistance
$k_{\mathrm{ev}}^{-1}$ and gas diffusion resistance
$H_{\mathrm g}/(\rho_{\mathrm{g0}}D_{\mathrm v})$, both expressed
per unit interfacial area. The ratio of gas diffusion resistance to
interfacial kinetic resistance is $\mathrm{Da}$.
The finite-parameter SI references use the full relation
\eqref{Eq:Benchmark-Transport}; the dilute approximation
\eqref{Eq:Benchmark-Resistance} is used to interpret the limiting
regimes and geometrical trends.

The same approximation partitions the total concentration
difference between the gas and interface:
\begin{equation}
\label{Eq:Benchmark-ConcentrationPartition}
\frac{c_{\mathrm{int}}-c_\infty}
 {c_{\mathrm{sat}}^{\mathrm{eq,lin}}-c_\infty}
\simeq\frac{\mathrm{Da}}{1+\mathrm{Da}},
\qquad
\frac{c_{\mathrm{sat}}^{\mathrm{eq,lin}}-c_{\mathrm{int}}}
 {c_{\mathrm{sat}}^{\mathrm{eq,lin}}-c_\infty}
\simeq\frac{1}{1+\mathrm{Da}},
\end{equation}
as derived in Appendix~\ref{Sec:1D},
Eq.~\eqref{Eq:AppB-PlanarPartition}, and
Appendix~\ref{Sec:1D-Diff-quasi1D},
Eq.~\eqref{Eq:AppB-CylinderPartition}. For
$\mathrm{Da}\ll1$, the vapor fraction $c_{\mathrm{int}}$ remains
near $c_\infty$, and most of the concentration difference occurs
across the interface. For $\mathrm{Da}\gg1$,
$c_{\mathrm{int}}$ approaches
$c_{\mathrm{sat}}^{\mathrm{eq,lin}}$, and most of the concentration
difference occurs in the gas. In the corresponding limit of a small Stefan P\'eclet number,
$\mathrm{Pe}=v_{\mathrm{g,int}}H_{\mathrm g}/D_{\mathrm v}\ll1$,
the SI concentration profiles become
\begin{equation}
\label{Eq:Benchmark-ProfileShapes}
\frac{c(z)-c_\infty}{c_{\mathrm{int}}-c_\infty}
\simeq\frac{H-z}{H-h},
\qquad
\frac{c(r)-c_\infty}{c_{\mathrm{int}}-c_\infty}
\simeq\frac{\ln(R_{\mathrm e}/r)}{\ln(R_{\mathrm e}/R)}.
\end{equation}
The planar and radial approximations are derived in
Appendix~\ref{Sec:1D}, Eq.~\eqref{Eq:AppB-PlanarProfile}, and
Appendix~\ref{Sec:1D-Diff-quasi1D},
Eq.~\eqref{Eq:AppB-CylinderProfile}, respectively, by expanding
the exact profiles in Eqs.~\eqref{Eq:SI-1D-Sol}
and~\eqref{Eq:quasi1D2D-csol}.
The nonlinear radial concentration profile thus arises from
cylindrical geometry even when Stefan advection is weak.
At fixed geometry, ambient concentration $c_\infty$, and prescribed
equilibrium fraction $c_{\mathrm{sat}}^{\mathrm{eq,lin}}$,
reducing $k_{\mathrm{ev}}$ decreases the concentration excess
$c_{\mathrm{int}}-c_\infty$ without changing this leading
normalized spatial shape.

\emph{Limiting shrinkage laws for cylindrical droplets.}
Combining Eq.~\eqref{Eq:Benchmark-Resistance} with the kinematic
condition $\dot R=-J_{\mathrm{ev}}/\rho_{\mathrm{l0}}$ gives
\begin{equation}
\label{Eq:Benchmark-RadiusODE}
-\rho_{\mathrm{l0}}\dot R\simeq
\frac{c_{\mathrm{sat}}\left(1-\mathcal H+\ell_{\mathrm K}/R\right)}
 {k_{\mathrm{ev}}^{-1}
  +R\ln(R_{\mathrm e}/R)/(\rho_{\mathrm{g0}}D_{\mathrm v})}.
\end{equation}
This radius equation is derived in Appendix~\ref{Sec:1D-Diff-quasi1D},
Eq.~\eqref{Eq:AppB-CylinderDiluteRadiusODE}.
The ambient-undersaturation contribution
$c_{\mathrm{sat}}(1-\mathcal H)$ and curvature contribution
$c_{\mathrm{sat}}\ell_{\mathrm K}/R$ can each dominate the
concentration difference, while either interfacial kinetics or
gas diffusion can provide the larger resistance.
Selecting these dominant terms and integrating yields the four
laws in Table~\ref{Tab:CylindricalLaws}.
In Appendix~\ref{Sec:1D-Diff-quasi1D}, the diffusion-limited
laws follow from Eqs.~\eqref{Eq:quasi1D2D-R_DL_law}
and~\eqref{Eq:AppB-CylinderDiffusionCurvature}; the kinetic-limited
laws are derived in Eqs.~\eqref{Eq:AppB-CylinderKineticDry}
and~\eqref{Eq:AppB-CylinderKineticCurvature}.
The corresponding finite-resistance radius integral is given in
Eq.~\eqref{Eq:AppB-CylinderRadiusQuadrature}.

\begin{table}[tb]
\caption{Limiting shrinkage laws for a cylindrical droplet at fixed
outer radius $R_{\mathrm e}$, with the prescribed affine curvature
correction and dilute vapor. Here,
$\mathrm{Da}(R)=k_{\mathrm{ev}}R\ln(R_{\mathrm e}/R)/
(\rho_{\mathrm{g0}}D_{\mathrm v})$,
$\mathrm{Ke}_c(R)=\ell_{\mathrm K}/[R(1-\mathcal H)]$, and
$F_m(R)=R^m[\ln(R_{\mathrm e}/R)+1/m]/m$ for $m=2,3$.
Thus, $F_m'(R)=R^{m-1}\ln(R_{\mathrm e}/R)$.
The limits of $\mathrm{Da}(R)$ and $\mathrm{Ke}_c(R)$ specified in each row must hold throughout the radius interval considered. These are limiting SI laws, not fits to the
finite-parameter DI calculations. \\}
\label{Tab:CylindricalLaws} 
\begin{tabular}{lll}
\hline
Rate-controlling process & Dominant concentration difference
 & Radius evolution\\
\hline
Kinetics, $\mathrm{Da}\ll1$
 & Undersaturation, $\mathrm{Ke}_c\ll1$
 & $R_0-R\simeq
 \dfrac{k_{\mathrm{ev}}c_{\mathrm{sat}}(1-\mathcal H)}
 {\rho_{\mathrm{l0}}}\,t$\\[0.8em]
Diffusion, $\mathrm{Da}\gg1$
 & Undersaturation, $\mathrm{Ke}_c\ll1$
 & $F_2(R_0)-F_2(R)\simeq
 \dfrac{\rho_{\mathrm{g0}}D_{\mathrm v}c_{\mathrm{sat}}
 (1-\mathcal H)}{\rho_{\mathrm{l0}}}\,t$\\[0.8em]
Kinetics, $\mathrm{Da}\ll1$
 & Curvature, $\mathrm{Ke}_c\gg1$
 & $R_0^2-R^2\simeq
 \dfrac{2k_{\mathrm{ev}}c_{\mathrm{sat}}\ell_{\mathrm K}}
 {\rho_{\mathrm{l0}}}\,t$\\[0.8em]
Diffusion, $\mathrm{Da}\gg1$
 & Curvature, $\mathrm{Ke}_c\gg1$
 & $F_3(R_0)-F_3(R)\simeq
 \dfrac{\rho_{\mathrm{g0}}D_{\mathrm v}c_{\mathrm{sat}}\ell_{\mathrm K}}
 {\rho_{\mathrm{l0}}}\,t$\\[0.5em]
\hline
\end{tabular}
\end{table}

In particular, for $\mathrm{Da}\gg1$ and $\mathrm{Ke}_c\ll1$,
the $F_2$ law in Table~\ref{Tab:CylindricalLaws} reads
\begin{equation}
\label{Eq:Benchmark-LogRadiusSquared}
\frac{R_0^2}{2}
 \left[\ln\!\left(\frac{R_{\mathrm e}}{R_0}\right)+\frac12\right]
-\frac{R^2}{2}
 \left[\ln\!\left(\frac{R_{\mathrm e}}{R}\right)+\frac12\right]
\simeq
\frac{\rho_{\mathrm{g0}}D_{\mathrm v}c_{\mathrm{sat}}
 (1-\mathcal H)}{\rho_{\mathrm{l0}}}\,t.
\end{equation} 
In the dilute-vapor limit, the finite-domain result of Fei et al.~\cite{Fei2022FiniteSize} (their Eq.~(B9)) reduces to this logarithmically corrected squared-radius law for diffusion-limited evaporation in two dimensions.
Only over an interval where $\ln(R_{\mathrm e}/R)$ varies little
can it be approximated by a linear decrease of $R^2$.
By contrast, curvature-dominated interfacial kinetics gives
$R_0^2-R^2\propto t$ directly. An apparent squared-radius trend
over a restricted interval therefore does not uniquely identify
the rate-controlling process.
The initial cylindrical-droplet values used below,
$\mathrm{Da}(R_0)\simeq5.64$ or $0.113$ and
$\mathrm{Ke}_c(R_0)=0$ or $4$, are finite rather than asymptotic.
Their quantitative comparison uses
Eq.~\eqref{Eq:Benchmark-Transport}, without a power-law fit or
an extrapolated extinction time.

\subsection{Planar liquid films}
\label{Sec:Benchmark-1DFilm}

The liquid initially occupies $0<z<h_0=H/2$, with
$c(H)=c_\infty$. As the gas gap $H_{\mathrm g}=H-h$ widens,
$\mathrm{Da}=\mathrm{Da}_{\mathrm n}H_{\mathrm g}/H$
increases at fixed numerical input $\mathrm{Da}_{\mathrm n}$.
The impermeable substrate and one-dimensional incompressibility
give $v_{\mathrm l}=0$ in the SI solution. Its mass balances imply
$\dot h=-J_{\mathrm{ev}}/\rho_{\mathrm{l0}}$ and
$v_{\mathrm g}=-\alpha_\rho\dot h$
[Appendix~\ref{Sec:1D},
Eqs.~\eqref{Eq:SI-1D-BC2} and~\eqref{Eq:SI-1D-BC3}].
Consequently,
$v_{\mathrm g}/(-\dot h)=\alpha_\rho
=\rho_{\mathrm{l0}}/\rho_{\mathrm{g0}}-1\simeq843.28$:
the large ratio between outward gas speed and interface recession
speed follows from the prescribed density contrast.

\begin{figure}[!htp]
\centering
\begin{minipage}[t]{0.48\columnwidth}
\centering
\includegraphics[width=\linewidth]{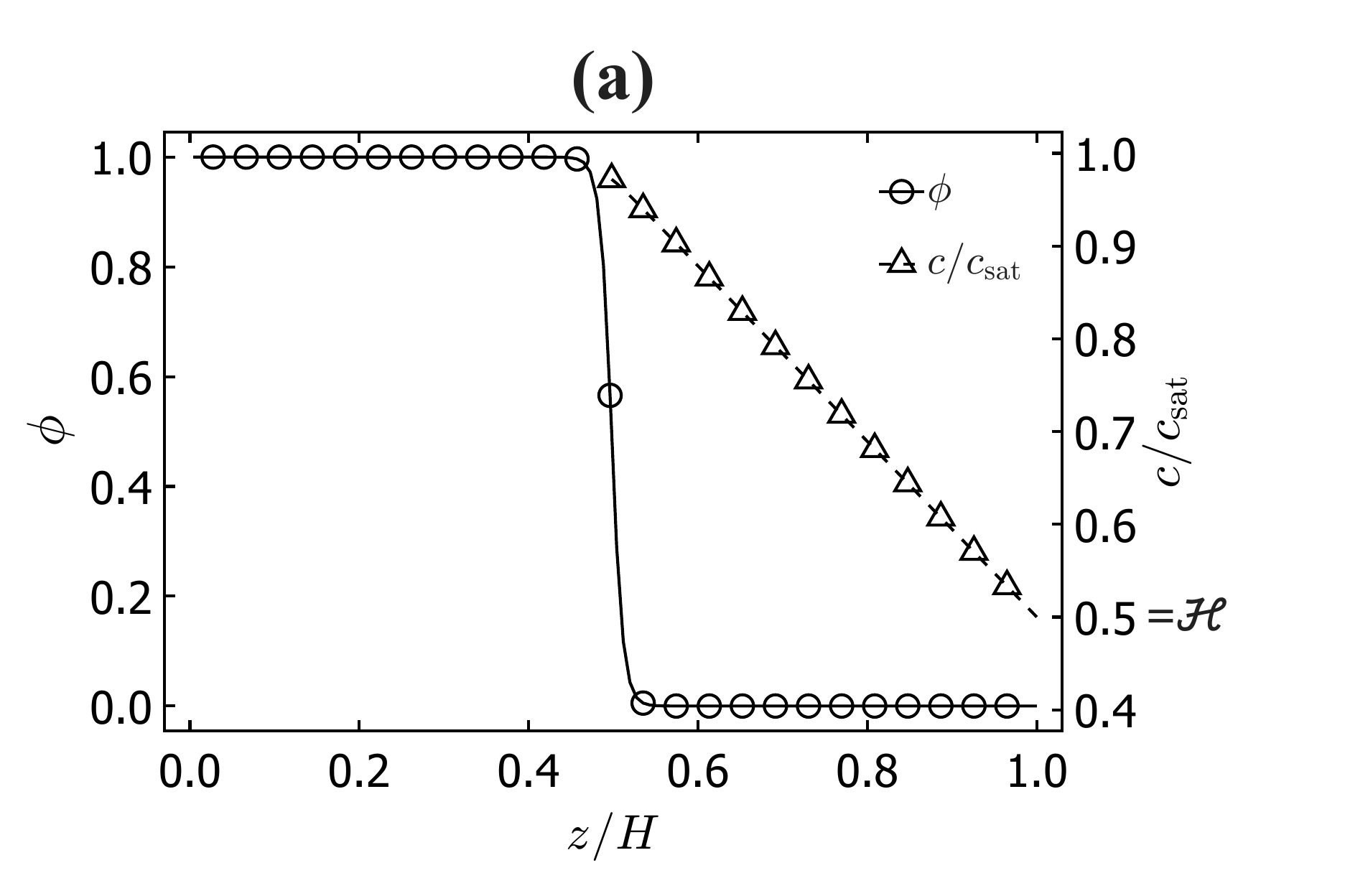}
\end{minipage}\hfill
\begin{minipage}[t]{0.48\columnwidth}
\centering
\includegraphics[width=\linewidth]{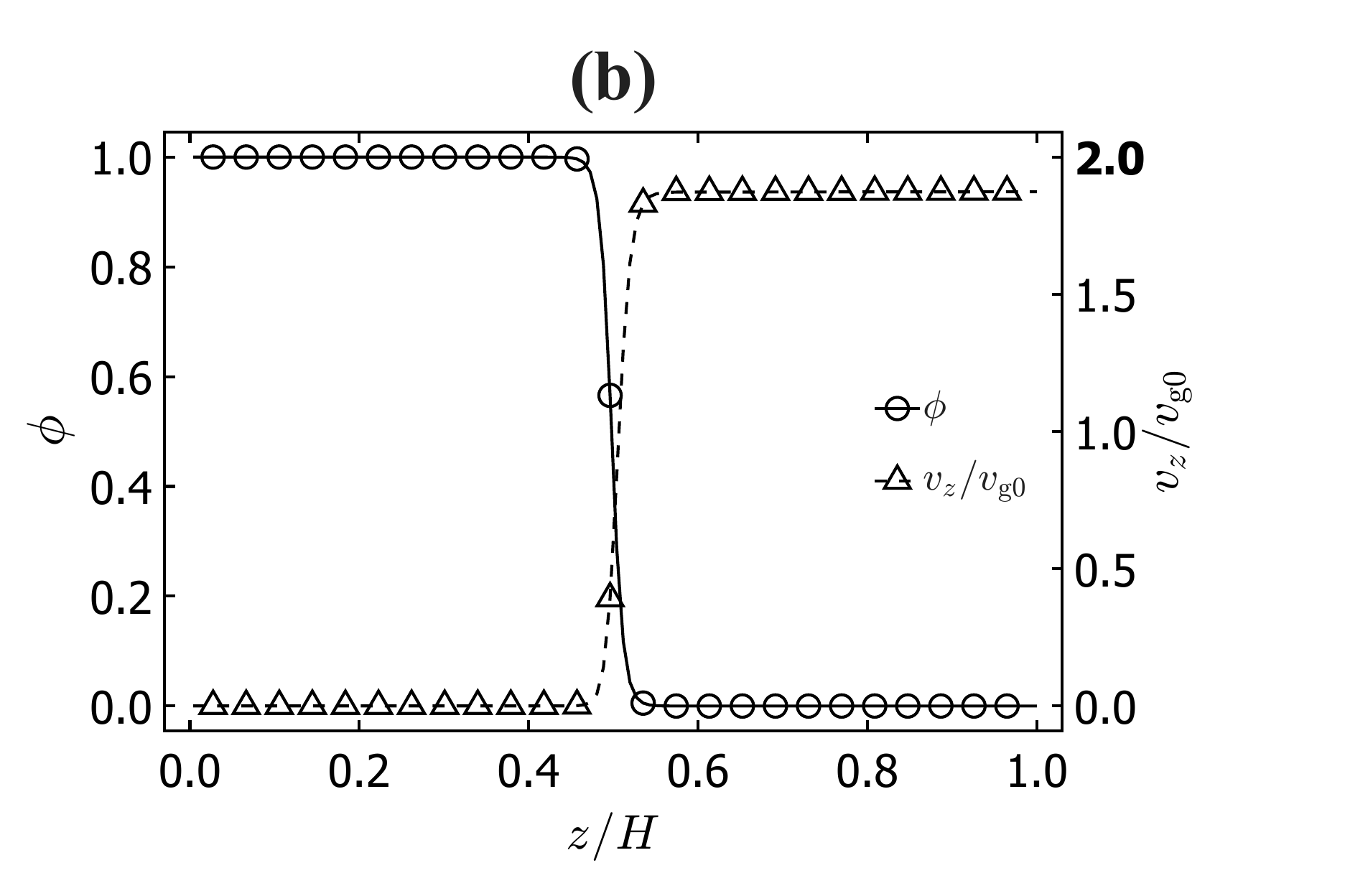}
\end{minipage}\\[0.5em]
\begin{minipage}[t]{0.48\columnwidth}
\centering
\includegraphics[width=\linewidth]{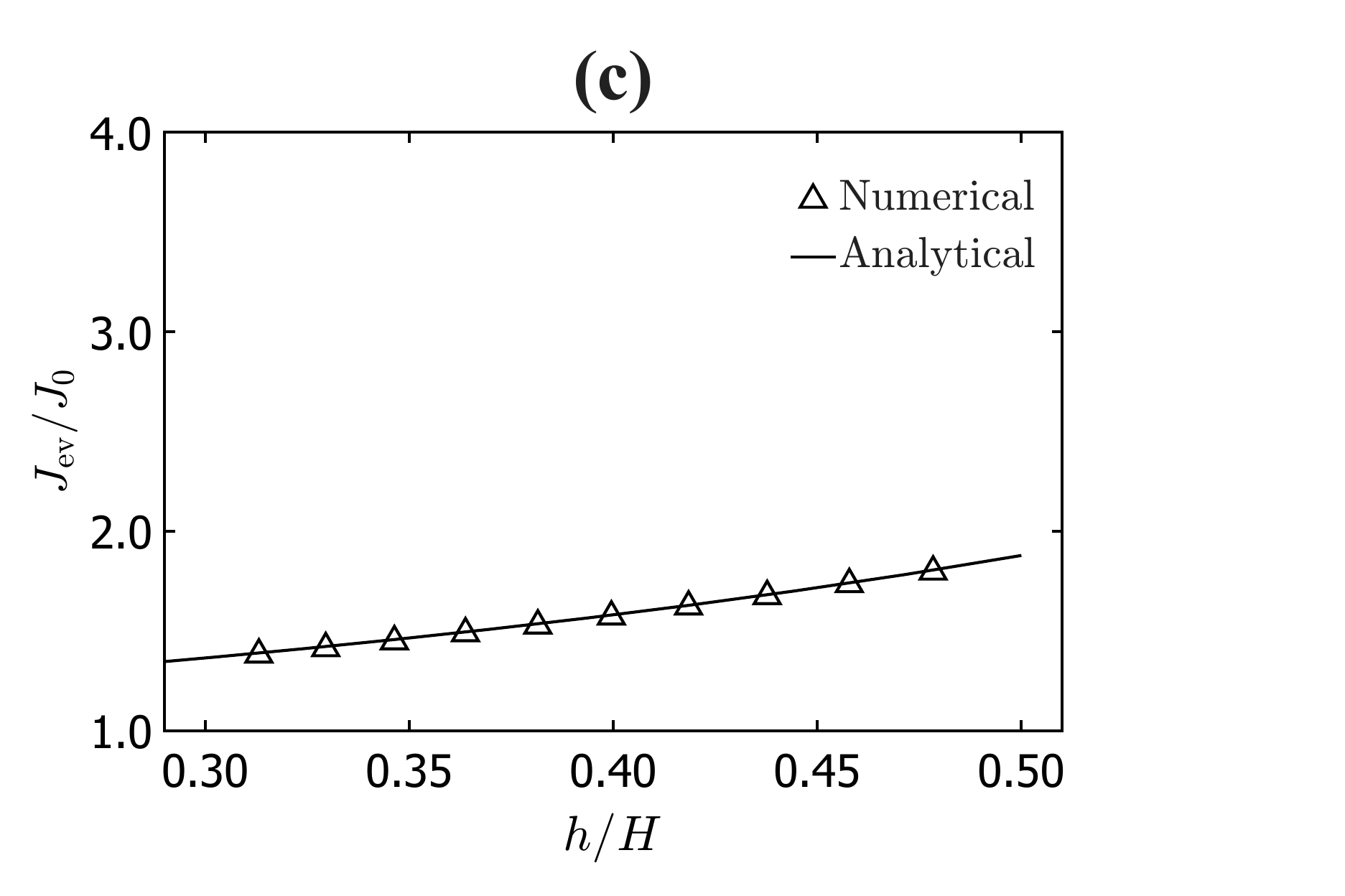}
\end{minipage}\hfill
\begin{minipage}[t]{0.48\columnwidth}
\centering
\includegraphics[width=\linewidth]{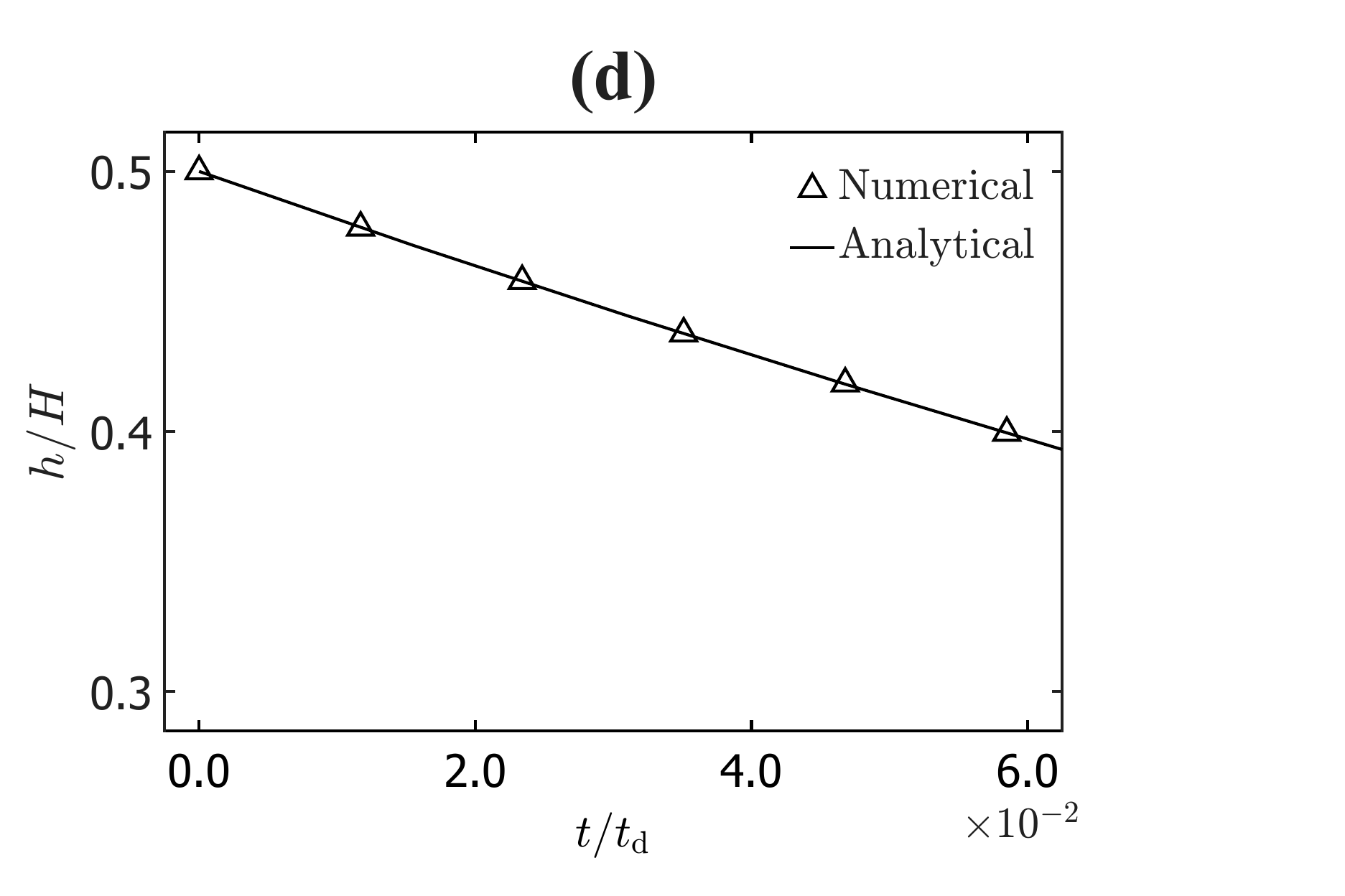}
\end{minipage}
\caption{Uniform evaporation of a planar liquid film in the diffusion-limited, drying-dominated regime
($\mathrm{Da}\gg1$, $\mathrm{Ke}\ll1$). The initially flat interface has $h_0=H/2$ and $\mathrm{Ke}=0$.
The prescribed $\mathrm{Da}_{\mathrm n}\simeq 32.567$ gives $\mathrm{Da}(0)\simeq 16.283$.  The common parameters are $c_{\mathrm{sat}}=0.010$,
$\mathcal H=c_\infty/c_{\mathrm{sat}}=0.50$, $\rho_{\mathrm{l0}}/\rho_{\mathrm{g0}}\simeq844.28$,
and $\eta_{\mathrm g}/\eta_{\mathrm l}\simeq0.020647$.
(a,b) Numerical profiles at $t/t_{\mathrm d}\simeq 1.1698\times 10^{-3}$: $\phi$ (circles, left axes), with $c/c_{\mathrm{sat}}$ in (a) and $v_z/v_{\mathrm{g0}}$ in (b) (triangles, right axes). The vapor concentration profile is shown from the $\phi=0.5$ crossing into the gas. 
(c) Evaporation mass flux $J_{\mathrm{ev}}/J_0$ versus film thickness $h/H$.  
(d) Film thickness $h/H$ versus elapsed time $t/t_{\mathrm d}$. 
In (c,d), open triangles are DI numerical results and solid curves show the quasi-steady SI solution
[Eq.~\eqref{Eq:Benchmark-Transport} and Appendix~\ref{Sec:1D}]. The common reference scales $J_0$, $v_{\mathrm{g0}}$, and $t_{\mathrm d}$ are defined in Eq.~\eqref{Eq:Benchmark-Scales}. } 
\label{Fig:1Dfilm_DaLarge}
\end{figure}

Figure~\ref{Fig:1Dfilm_DaLarge} represents the diffusion-limited,
drying-dominated regime in the lower-right quadrant of
Fig.~\ref{fig:regime_Da_Lambda}(a), whose limiting conditions are
$\mathrm{Da}\gg1$ and $\mathrm{Ke}\ll1$.
Here $\mathrm{Da}_{\mathrm n}\simeq32.567$ gives
$\mathrm{Da}(0)\simeq16.283$, and the planar interface has
$\mathrm{Ke}=0$. Equation~\eqref{Eq:Benchmark-Transport} gives
$c_{\mathrm{int}}/c_{\mathrm{sat}}\simeq0.971$ and
$J_{\mathrm{ev}}/J_0=v_{\mathrm g}/v_{\mathrm{g0}}\simeq1.8785$
at $h=h_0$. These initial SI values provide the reference for the
early-time numerical profiles in
Fig.~\ref{Fig:1Dfilm_DaLarge}(a,b).
The initial Stefan P\'eclet number is
$\mathrm{Pe}=v_{\mathrm g}H_{\mathrm g}/D_{\mathrm v}
\simeq4.74\times10^{-3}$, so the outward Stefan flow coexists
with a nearly linear vapor concentration profile, as predicted by
Eq.~\eqref{Eq:Benchmark-ProfileShapes}.
The rapid velocity change across the diffuse interface in
Fig.~\ref{Fig:1Dfilm_DaLarge}(b) regularizes the SI velocity jump
between the stationary liquid and outward-moving gas.

As the film recedes, the gas diffusion resistance
$(H-h)/(\rho_{\mathrm{g0}}D_{\mathrm v})$ increases and
$J_{\mathrm{ev}}$ decreases
[Fig.~\ref{Fig:1Dfilm_DaLarge}(c)].
The plotted DI evaporation mass fluxes agree with the SI curve
to within about $1\%$ over the sampled thicknesses.
The corresponding decrease in recession speed $|\dot h|$ produces
the nonlinear thickness history in
Fig.~\ref{Fig:1Dfilm_DaLarge}(d), where the numerical markers
closely follow the SI reference.
For $\mathrm{Da}\gg1$, the SI solution has
$c_{\mathrm{int}}\to c_{\mathrm{sat}}$ and constant
$J_{\mathrm{ev}}(H-h)$, so that
$[H-h(t)]^2-(H-h_0)^2\propto t$
[Appendix~\ref{Sec:1D},
Eq.~\eqref{Eq:AppB-PlanarDiffusionRecession}].
The displayed SI curves retain finite $k_{\mathrm{ev}}^{-1}$;
the squared-gap law describes their diffusion-limited behavior.

\begin{figure}[!htp]
\centering
\begin{minipage}[t]{0.48\columnwidth}
\centering 
\includegraphics[width=\linewidth]{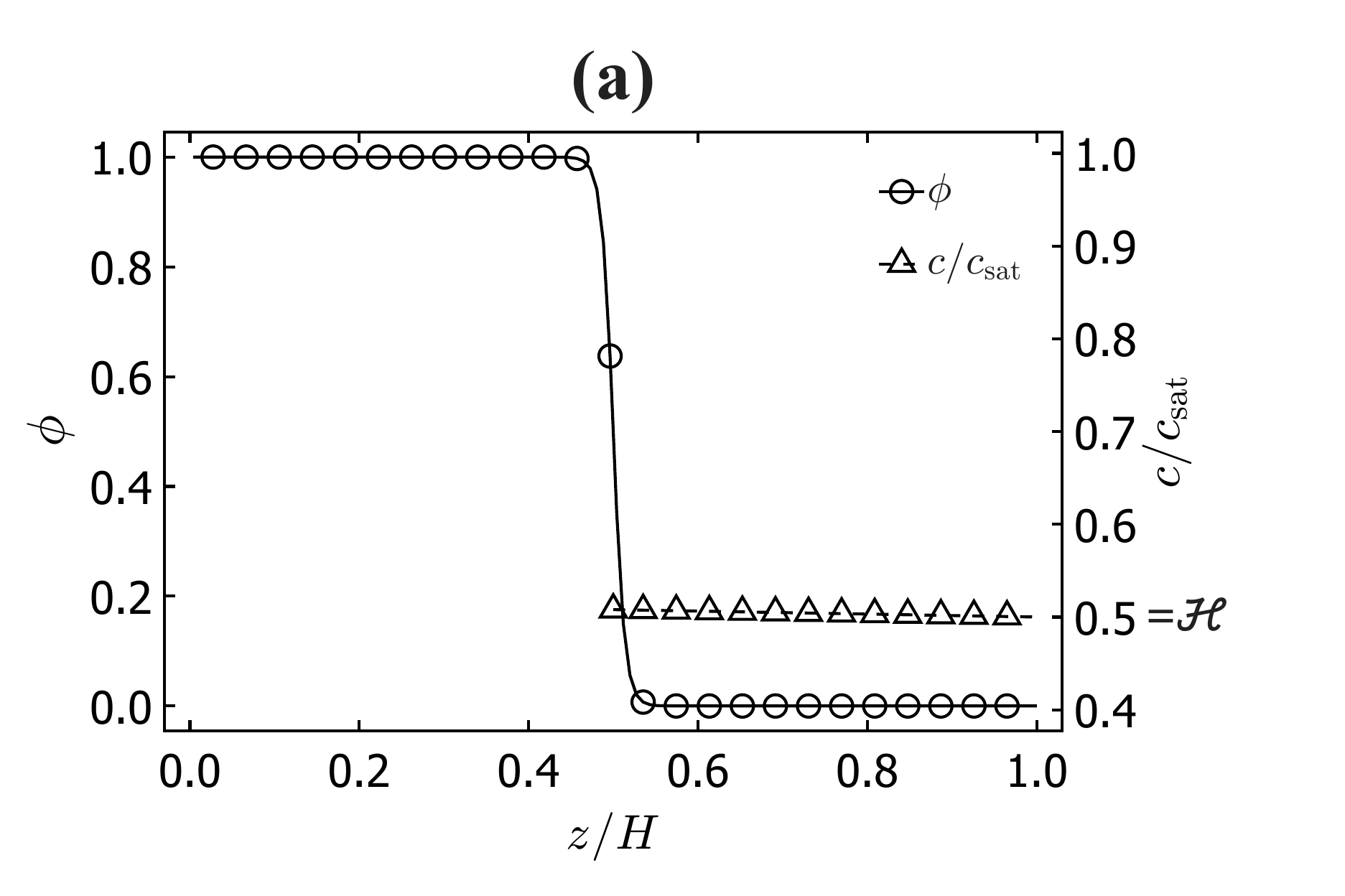}
\end{minipage}\hfill
\begin{minipage}[t]{0.48\columnwidth}
\centering 
\includegraphics[width=\linewidth]{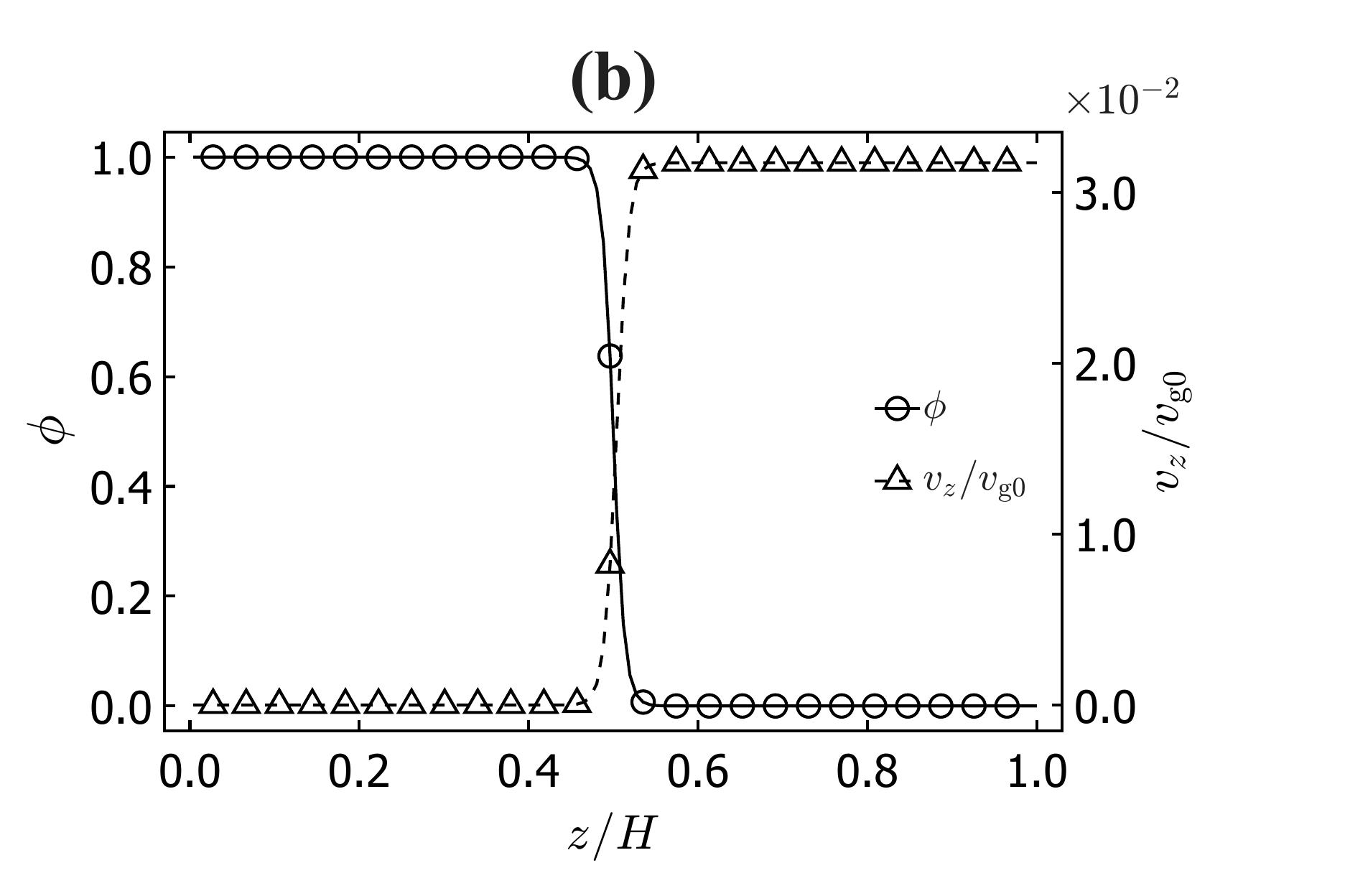}
\end{minipage}\\[0.5em]
\begin{minipage}[t]{0.48\columnwidth}
\centering 
\includegraphics[width=\linewidth]{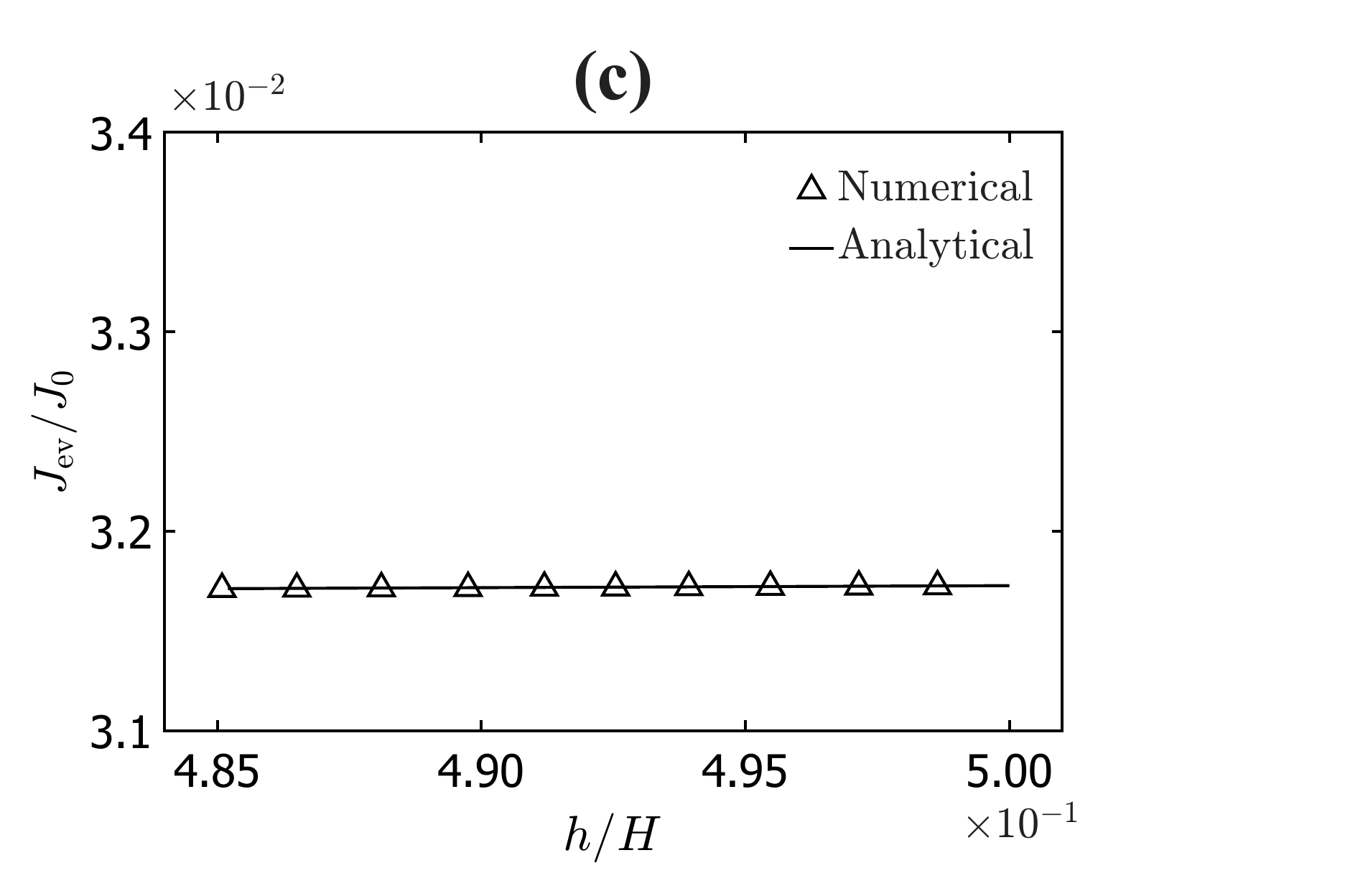}
\end{minipage}\hfill
\begin{minipage}[t]{0.48\columnwidth}
\centering 
\includegraphics[width=\linewidth]{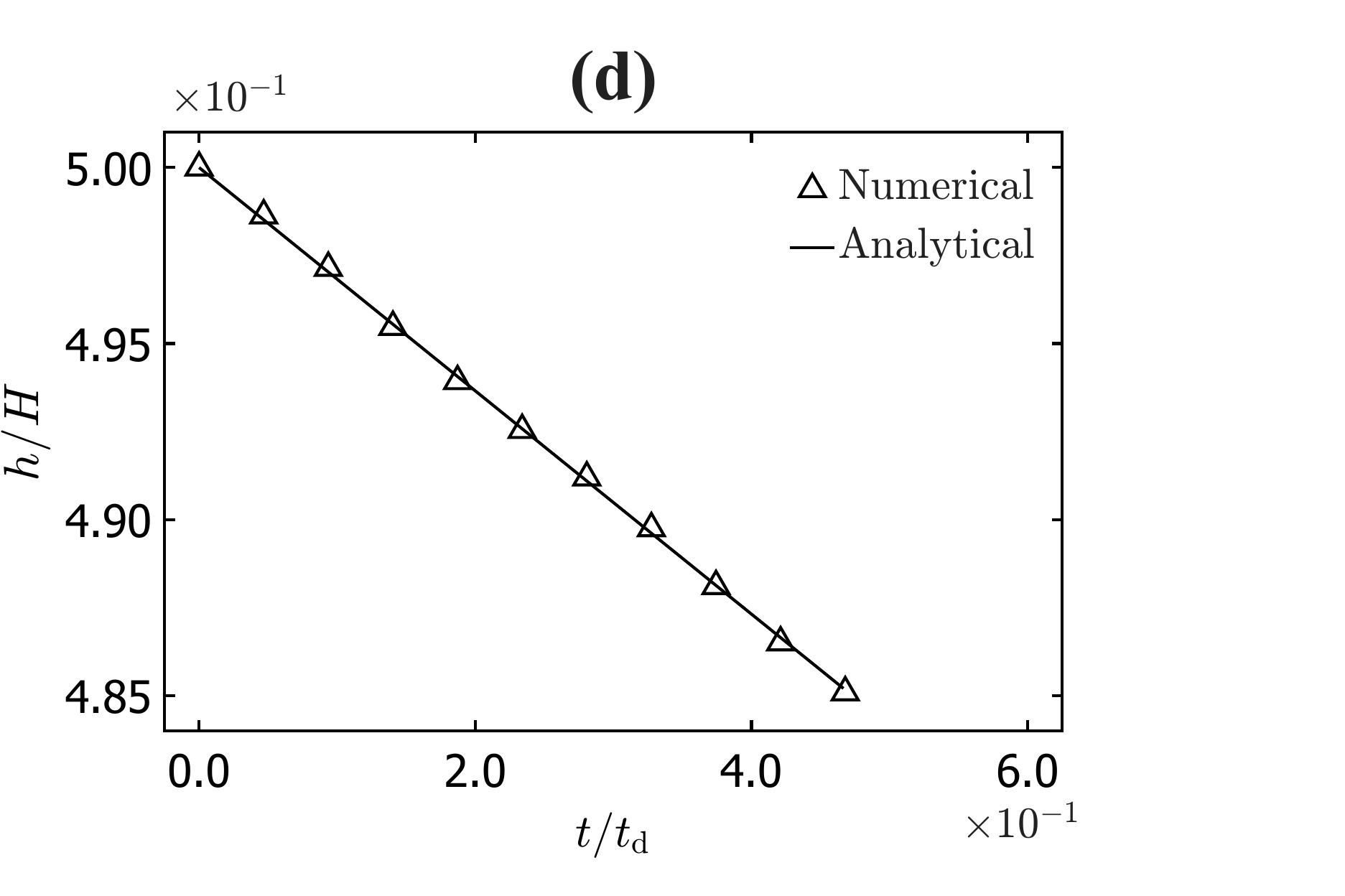}
\end{minipage}
\caption{Uniform evaporation of a planar liquid film in the kinetic-limited, drying-dominated regime ($\mathrm{Da}\ll1$, $\mathrm{Ke}\ll1$).  
The geometry, material ratios, ambient conditions, and reference scales are the same as in Fig.~\ref{Fig:1Dfilm_DaLarge}, with $\mathrm{Ke}=0$, but $\mathrm{Da}_{\mathrm n}\simeq0.032567$, giving $\mathrm{Da}(0)\simeq0.016283\ll1$.
(a,b) Numerical profiles at $t/t_{\mathrm d}\simeq 4.6790\times10^{-3}$: 
$\phi$ (circles, left axes), with $c/c_{\mathrm{sat}}$ in (a) and $v_z/v_{\mathrm{g0}}$ in (b) (triangles, right axes). 
(c) Evaporation mass flux $J_{\mathrm{ev}}/J_0$ versus film thickness $h/H$.  
(d) Film thickness $h/H$ versus elapsed time $t/t_{\mathrm d}$. 
Open triangles in (c,d) are DI numerical results and solid curves are the quasi-steady SI reference described in Fig.~\ref{Fig:1Dfilm_DaLarge}. }  
\label{Fig:1Dfilm_DaSmall}
\end{figure}

Figure~\ref{Fig:1Dfilm_DaSmall} represents the kinetic-limited,
drying-dominated regime in the lower-left quadrant of
Fig.~\ref{fig:regime_Da_Lambda}(a),
with $\mathrm{Da}\ll1$ and $\mathrm{Ke}=0$.
Reducing $k_{\mathrm{ev}}$ by a factor of $10^3$ gives
$\mathrm{Da}_{\mathrm n}\simeq0.032567$ and
$\mathrm{Da}(0)\simeq0.016283$.
The initial SI value
$c_{\mathrm{int}}/c_{\mathrm{sat}}\simeq0.508$
is close to $c_\infty/c_{\mathrm{sat}}=0.500$.
Thus most of the concentration difference
$c_{\mathrm{sat}}-c_\infty$ occurs across the interface,
while a weak gas-side concentration gradient carries vapor away
[Fig.~\ref{Fig:1Dfilm_DaSmall}(a)].
The initial SI gas speed decreases from
$v_{\mathrm g}/v_{\mathrm{g0}}\simeq1.8785$ in
Fig.~\ref{Fig:1Dfilm_DaLarge}(b) to
$v_{\mathrm g}/v_{\mathrm{g0}}\simeq0.031727$ in
Fig.~\ref{Fig:1Dfilm_DaSmall}(b).
Their ratio is $1.8785/0.031727\simeq59.2$, much smaller than the
factor $10^3$ change in $k_{\mathrm{ev}}$, because gas diffusion
already limits the evaporation rate in
Fig.~\ref{Fig:1Dfilm_DaLarge}.

For $\mathrm{Da}\ll1$, the leading kinetic approximation gives
$J_{\mathrm{ev}}/J_0\simeq
\mathrm{Da}_{\mathrm n}(1-c_{\mathrm{sat}})\simeq0.032241$;
retaining gas diffusion and Stefan advection gives the initial
SI value $J_{\mathrm{ev}}/J_0\simeq0.031727$.
The expanded ordinate in Fig.~\ref{Fig:1Dfilm_DaSmall}(c)
resolves a slight decrease in $J_{\mathrm{ev}}$ as the gas gap
widens. The DI evaporation mass fluxes lie just below the SI
curve, with smaller relative differences than in
Fig.~\ref{Fig:1Dfilm_DaLarge}(c).
The nearly constant $J_{\mathrm{ev}}$ gives an approximately
constant recession speed, consistent with the kinetic film law
in Appendix~\ref{Sec:1D},
Eq.~\eqref{Eq:AppB-PlanarKineticRecession}.
In Fig.~\ref{Fig:1Dfilm_DaSmall}(d),
$h/H$ decreases from $0.500$ to approximately $0.485$,
almost linearly; this interval tests the early recession rate.

\subsection{Suspended cylindrical droplets}
\label{Sec:Benchmark-2DDroplet}

We consider a cylindrical droplet of initial radius $R_0/H=0.25$, suspended in the center of a square computational domain of side length $2H$. The DI calculation resolves its cross section on a $256\times256$ grid in the square domain, with mesh sizes $\Delta x/H=\Delta z/H=1/128$. 
The radius is obtained by linear interpolation of the
$\phi=0.5$ crossing along the sampled radial line.
The SI solution in Appendix~\ref{Sec:1D-Diff-quasi1D}
imposes $c=c_\infty$ on a concentric circle with
$R_{\mathrm e}/H=1$ inscribed in the DI square.
The two domains have the same minimum distance from the center
to the outer boundary, but their gas diffusion resistances differ.

All four calculations use the material ratios and ambient
conditions in Sec.~\ref{Sec:Benchmark-Common}.
We set $\epsilon/H=0.0065$, giving
$\xi/H=0.0325$ and $\Delta x/\xi\simeq0.2404$
under the convention $\xi=5\epsilon$.
The common numerical parameters, defined in
Sec.~\ref{Sec:DI-Dimensionless}, are
$\mathrm{Re}_{\mathrm l}=0.28993$,
$\mathrm{Ca}_{\mathrm n}=100$,
$\mathcal M=5\times10^{-4}$, and
$\mathrm{Pe}_{\mathrm n}=0.0099882$,
with degenerate phase mobility.
For the enhanced-curvature calculations in
Figs.~\ref{Fig:Cylinder_Fast_EnhancedKelvin}
and~\ref{Fig:Cylinder_Slow_EnhancedKelvin},
phase advection is omitted from the phase-field update, while
velocity and pressure are still computed.
In the radially symmetric SI reference, $v_{\mathrm l}=0$
and interface recession is driven by evaporative mass loss,
$\dot R=-J_{\mathrm{ev}}/\rho_{\mathrm{l0}}$.
These reduced calculations test this recession mechanism and
gas-phase vapor transport; they do not test the complete
phase-advection coupling in Eq.~\eqref{Eq:Numerics-Phase}.

The larger interfacial kinetic coefficient corresponds to
$\mathrm{Da}_{\mathrm n}=16.283$ for both curvature settings.
For the smaller coefficient, the inputs are
$\mathrm{Da}_{\mathrm n}=0.3256$ without the curvature
contribution and $\mathrm{Da}_{\mathrm n}=0.32567$ with it.
For the annular SI reference,
$H_{\mathrm g}=R\ln(R_{\mathrm e}/R)$ gives
$\mathrm{Da}(R)=\mathrm{Da}_{\mathrm n}H_{\mathrm g}/H$,
with initial values $\mathrm{Da}(R_0)\simeq5.64$
and $\mathrm{Da}(R_0)\simeq0.113$, respectively.
Since $R_0<R_{\mathrm e}/e$,
$dH_{\mathrm g}/dR=\ln(R_{\mathrm e}/R)-1>0$
throughout shrinkage. Thus decreasing $R$ decreases
$H_{\mathrm g}/(\rho_{\mathrm{g0}}D_{\mathrm v})$ and
$\mathrm{Da}(R)$, increasing the relative importance of the
fixed interfacial kinetic resistance $k_{\mathrm{ev}}^{-1}$.

The two prescribed curvature settings are $\ell_{\mathrm K}=0$
and $\ell_{\mathrm K}/H\simeq0.5$.
For a cylindrical droplet,
\begin{equation}
\label{Eq:Benchmark-CylinderDriving}
\mathrm{Ke}(R)=\frac{\ell_{\mathrm K}}{R(-\ln\mathcal H)},
\qquad
\mathrm{Ke}_c(R)=
\frac{c_{\mathrm{sat}}^{\mathrm{eq,lin}}(R)-c_{\mathrm{sat}}}
     {c_{\mathrm{sat}}-c_\infty}
=\frac{\ell_{\mathrm K}}{R(1-\mathcal H)}.
\end{equation}
The first ratio is the coordinate of the regime map in
Fig.~\ref{fig:regime_Da_Lambda}(a);
the second measures the curvature contribution
$c_{\mathrm{sat}}\ell_{\mathrm K}/R$ relative to the
ambient-undersaturation contribution
$c_{\mathrm{sat}}(1-\mathcal H)$ in the prescribed affine law.
For $\ell_{\mathrm K}/H\simeq0.5$, the initial values are
$\mathrm{Ke}(R_0)\simeq2.89$ and
$\mathrm{Ke}_c(R_0)=4$.
Since $\ell_{\mathrm K}/R_0=2$, the equilibrium vapor fraction predicted by the linear curvature correction is
$c_{\mathrm{sat}}^{\mathrm{eq,lin}}(R_0)=0.030$,
whereas the exponential Kelvin relation would give
$c_{\mathrm{sat}}^{\mathrm{eq}}(R_0)\simeq0.0739$
[Appendix~\ref{Sec:1D-Diff-quasi1D},
Eqs.~\eqref{Eq:quasi1D2D-csatKelvin-exp}
and~\eqref{Eq:quasi1D2D-csatKelvin}].
The SI reference therefore uses the prescribed affine law
throughout; the enhanced-curvature cases are not a test of
a small-curvature expansion of the exponential law.

The enhanced-curvature cases distinguish the prescribed
equilibrium fraction $c_{\mathrm{sat}}^{\mathrm{eq,lin}}$
from the actual gas-side value $c_{\mathrm{int}}$.
Evaporation can occur with $c_{\mathrm{int}}>c_{\mathrm{sat}}$
provided that
$c_{\mathrm{int}}<c_{\mathrm{sat}}^{\mathrm{eq,lin}}$.
Comparing interfacial vapor production and gas-phase vapor
removal at $c_{\mathrm{int}}=c_{\mathrm{sat}}$ gives
\begin{equation}\label{Eq:Benchmark-PlanarThreshold}
c_{\mathrm{int}}>c_{\mathrm{sat}} \quad\Longleftrightarrow\quad \mathrm{Da}(R)\mathrm{Ke}_c(R)>\frac{1+\alpha_\rho} {\alpha_\rho(c_{\mathrm{sat}}-c_\infty)} \ln\!\left[ 1+\frac{\alpha_\rho}{1+\alpha_\rho}\mathcal B_{\mathrm M}\right].
\end{equation}
The right-hand side of Eq.~\eqref{Eq:Benchmark-PlanarThreshold} is approximately $1.008$ for the prescribed $c_{\mathrm{sat}}$, $c_\infty$, and $\alpha_\rho$. The derivation from Eq.~\eqref{Eq:Benchmark-Transport} is given in Appendix~\ref{Sec:1D-Diff-quasi1D}, Eq.~\eqref{Eq:AppB-CylinderThreshold}.

\begin{figure}[!tp]
\centering 
\begin{minipage}[t]{0.48\columnwidth}
\centering
\includegraphics[width=\linewidth]{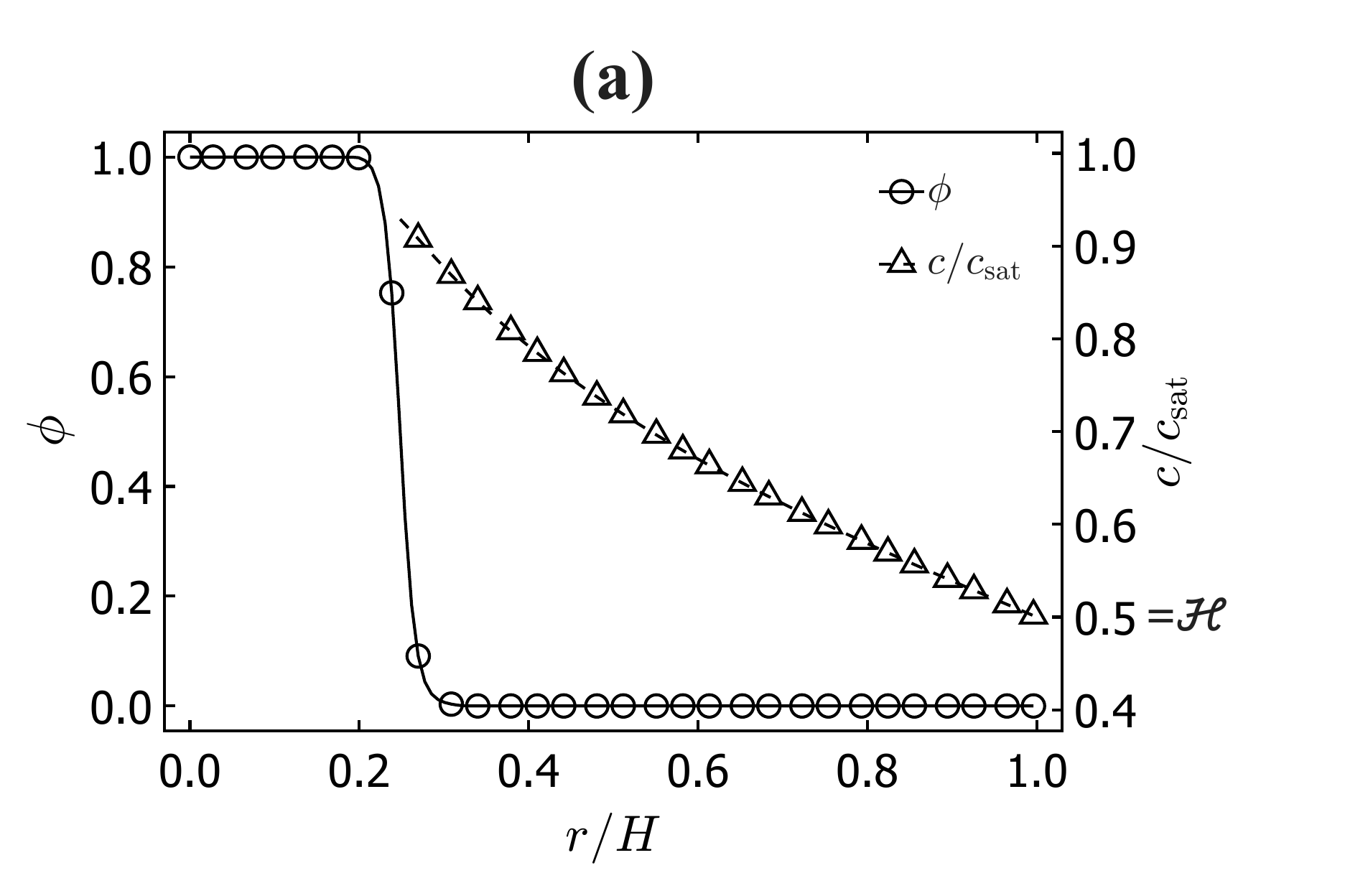}
\end{minipage}\hfill
\begin{minipage}[t]{0.48\columnwidth}
\centering     
\includegraphics[width=\linewidth]{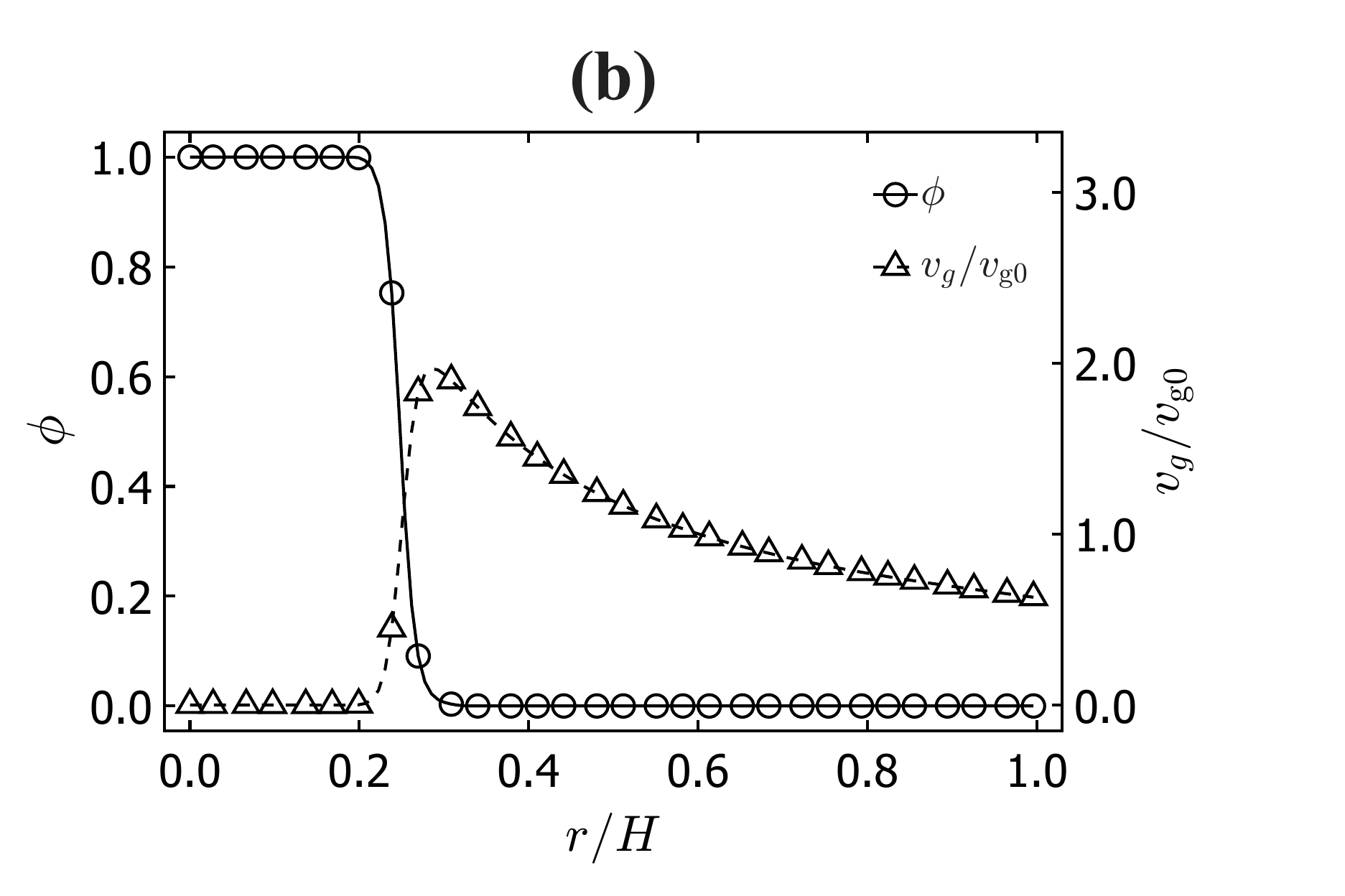}
\end{minipage}\\[0.5em]
\begin{minipage}[t]{0.48\columnwidth}
\centering   
\includegraphics[width=\linewidth]{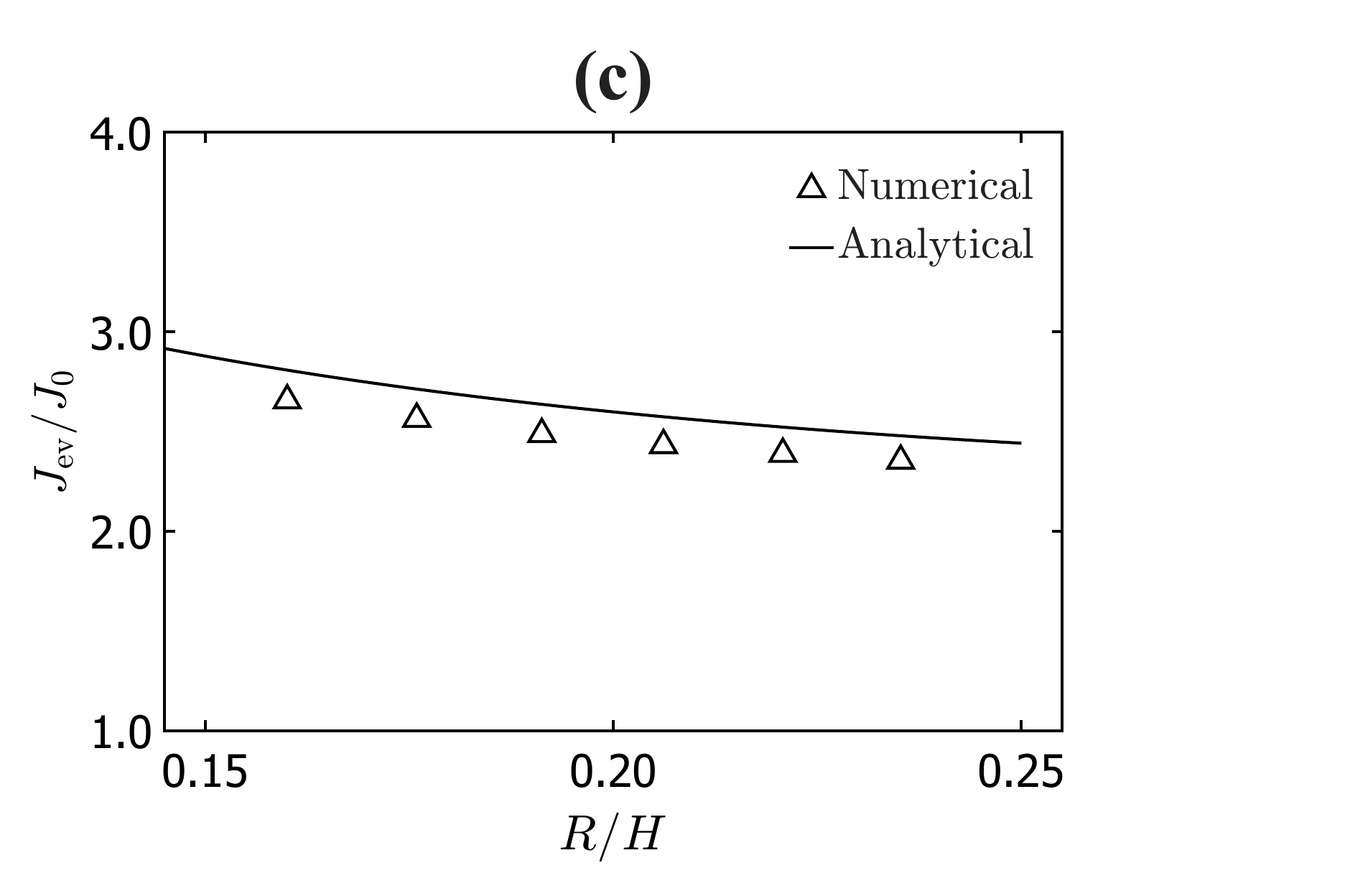}
\end{minipage}\hfill
\begin{minipage}[t]{0.48\columnwidth}
\centering    
\includegraphics[width=\linewidth]{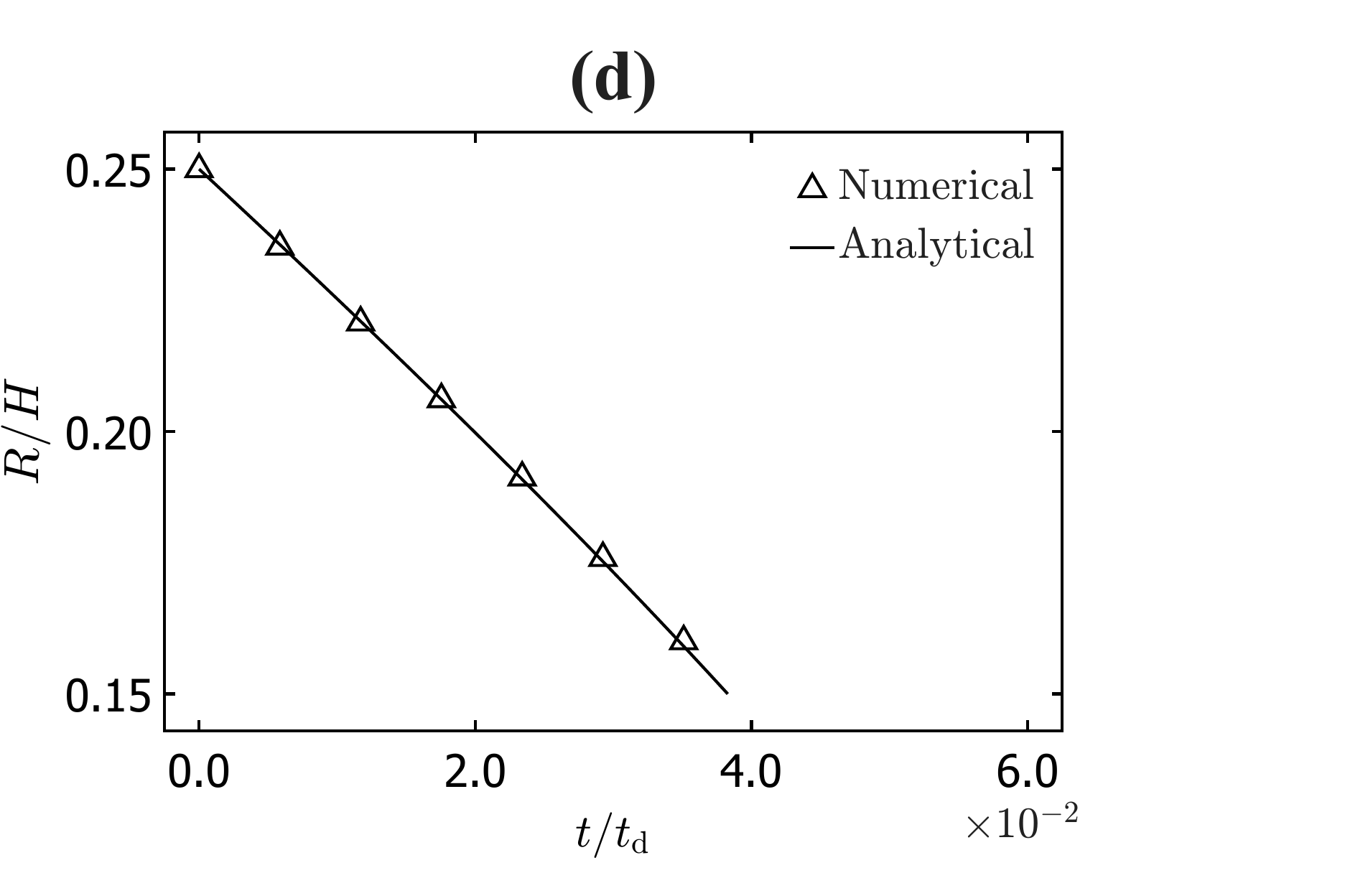}
\end{minipage}
\caption{Cylindrical-droplet evaporation in the diffusion-limited, drying-dominated regime, associated with the limiting quadrant ($\mathrm{Da}\gg1$, $\mathrm{Ke}\ll1$) of Fig.~\ref{fig:regime_Da_Lambda}(a). The shared numerical settings are given in Sec.~\ref{Sec:Benchmark-2DDroplet}. The initial radius is $R_0=0.25H$ and $\ell_{\mathrm K}=0$. The numerical inputs are $(\mathrm{Da}_{\mathrm n},\mathrm{Ke}_{\mathrm n})=(16.283,0)$, so $\mathrm{Da}(R_0)=5.64$.
(a,b) Numerical radial profiles at $t/t_{\mathrm d}\simeq 5.8487\times10^{-4}$: $\phi$ (circles, left axes), with $c/c_{\mathrm{sat}}$ in (a) and $v_{\mathrm{g}}/v_{\mathrm{g0}}$ in (b) (triangles, right axes). Here, $v_{\mathrm{g}}$ is the outward velocity normal to the droplet surface. The vapor concentration profile is shown from the $\phi=0.5$ crossing into the gas.
(c) Evaporation mass flux $J_{\mathrm{ev}}/J_0$ versus $R/H$. Open triangles show the DI interface-weighted average defined in Eq.~\eqref{Eq:Cylinder-ProfileFlux}, and the solid curve shows the SI prediction. 
(d) Droplet radius $R/H$ versus elapsed time $t/t_{\mathrm d}$ on linear axes. Open triangles show the DI results and the solid curve shows the quasi-steady SI prediction. The reference scales $J_0$, $v_{\mathrm{g0}}$, and $t_{\mathrm d}$ are defined in Eq.~\eqref{Eq:Benchmark-Scales}. }
\label{Fig:Cylinder_Fast_NoKelvin} 
\end{figure}

\begin{figure}[!tp]
\centering   
\begin{minipage}[t]{0.48\columnwidth}
\centering
\includegraphics[width=\linewidth]{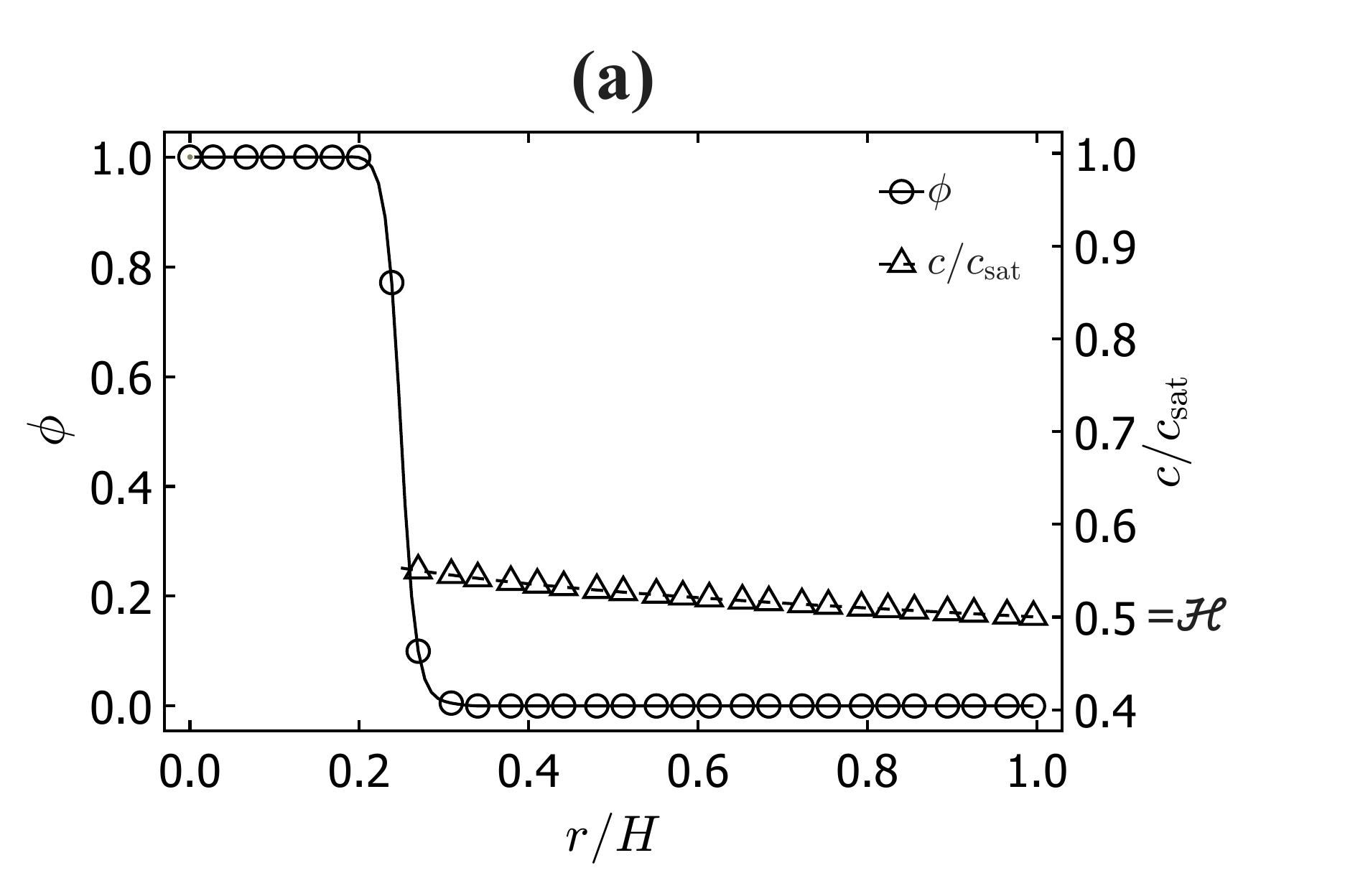}
\end{minipage}\hfill
\begin{minipage}[t]{0.48\columnwidth}
\centering
\includegraphics[width=\linewidth]{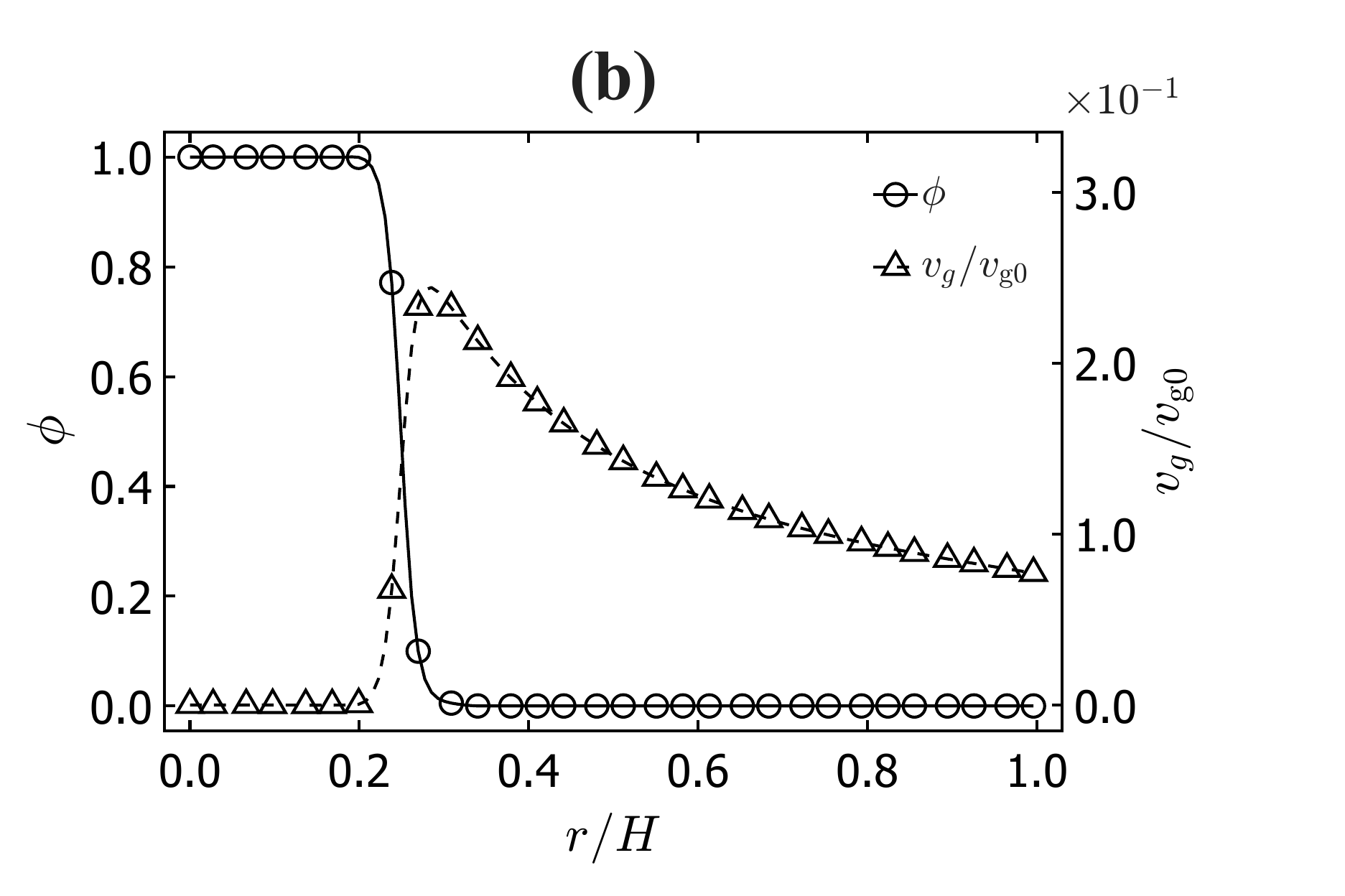}
\end{minipage}\\[0.5em]
\begin{minipage}[t]{0.48\columnwidth}
\centering     
\includegraphics[width=\linewidth]{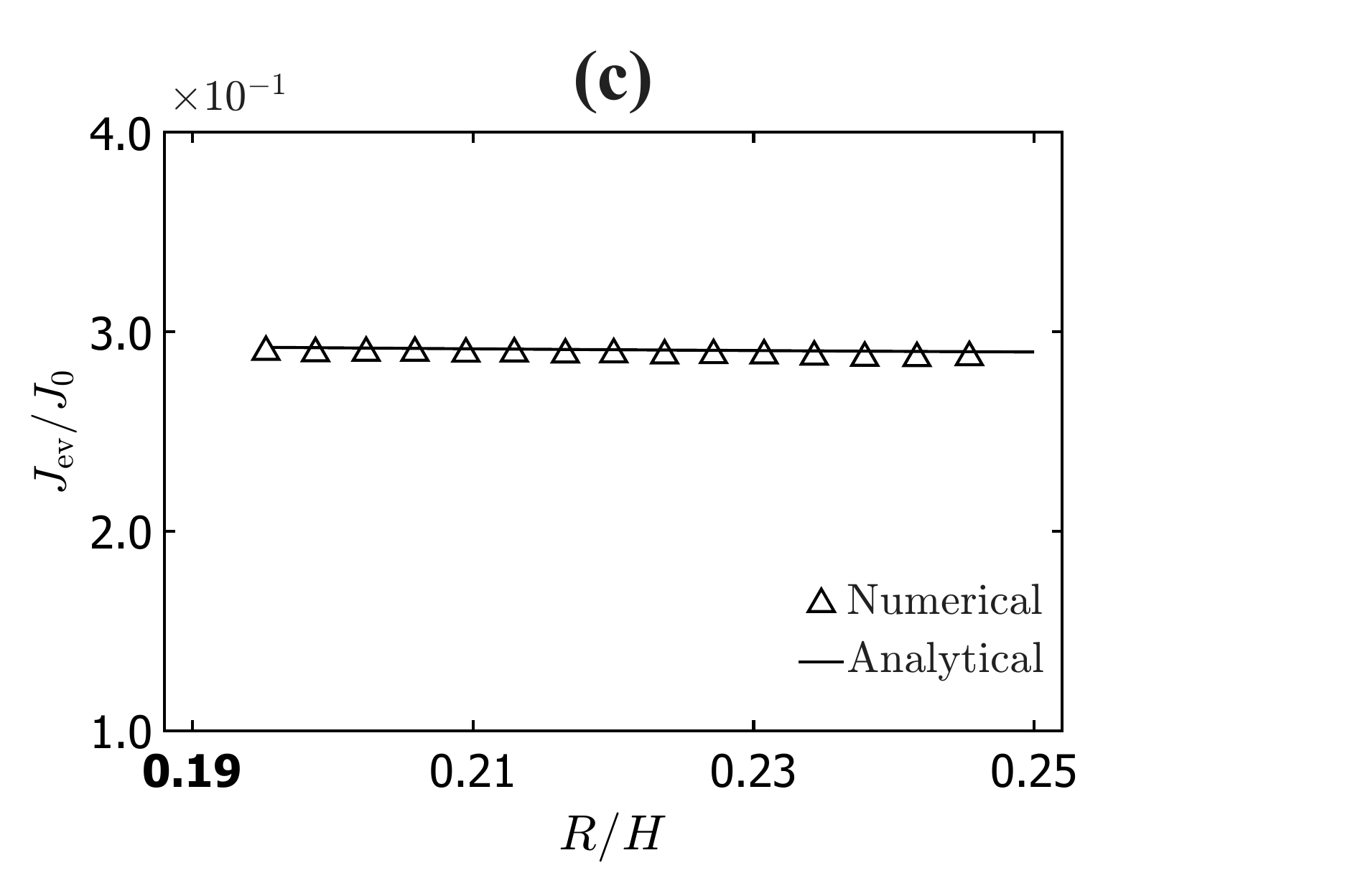}
\end{minipage}\hfill
\begin{minipage}[t]{0.48\columnwidth}
\centering     
\includegraphics[width=\linewidth]{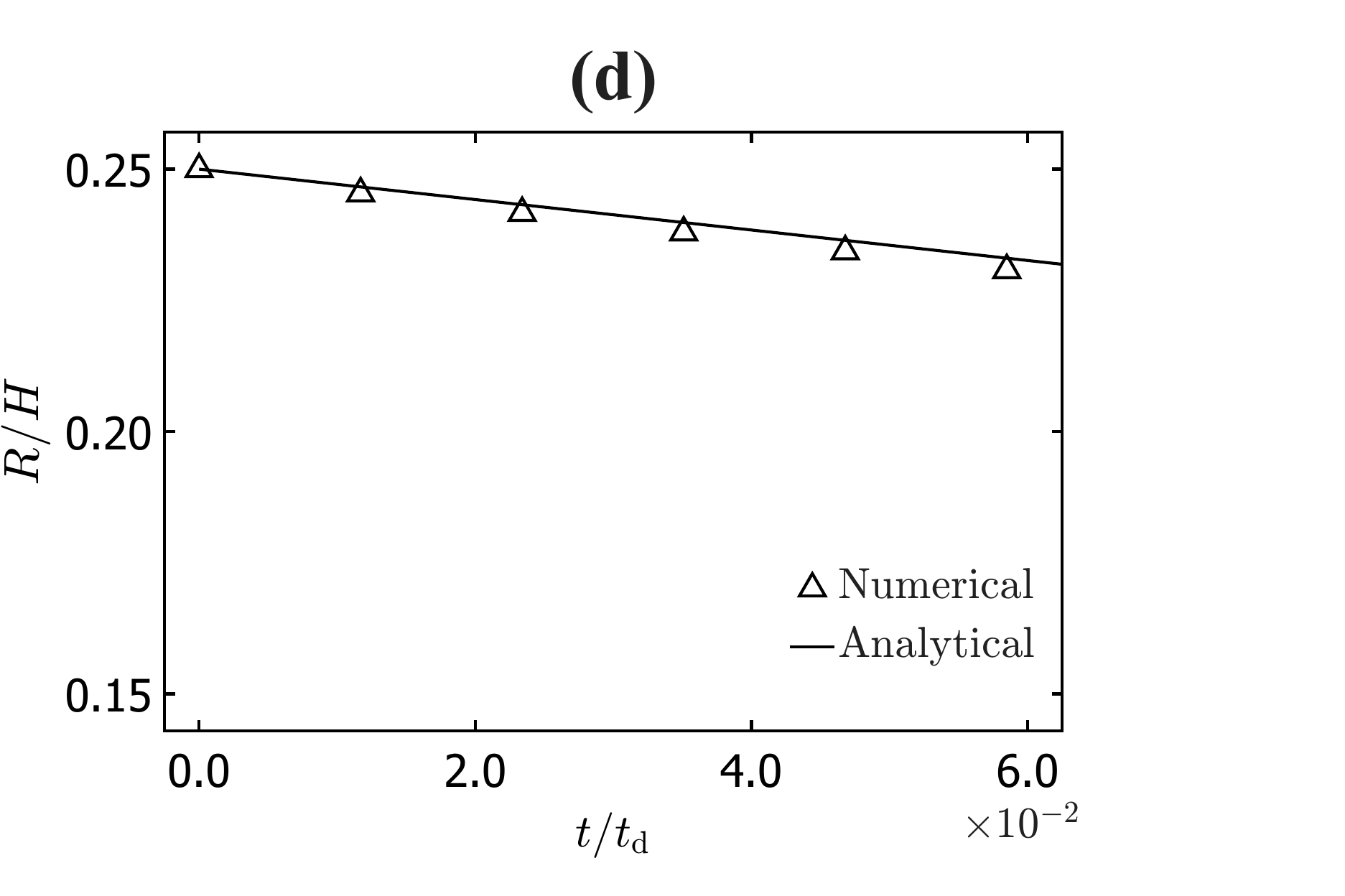}
\end{minipage}  
\caption{Cylindrical-droplet evaporation in the kinetic-limited, drying-dominated regime, associated with the limiting quadrant ($\mathrm{Da}\ll1$, $\mathrm{Ke}\ll1$) of Fig.~\ref{fig:regime_Da_Lambda}(a).
The geometry, common numerical settings, and reference scales are the same as in Fig.~\ref{Fig:Cylinder_Fast_NoKelvin} and $\mathrm{Ke}=0$, but $\mathrm{Da}_{\mathrm n}=0.3256$, giving $\mathrm{Da}(R_0)=0.113$.
(a,b) Numerical radial profiles at $t/t_{\mathrm d}\simeq1.1697\times10^{-3}$: $\phi$ (circles, left axes), with $c/c_{\mathrm{sat}}$ in (a) and $v_{\mathrm{g}}/v_{\mathrm{g0}}$ in (b) (triangles, right axes).
(c) Evaporation mass flux $J_{\mathrm{ev}}/J_0$ versus $R/H$. Open triangles show the DI interface-weighted average defined in Eq.~\eqref{Eq:Cylinder-ProfileFlux}, and the solid curve shows the SI prediction. 
(d) Droplet radius $R/H$ versus elapsed time $t/t_{\mathrm d}$ on linear axes. Open triangles show the DI results and the solid curve shows the quasi-steady SI prediction.
Definitions of plotted quantities, axis assignments, and DI/SI symbols follow Fig.~\ref{Fig:Cylinder_Fast_NoKelvin}. }
\label{Fig:Cylinder_Slow_NoKelvin}
\end{figure}

\begin{figure}[!tp]
\centering
\begin{minipage}[t]{0.48\columnwidth}
\centering
\includegraphics[width=\linewidth]{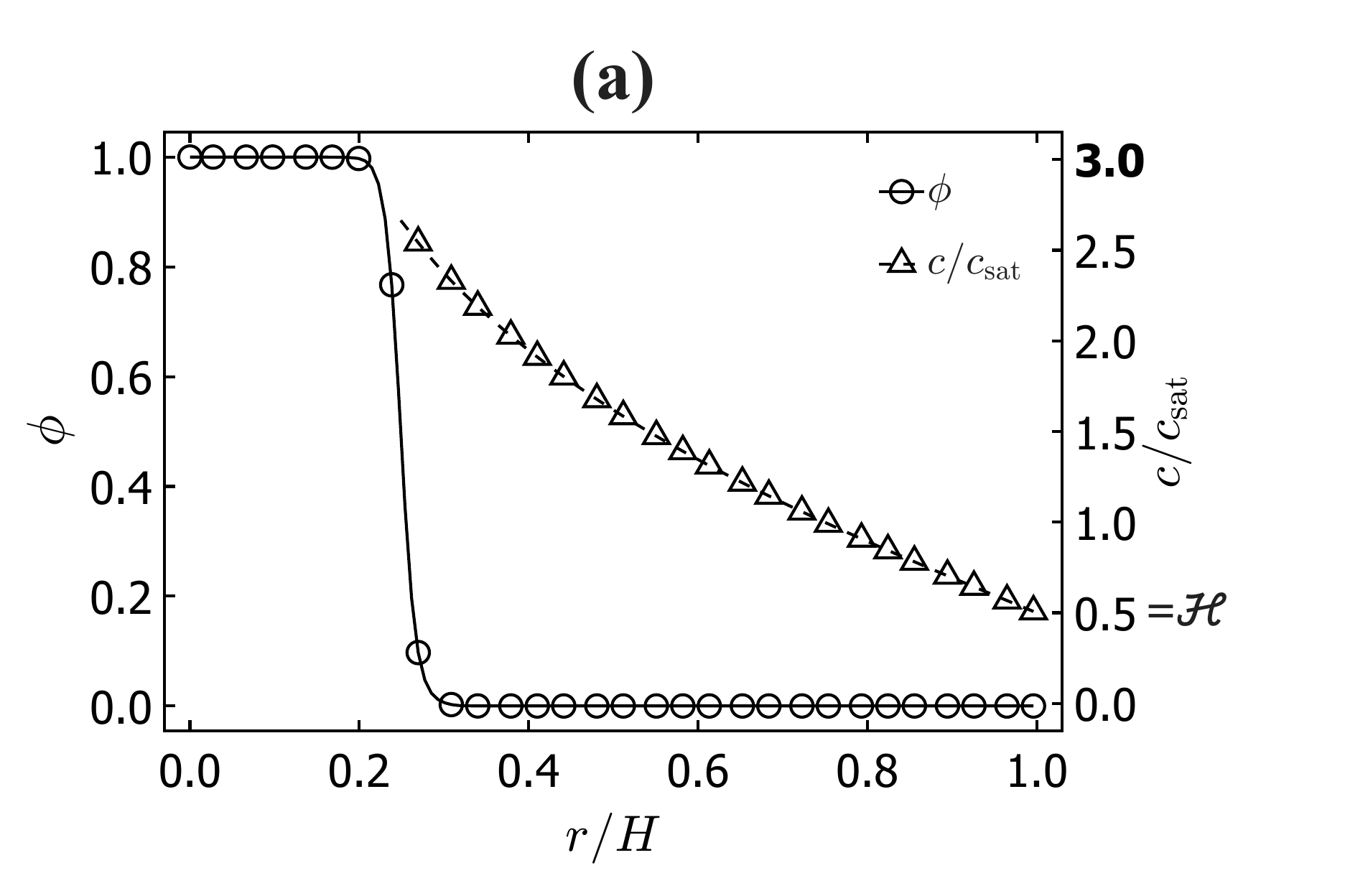}
\end{minipage}\hfill
\begin{minipage}[t]{0.48\columnwidth}
\centering
\includegraphics[width=\linewidth]{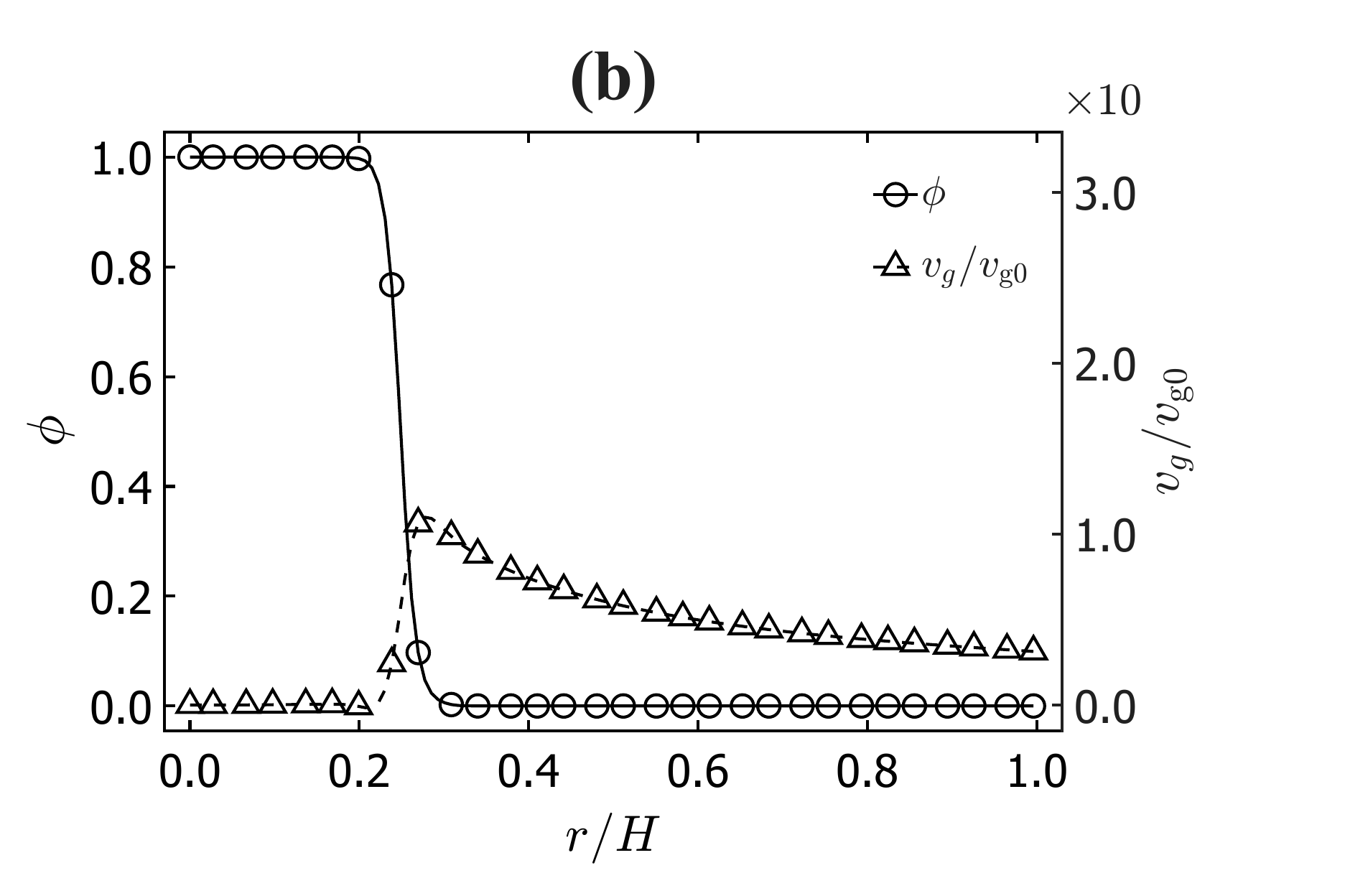}
\end{minipage}\\[0.5em]
\begin{minipage}[t]{0.48\columnwidth}
\centering
\includegraphics[width=\linewidth]{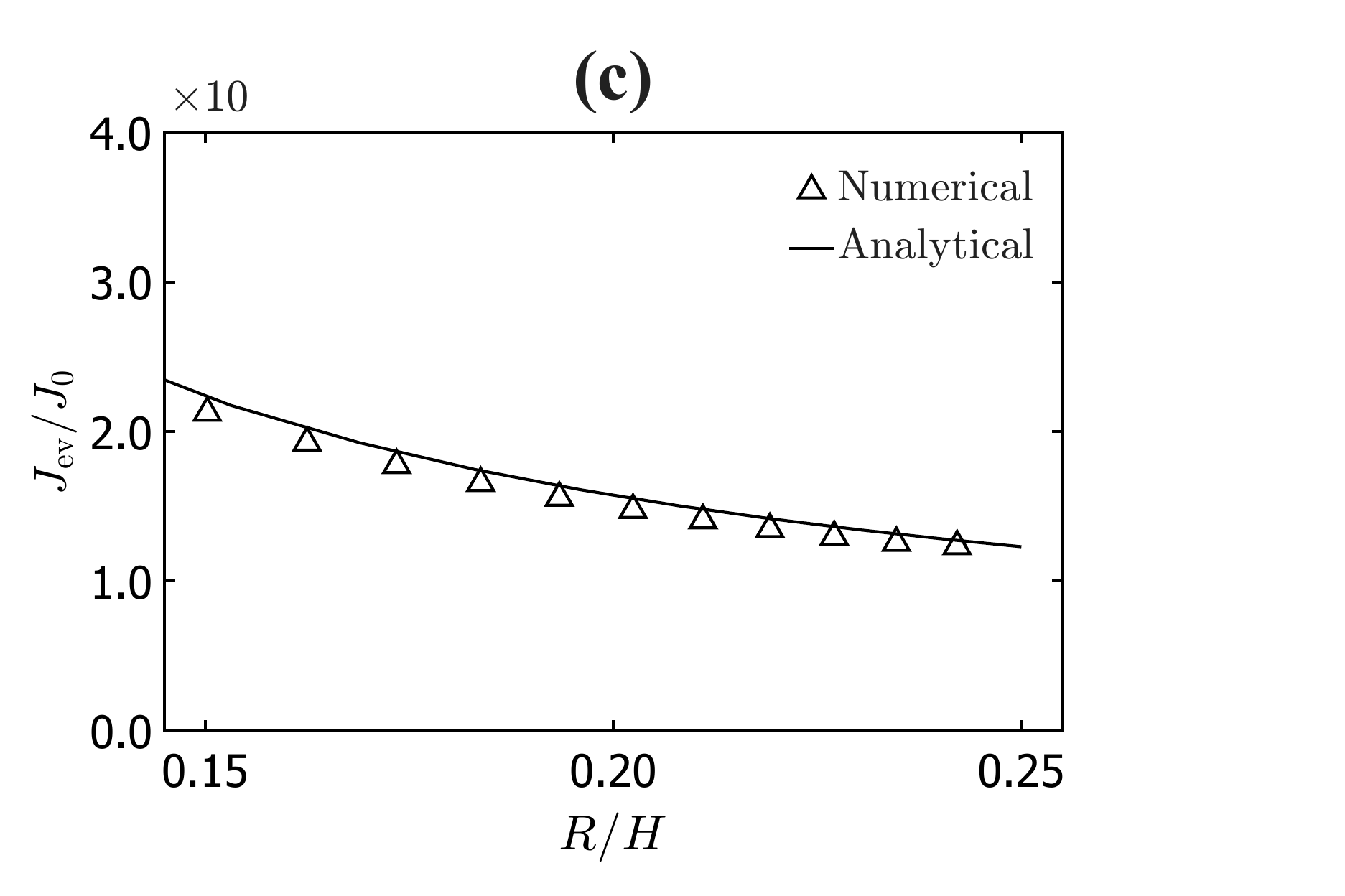}
\end{minipage}\hfill
\begin{minipage}[t]{0.48\columnwidth}
\centering
\includegraphics[width=\linewidth]{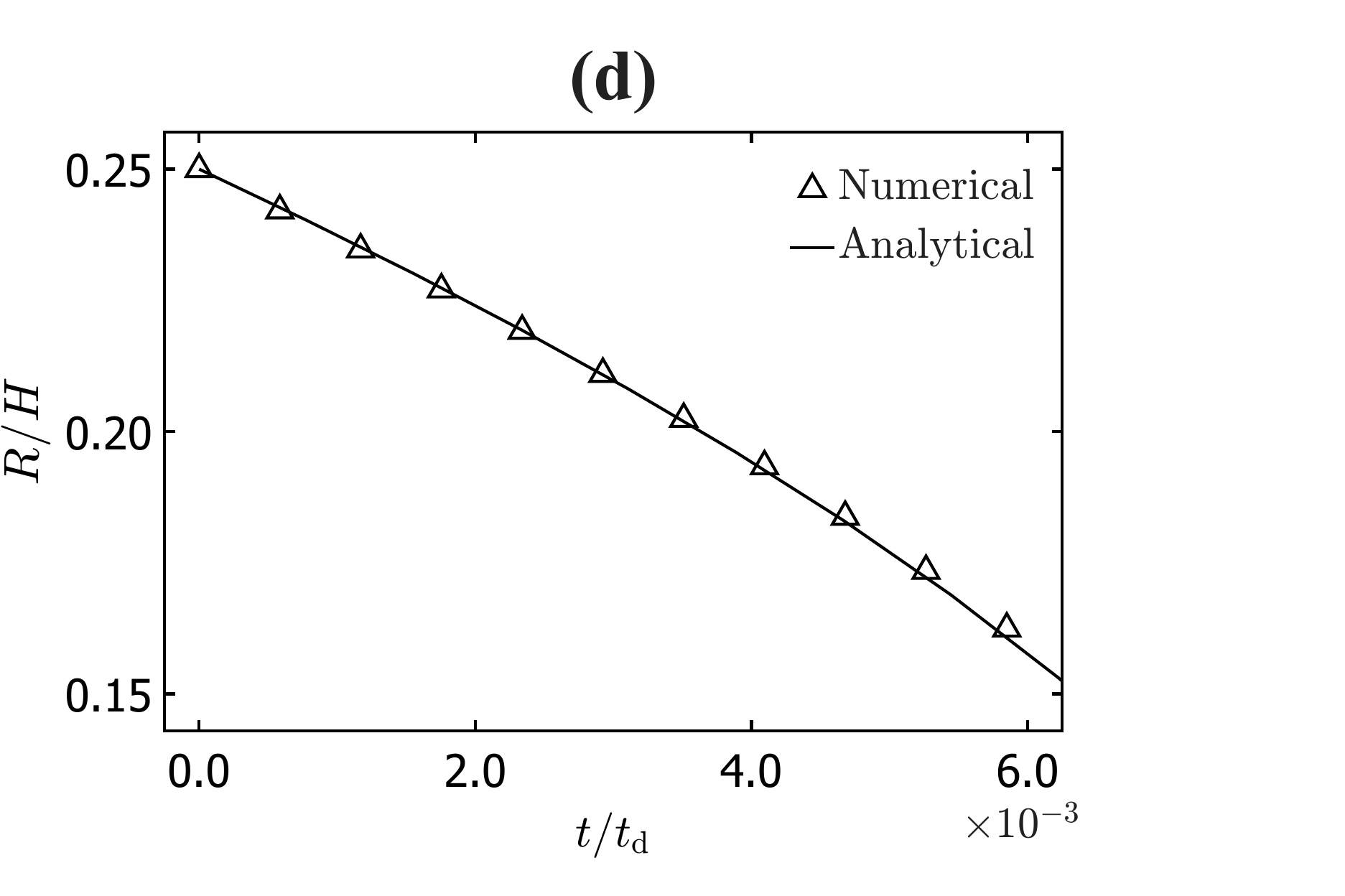}
\end{minipage}  
\caption{Cylindrical-droplet evaporation in the diffusion-limited, curvature-dominated regime, associated with the limiting quadrant ($\mathrm{Da}\gg1$, $\mathrm{Ke}\gg1$) of Fig.~\ref{fig:regime_Da_Lambda}(a).
The geometry, common numerical settings, and reference scales are the same as in Fig.~\ref{Fig:Cylinder_Fast_NoKelvin}, but $(\mathrm{Da}_{\mathrm n},\mathrm{Ke}_{\mathrm n}) =(16.283,4.2426)$, corresponding to $\ell_{\mathrm K}/H\simeq0.5$ and giving $\mathrm{Da}(R_0)\simeq5.64$, $\mathrm{Ke}(R_0)\simeq2.89$, and $\mathrm{Ke}_c(R_0)\simeq4$. 
(a,b) Numerical radial profiles at $t/t_{\mathrm d}\simeq5.8487\times10^{-5}$: $\phi$ (circles, left axes), with $c/c_{\mathrm{sat}}$ in (a) and $v_{\mathrm{g}}/v_{\mathrm{g0}}$ in (b) (triangles, right axes).
(c) Evaporation mass flux $J_{\mathrm{ev}}/J_0$ versus $R/H$. Open triangles show the DI interface-weighted average defined in Eq.~\eqref{Eq:Cylinder-ProfileFlux}, and the solid curve shows the SI prediction. 
(d) Droplet radius $R/H$ versus elapsed time $t/t_{\mathrm d}$ on linear axes. Open triangles show the DI results and the solid curve shows the quasi-steady SI prediction.
Definitions of plotted quantities, axis assignments, and DI/SI symbols follow Fig.~\ref{Fig:Cylinder_Fast_NoKelvin}. The SI reference uses the prescribed linear curvature correction specified with Eq.~\eqref{Eq:Benchmark-Transport}.}
  \label{Fig:Cylinder_Fast_EnhancedKelvin} 
\end{figure}

\begin{figure}[!tp]
\centering
\begin{minipage}[t]{0.48\columnwidth}
\centering
\includegraphics[width=\linewidth]{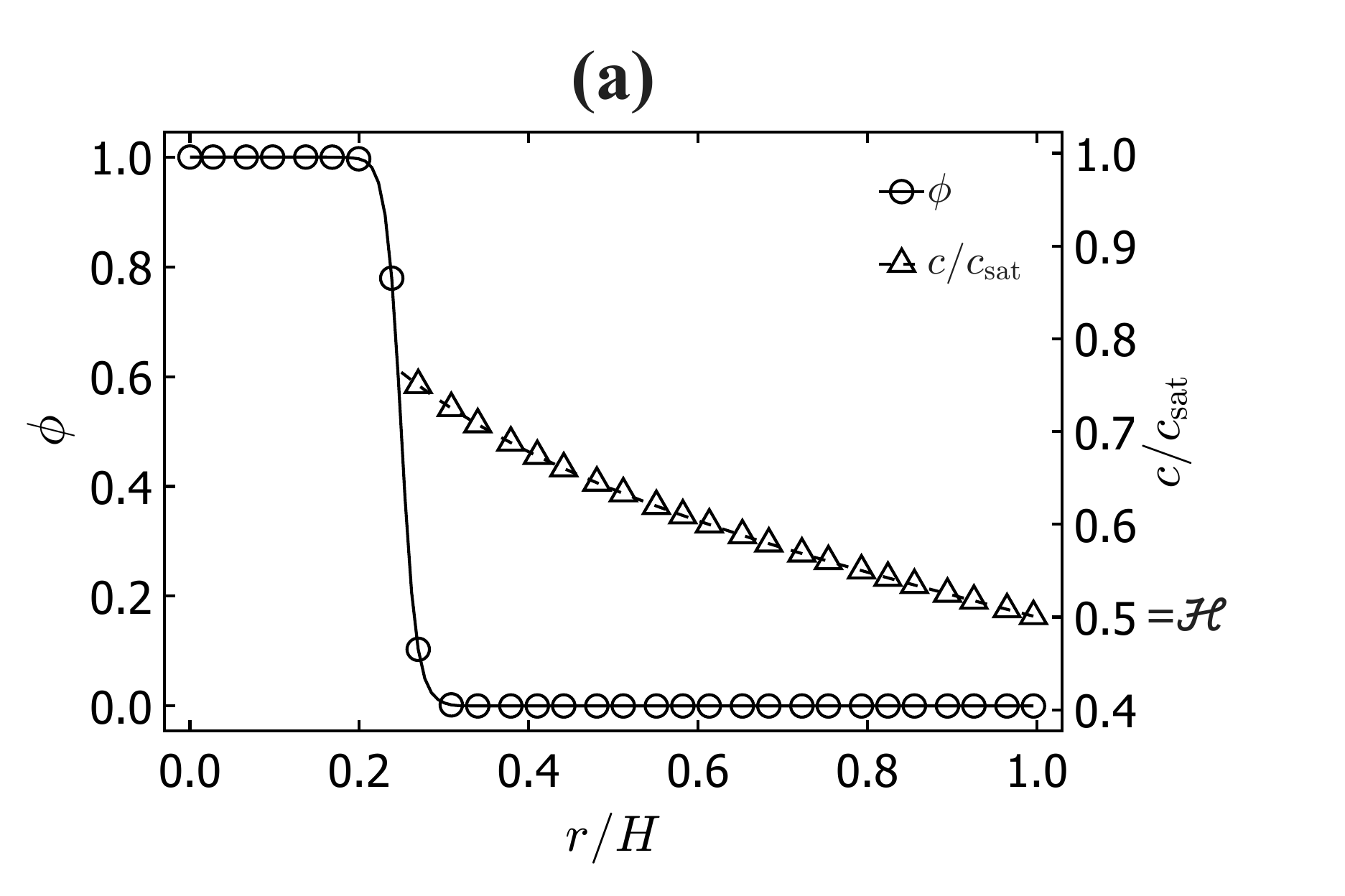}
\end{minipage}\hfill
\begin{minipage}[t]{0.48\columnwidth}
\centering
\includegraphics[width=\linewidth]{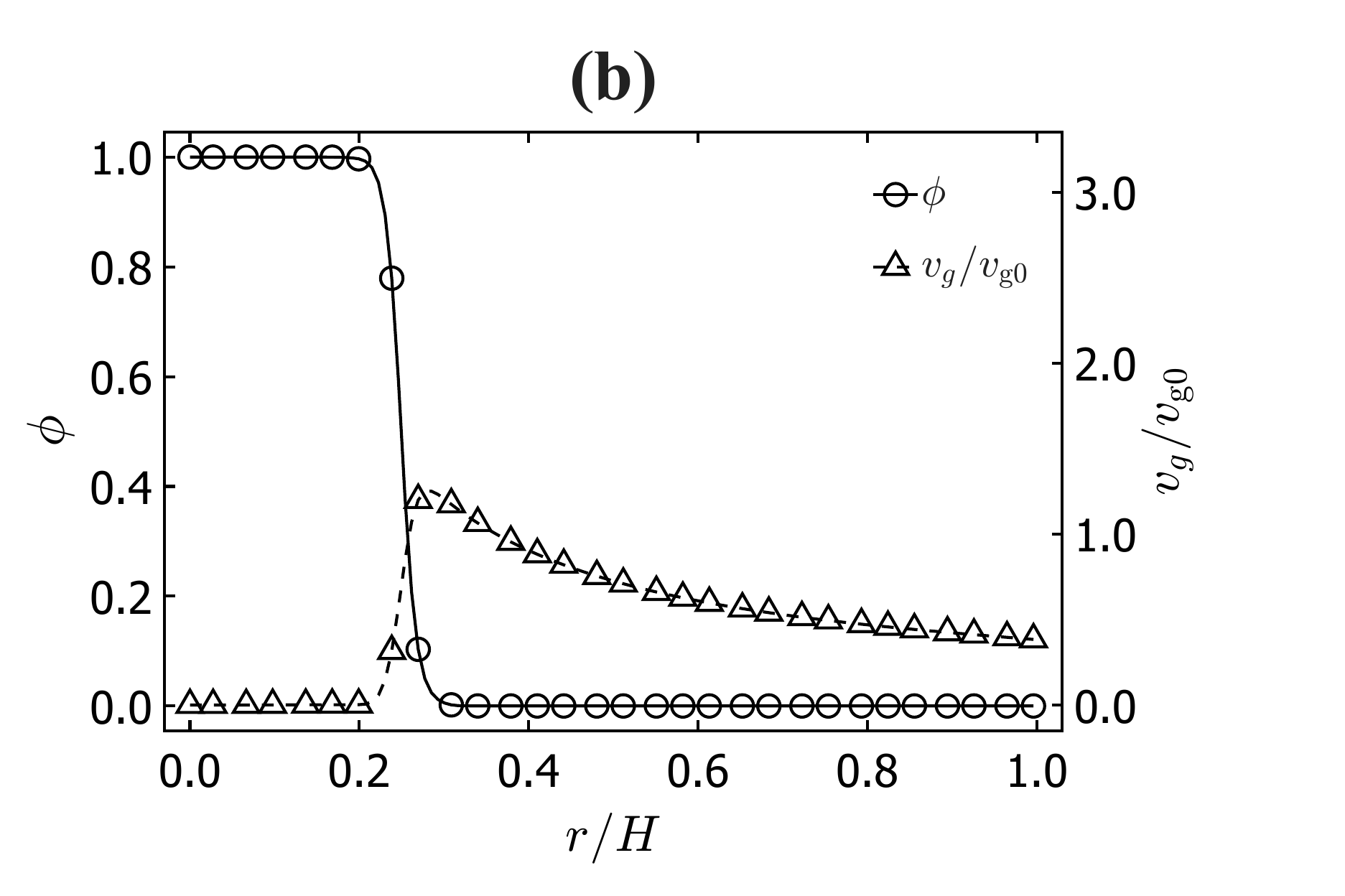}
\end{minipage}\\[0.5em]
\begin{minipage}[t]{0.48\columnwidth}
\centering
\includegraphics[width=\linewidth]{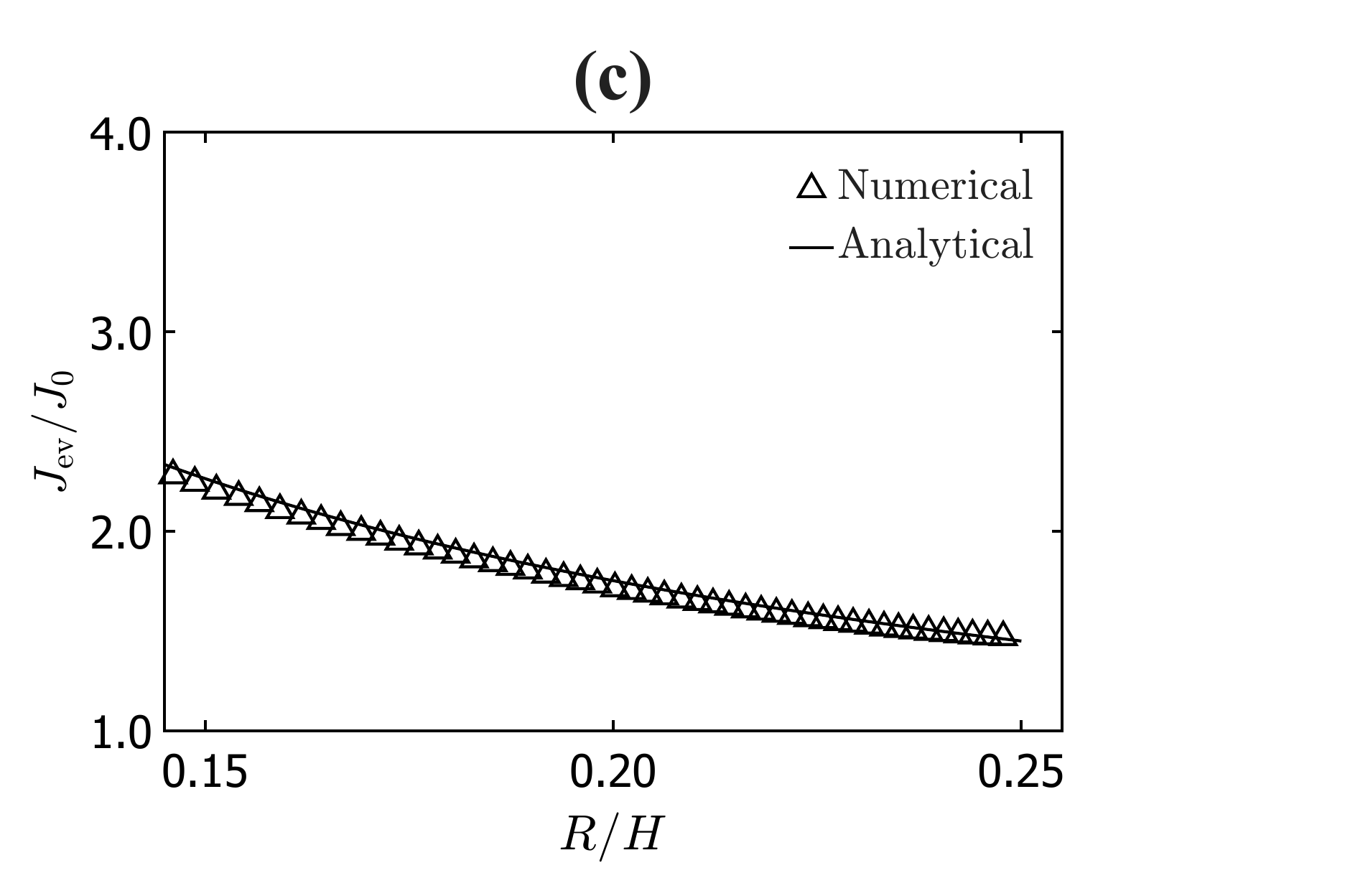}
\end{minipage}\hfill
\begin{minipage}[t]{0.48\columnwidth}
\centering
\includegraphics[width=\linewidth]{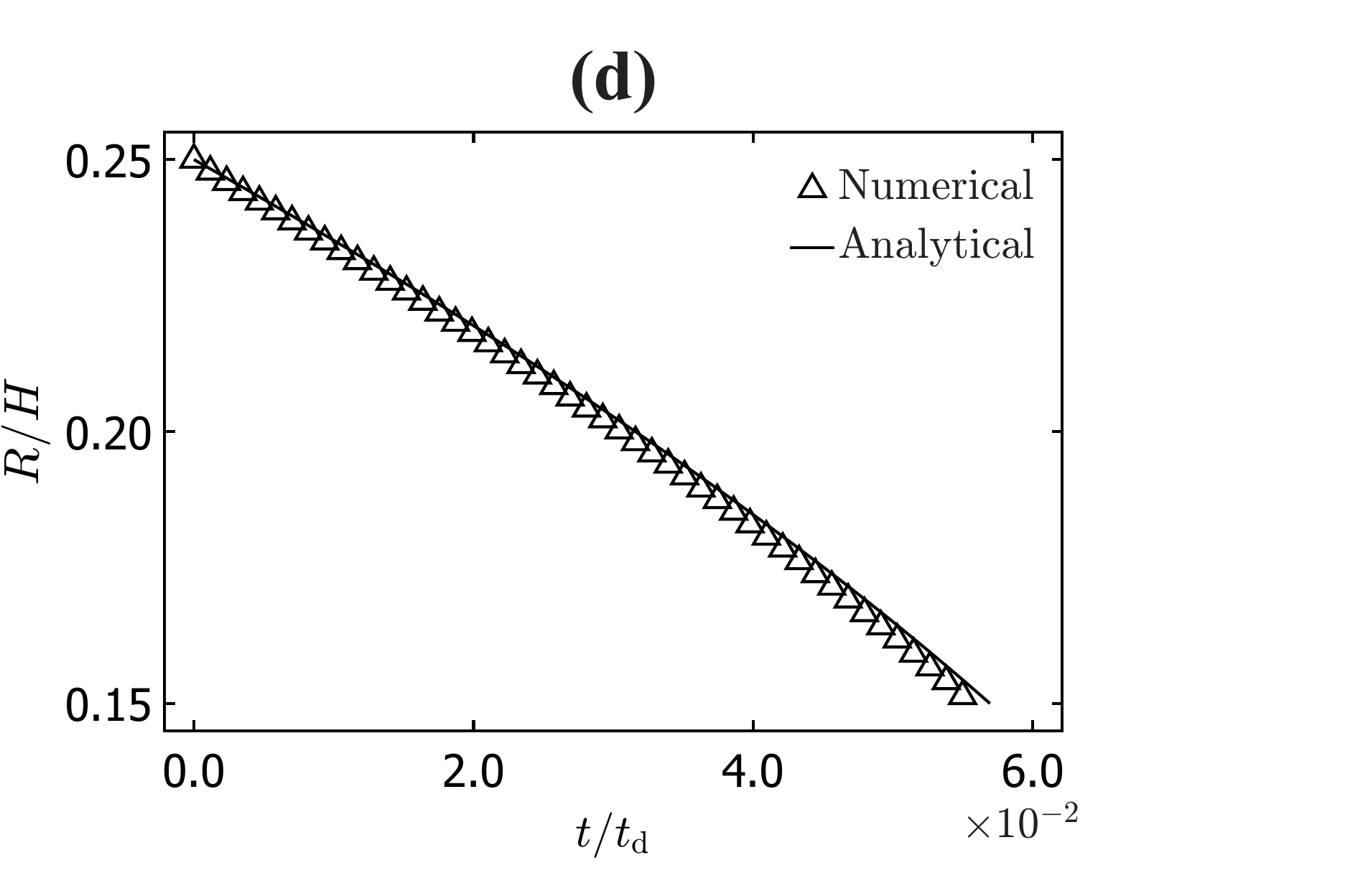}
\end{minipage}
\caption{Cylindrical-droplet evaporation in the kinetic-limited, curvature-dominated regime, associated with the limiting quadrant ($\mathrm{Da}\ll1$, $\mathrm{Ke}\gg1$) of Fig.~\ref{fig:regime_Da_Lambda}(a). The geometry, common numerical settings, and reference scales are the same as in Fig.~\ref{Fig:Cylinder_Fast_NoKelvin}, but $(\mathrm{Da}_{\mathrm n},\mathrm{Ke}_{\mathrm n})=(0.32567,4.2426)$, corresponding to $\ell_{\mathrm K}/H\simeq0.5$ and giving $\mathrm{Da}(R_0)\simeq0.113$, $\mathrm{Ke}(R_0)\simeq2.89$, and $\mathrm{Ke}_c(R_0)\simeq4$. 
(a,b) Numerical radial profiles at $t/t_{\mathrm d}\simeq1.1697\times10^{-4}$: $\phi$ (circles, left axes), with $c/c_{\mathrm{sat}}$ in (a) and $v_{\mathrm{g}}/v_{\mathrm{g0}}$ in (b) (triangles, right axes).
(c) Evaporation mass flux $J_{\mathrm{ev}}/J_0$ versus $R/H$. Open triangles show the DI interface-weighted average defined in Eq.~\eqref{Eq:Cylinder-ProfileFlux}, and the solid curve shows the SI prediction. 
(d) Droplet radius $R/H$ versus elapsed time $t/t_{\mathrm d}$ on linear axes. Open triangles show the DI results and the solid curve shows the quasi-steady SI prediction.
Definitions of plotted quantities, axis assignments, and DI/SI symbols follow Fig.~\ref{Fig:Cylinder_Fast_NoKelvin}. The SI reference uses the prescribed linear curvature correction specified with Eq.~\eqref{Eq:Benchmark-Transport}.}
\label{Fig:Cylinder_Slow_EnhancedKelvin} 
\end{figure}

In Figs.~\ref{Fig:Cylinder_Fast_NoKelvin}(c), \ref{Fig:Cylinder_Slow_NoKelvin}(c), \ref{Fig:Cylinder_Fast_EnhancedKelvin}(c), and \ref{Fig:Cylinder_Slow_EnhancedKelvin}(c), the reported DI evaporation mass flux is the interface-weighted average
\begin{equation}\label{Eq:Cylinder-ProfileFlux}
J_{\mathrm{ev}}(t)=\frac{\displaystyle\int_\Omega J_{\mathrm{ev}}(\boldsymbol x,t) |\nabla\phi(\boldsymbol x,t)|\,dA} {\displaystyle\int_\Omega |\nabla\phi(\boldsymbol x,t)|\,dx\,dz}.
\end{equation}
Here $\Omega$ is the full square cross section and $|\nabla\phi|=[(\partial_x\phi)^2+(\partial_z\phi)^2]^{1/2}$. The arguments distinguish the reported scalar $J_{\mathrm{ev}}(t)$ from the local diffuse-layer field $J_{\mathrm{ev}}(\boldsymbol x,t)$ corresponding to the dimensional form of Eq.~\eqref{Eq:Numerics-Kinetic}. The numerator is the integrated evaporation source per unit axial length, and the denominator is the diffuse-interface measure of the droplet perimeter. The relative differences quoted below compare the DI markers and SI curves for $J_{\mathrm{ev}}/J_0$ at the same radii. The radius comparisons use the selected $\phi=0.5$ crossing.

Figure~\ref{Fig:Cylinder_Fast_NoKelvin} represents the
diffusion-limited, drying-dominated regime in the lower-right
quadrant of Fig.~\ref{fig:regime_Da_Lambda}(a), with finite
$\mathrm{Da}(R_0)\simeq5.64$ and $\mathrm{Ke}=0$.
The initial annular SI solution gives
$c_{\mathrm{int}}/c_{\mathrm{sat}}\simeq0.924$
and $J_{\mathrm{ev}}/J_0\simeq2.44$.
The interface remains slightly below planar saturation because
$k_{\mathrm{ev}}^{-1}$ is finite.
The vapor concentration decreases towards $c_\infty$ in
Fig.~\ref{Fig:Cylinder_Fast_NoKelvin}(a), with the
approximately logarithmic radial dependence of
Eq.~\eqref{Eq:Benchmark-ProfileShapes}.
The outward gas speed decreases with distance in
Fig.~\ref{Fig:Cylinder_Fast_NoKelvin}(b), consistent with
$v_{\mathrm g}(r)=v_{\mathrm{g,int}}R/r$
[Appendix~\ref{Sec:1D-Diff-quasi1D},
Eq.~\eqref{Eq:quasi1D2D-vg}].
This differs from the spatially constant gas speed above a planar
film. The SI liquid velocity vanishes by regularity at the axis.

As the cylindrical droplet shrinks, the decreasing gas diffusion
resistance increases the evaporation mass flux per unit
interfacial area. The DI values in
Fig.~\ref{Fig:Cylinder_Fast_NoKelvin}(c) reproduce this increase,
while lying about $5$--$6\%$ below the SI curve.
An increase in $J_{\mathrm{ev}}$ does not imply an increase in
total evaporation: with $\ell_{\mathrm K}=0$, the SI mass-loss
rate per unit axial length, $2\pi R J_{\mathrm{ev}}$, decreases
during shrinkage, as shown in
Appendix~\ref{Sec:1D-Diff-quasi1D},
Eq.~\eqref{Eq:AppB-CylinderTotalLossSlope} and the subsequent
finite-parameter argument.
The radius history in Fig.~\ref{Fig:Cylinder_Fast_NoKelvin}(d)
follows the SI prediction more closely.
The diffusion-limited interpretation is the logarithmically
corrected $R^2$ law in
Eq.~\eqref{Eq:Benchmark-LogRadiusSquared}.
The plotted SI history also retains finite
$k_{\mathrm{ev}}^{-1}$ and is not replaced by a pure power law.

Figure~\ref{Fig:Cylinder_Slow_NoKelvin} represents the
kinetic-limited, drying-dominated regime in the lower-left
quadrant of Fig.~\ref{fig:regime_Da_Lambda}(a).
Relative to Fig.~\ref{Fig:Cylinder_Fast_NoKelvin},
$k_{\mathrm{ev}}$ is reduced by a factor of approximately $50$,
giving $\mathrm{Da}(R_0)\simeq0.113$, while
$\ell_{\mathrm K}=0$ and $\mathrm{Ke}=0$ are unchanged.
The initial SI values are
$c_{\mathrm{int}}/c_{\mathrm{sat}}\simeq0.550$
and $J_{\mathrm{ev}}/J_0\simeq0.290$.
The normalized interfacial vapor fraction near
$c_\infty/c_{\mathrm{sat}}=0.500$
and weaker outward gas flow in
Fig.~\ref{Fig:Cylinder_Slow_NoKelvin}(a,b) follow from the lower
rate of interfacial vapor production.
In the kinetic limit,
$J_{\mathrm{ev}}\simeq k_{\mathrm{ev}}c_{\mathrm{sat}}
(1-\mathcal H)$ is independent of $R$
[Appendix~\ref{Sec:1D-Diff-quasi1D},
Eqs.~\eqref{Eq:quasi1D2D-vg_smallDa_Kelvin2}
and~\eqref{Eq:AppB-CylinderKineticDry}].

The finite gas diffusion resistance produces a small increase
in $J_{\mathrm{ev}}$ as $R$ decreases.
The DI averages in Fig.~\ref{Fig:Cylinder_Slow_NoKelvin}(c)
lie about $1\%$ below the SI prediction, a smaller difference
than in Fig.~\ref{Fig:Cylinder_Fast_NoKelvin}(c).
The nearly constant evaporation mass flux gives an almost
constant recession speed $-\dot R$.
Accordingly, Fig.~\ref{Fig:Cylinder_Slow_NoKelvin}(d)
shows an approximately linear decrease in $R$ over the displayed
interval, with the numerical radii slightly below the SI curve.
This is consistent with the kinetic, undersaturation-driven
law in Table~\ref{Tab:CylindricalLaws}.

Figure~\ref{Fig:Cylinder_Fast_EnhancedKelvin} represents the
diffusion-limited, curvature-dominated regime in the upper-right
quadrant of Fig.~\ref{fig:regime_Da_Lambda}(a).
The finite initial values are
$\mathrm{Da}(R_0)\simeq5.64$,
$\mathrm{Ke}(R_0)\simeq2.89$, and
$\mathrm{Ke}_c(R_0)=4$.
Thus $\mathrm{Da}(R_0)\mathrm{Ke}_c(R_0)\simeq22.6$
exceeds the threshold in
Eq.~\eqref{Eq:Benchmark-PlanarThreshold}.
The initial SI value
$c_{\mathrm{int}}/c_{\mathrm{sat}}\simeq2.62$
is above planar saturation but below
$c_{\mathrm{sat}}^{\mathrm{eq,lin}}(R_0)/c_{\mathrm{sat}}=3$,
consistent with Fig.~\ref{Fig:Cylinder_Fast_EnhancedKelvin}(a).
Relative to Fig.~\ref{Fig:Cylinder_Fast_NoKelvin},
the initial SI evaporation mass flux increases from
$J_{\mathrm{ev}}/J_0\simeq2.44$ to
$J_{\mathrm{ev}}/J_0\simeq12.3$, with a correspondingly
stronger outward gas flow in
Fig.~\ref{Fig:Cylinder_Fast_EnhancedKelvin}(b).

During shrinkage, the curvature contribution
$c_{\mathrm{sat}}\ell_{\mathrm K}/R$ increases and the gas
diffusion resistance $H_{\mathrm g}/(\rho_{\mathrm{g0}}D_{\mathrm v})$
decreases. Both changes increase $J_{\mathrm{ev}}$.
The DI averages in
Fig.~\ref{Fig:Cylinder_Fast_EnhancedKelvin}(c)
lie about $3$--$5\%$ below the SI curve; the radius history in
Fig.~\ref{Fig:Cylinder_Fast_EnhancedKelvin}(d)
is closer to its reference.
In the dilute-vapor limit with $\mathrm{Da}\gg1$
and $\mathrm{Ke}_c\gg1$,
$-\dot R\propto[R^2\ln(R_{\mathrm e}/R)]^{-1}$,
which integrates to the $F_3$ law in
Table~\ref{Tab:CylindricalLaws}
[Appendix~\ref{Sec:1D-Diff-quasi1D},
Eqs.~\eqref{Eq:quasi1D2D-R_DL_scaling_Kelvin}
and~\eqref{Eq:AppB-CylinderDiffusionCurvature}].
The finite-parameter SI curve retains ambient undersaturation
and interfacial kinetic resistance; the comparison therefore
does not establish a pure $R^3$ law.

Figure~\ref{Fig:Cylinder_Slow_EnhancedKelvin} represents the
kinetic-limited, curvature-dominated regime in the upper-left
quadrant of Fig.~\ref{fig:regime_Da_Lambda}(a),
with $\mathrm{Da}(R_0)\simeq0.113$,
$\mathrm{Ke}(R_0)\simeq2.89$, and
$\mathrm{Ke}_c(R_0)=4$.
The initial product
$\mathrm{Da}(R_0)\mathrm{Ke}_c(R_0)\simeq0.451$
is below the threshold in
Eq.~\eqref{Eq:Benchmark-PlanarThreshold}.
Consequently,
$c_{\mathrm{int}}/c_{\mathrm{sat}}\simeq0.752<1$
in the initial SI solution, consistent with
Fig.~\ref{Fig:Cylinder_Slow_EnhancedKelvin}(a).
Although the prescribed equilibrium fraction is the same as in
Fig.~\ref{Fig:Cylinder_Fast_EnhancedKelvin}(a),
the larger kinetic resistance $k_{\mathrm{ev}}^{-1}$
keeps $c_{\mathrm{int}}$ below planar saturation.
At fixed parameters,
$\mathrm{Da}(R)\mathrm{Ke}_c(R)\propto
\ln(R_{\mathrm e}/R)$; in this case,
$\mathrm{Da}(R)\mathrm{Ke}_c(R)\simeq0.618$
at $R/H=0.15$, still below the threshold.

Curvature gives a strong radius dependence even when
interfacial kinetics controls the evaporation rate.
Compared with Fig.~\ref{Fig:Cylinder_Slow_NoKelvin}(c),
the initial SI evaporation mass flux increases from
$J_{\mathrm{ev}}/J_0\simeq0.290$ to
$J_{\mathrm{ev}}/J_0\simeq1.45$.
The DI averages in
Fig.~\ref{Fig:Cylinder_Slow_EnhancedKelvin}(c)
follow the subsequent increase to within about $2\%$ of the
plotted SI curve.
For $\mathrm{Da}\ll1$, Eq.~\eqref{Eq:Benchmark-RadiusODE}
reduces to
\begin{equation}
\label{Eq:Benchmark-KineticCylinder}
-\dot R\simeq
\frac{k_{\mathrm{ev}}c_{\mathrm{sat}}}{\rho_{\mathrm{l0}}}
\left(1-\mathcal H+\frac{\ell_{\mathrm K}}{R}\right),
\end{equation}
as derived in Appendix~\ref{Sec:1D-Diff-quasi1D},
Eq.~\eqref{Eq:quasi1D2D-R_smallDa_Kelvin}.
When $\mathrm{Ke}_c\gg1$ throughout the radius interval,
integration gives
$R_0^2-R^2\simeq
2k_{\mathrm{ev}}c_{\mathrm{sat}}\ell_{\mathrm K}
t/\rho_{\mathrm{l0}}$
[Eq.~\eqref{Eq:AppB-CylinderKineticCurvature}].
The SI curve in
Fig.~\ref{Fig:Cylinder_Slow_EnhancedKelvin}(d)
retains both the ambient-undersaturation contribution and
gas diffusion resistance; the numerical radius decreases
slightly faster over the displayed interval.
Here the limiting squared-radius law originates from the
curvature dependence of interfacial phase change.

The increase caused by the prescribed curvature correction can
be compared directly between the two pairs of figures.
At the same radius and $k_{\mathrm{ev}}$,
Eq.~\eqref{Eq:Benchmark-Resistance} gives
$J_{\mathrm{ev}}(\ell_{\mathrm K})/
J_{\mathrm{ev}}(0)\simeq
[c_{\mathrm{sat}}^{\mathrm{eq,lin}}(R)-c_\infty]/
(c_{\mathrm{sat}}-c_\infty)=1+\mathrm{Ke}_c(R)$.
At $R=R_0$, $\mathrm{Ke}_c(R_0)=4$, so the total concentration
difference is increased by a factor of $5$, even though
$c_{\mathrm{sat}}^{\mathrm{eq,lin}}(R_0)/c_{\mathrm{sat}}=3$.
The full SI calculations give an initial evaporation mass flux
ratio of approximately $12.296/2.441\simeq5.04$ between
Figs.~\ref{Fig:Cylinder_Fast_EnhancedKelvin}(c)
and~\ref{Fig:Cylinder_Fast_NoKelvin}(c), and approximately
$1.4495/0.2898\simeq5.00$ between
Figs.~\ref{Fig:Cylinder_Slow_EnhancedKelvin}(c)
and~\ref{Fig:Cylinder_Slow_NoKelvin}(c).
The latter comparison uses the nearly equal numerical inputs
$\mathrm{Da}_{\mathrm n}=0.32567$ and $0.3256$.

Changing gas diffusion resistance and changing droplet radius
are not equivalent comparisons when $\ell_{\mathrm K}>0$.
At fixed $k_{\mathrm{ev}}$ and fixed concentration difference
$c_{\mathrm{sat}}^{\mathrm{eq,lin}}-c_\infty$,
the response to $H_{\mathrm g}$ is
$\partial\ln J_{\mathrm{ev}}/\partial\ln H_{\mathrm g}
\simeq-\mathrm{Da}/(1+\mathrm{Da})$
[Appendix~\ref{Sec:1D-Diff-quasi1D},
Eq.~\eqref{Eq:AppB-CylinderGasSensitivity}].
Along a shrinking cylindrical droplet, the curvature contribution
also changes, giving
\begin{equation}
\label{Eq:Benchmark-RadiusSensitivity}
\frac{d\ln J_{\mathrm{ev}}}{d\ln R}\simeq
-\frac{\mathrm{Ke}_c}{1+\mathrm{Ke}_c}
-\frac{\mathrm{Da}}{1+\mathrm{Da}}
\left[1-\frac{1}{\ln(R_{\mathrm e}/R)}\right],
\end{equation}
as derived in Appendix~\ref{Sec:1D-Diff-quasi1D},
Eq.~\eqref{Eq:AppB-CylinderRadiusSensitivity}.
The first term describes the change in
$c_{\mathrm{sat}}\ell_{\mathrm K}/R$; the second describes the
change in $H_{\mathrm g}/(\rho_{\mathrm{g0}}D_{\mathrm v})$.
Thus, for $\mathrm{Da}\ll1$ and $\mathrm{Ke}_c\gg1$,
$J_{\mathrm{ev}}\propto R^{-1}$ to leading order even though
its sensitivity to gas diffusion resistance is small.
This explains the increasing evaporation mass flux in
Fig.~\ref{Fig:Cylinder_Slow_EnhancedKelvin}(c), compared with
the nearly constant value in
Fig.~\ref{Fig:Cylinder_Slow_NoKelvin}(c).

In summary, the calculations in this section reproduce the different vapor concentration profiles, evaporation mass flux trends, and interface recession in planar and cylindrical geometries across different evaporation regimes. The SI references retain finite $k_{\mathrm{ev}}^{-1}$, Stefan advection, and the prescribed curvature correction; the four limiting laws explain their behavior. The cylindrical DI and SI outer boundaries differ, and the reported resolution is $\xi/\Delta x\simeq4.16$, with $\xi/R$ increasing from $0.13$ to about $0.22$ as $R/H$ decreases from $0.25$ to $0.15$. The comparisons therefore establish agreement of the displayed observables at this resolution, rather than a separate mesh- or interface-thickness-convergence result.

\section{Concluding remarks}\label{sec:summary}

We have developed a thermodynamically consistent diffuse-interface (DI) framework for evaporation of a pure volatile solvent into a vapor--carrier-gas mixture, in which two-phase hydrodynamics, gas-phase vapor transport (including Stefan flow), capillarity, and finite-rate interfacial phase change are coupled within a single continuum description derived from Onsager's variational principle \cite{Doi2011,Anderson1998,Lowengrub1998,AbelsGarckeGruen2012}. The formulation is designed to retain direct physical interpretability in terms of classical evaporation mechanisms while enabling interface-resolving calculations in evolving geometries without explicit interface tracking \cite{BrutinStarov2018,WilsonDAmbrosio2023}.

The sharp-interface analysis connects this formulation to the corresponding bulk transport equations and interfacial mass balances. With regular vapor fields, vanishing outer  relative phase fluxes, and negligible integrated tangential phase transport, thin-interface integration recovers the interfacial mass-flux and Stefan conditions. For an equilibrated phase profile at fixed surface tension, the interfacial free energy approaches the capillary surface energy. An independently formulated two-sided sharp-interface (SI) model supplies the quasi-steady reference solutions, incorporating Hertz--Knudsen-type interfacial kinetic resistance and Kelvin/Gibbs--Thomson curvature corrections to the thermodynamic driving force. This comparison makes transparent which transport mechanisms the DI formulation represents. A full viscous and dissipative SI correspondence additionally requires consistent treatment of the phase-change-induced velocity jump.

The scaling analysis clarifies the regime structure of evaporation by identifying the dominant dimensionless groups. In the slow-evaporation limit with dilute vapor and negligible imposed or buoyancy-driven gas convection, the primary organization reduces to a regime map in the $(\mathrm{Da},\mathrm{Ke})$ plane: $\mathrm{Da}$ compares gas-phase transport resistance with interfacial kinetic resistance, while $\mathrm{Ke}$ compares curvature-induced shifts in the equilibrium vapor chemical potential with the chemical-potential deficit imposed by ambient undersaturation. These comparisons distinguish four limiting combinations of rate control and thermodynamic driving. For cylindrical droplets, the reference solutions with the prescribed affine curvature law yield four limiting recession laws while retaining the logarithmic transport resistance of a finite gas domain. Curvature-dominated interfacial kinetics gives a squared-radius law, whereas diffusion-control evaporation driven by ambient undersaturation gives a logarithmically corrected squared-radius relation. An apparent squared-radius trend alone therefore does not uniquely identify the rate-controlling mechanism. Geometry also controls the evolving gas resistance per unit interfacial area: it increases above a receding planar film but decreases as a cylindrical droplet shrinks within $R<R_{\mathrm e}/e$. The planar-film and suspended cylindrical-drop calculations reproduce the principal flux and recession trends of the quasi-steady SI references at the reported resolution, with closer flux agreement for the planar and cylindrical-droplet cases with the smaller interfacial kinetic coefficient $k_{\mathrm{ev}}$. The enhanced-curvature calculations prescribe the curvature coefficient independently of the mechanical surface tension.

The present model is intentionally minimal in several respects. It assumes isothermal conditions, ideal-mixture thermodynamics for the vapor--carrier-gas mixture, quasi-incompressible hydrodynamics with constant intrinsic phase densities, and a clean interface without surface rheology or surfactant transport \cite{BrutinStarov2018,WilsonDAmbrosio2023}. Thermal transport, latent-heat effects, and thermocapillary (Marangoni) stresses are neglected; these can become important under strong evaporative cooling, external heating, or limited heat supply through the substrate. Dynamic wetting and contact-angle hysteresis remain outside the present study, as do multicomponent-liquid effects such as composition-dependent volatility, solutal Marangoni stresses, and non-ideal solution thermodynamics.

Because the framework is variational and keeps the competing evaporation mechanisms explicit, it provides a systematic route for incorporating additional couplings that are central in applications of drying and pattern formation. Natural extensions include: (i) non-axisymmetric and nonuniform evaporation, including diffusive shielding between neighboring droplets, and externally forced gas flows that provide an independently controlled contribution to vapor advection; (ii) binary or multicomponent liquids with composition-dependent activities and interfacial kinetics, relevant to inks, coatings, and solvent processing of polymer films \cite{Derby2010,ZhouDoi2017,Xu2019Macromolecules}; (iii) non-isothermal evaporation with an energy equation, latent heat, and thermo-solutal Marangoni stresses \cite{XuLiuQian2012}; (iv) sessile-droplet evaporation with dynamic wetting, a generalized Navier boundary condition, and contact-angle hysteresis or pinning, formulated consistently with interfacial phase change \cite{XuLiuQian2012,XuQian2017Boundary}; (v) evaporation on curved or textured substrates and from porous media~\cite{Zhang2022PorousEvaporation, Fei2024Heterogeneity}, using the diffuse-resistance-domain (DRD) and diffuse-domain (DDM) approaches to represent complex solid--fluid geometries and interfacial coupling \cite{GaoLiXu2025DRD,Xu2026DDM}; (vi) coupling to electrokinetics through ionic transport, electric potential, and electrical stresses, including electrowetting \cite{Mampallil2012Electrowetting}, and to acoustic or magnetic actuation where appropriate; and (vii) evaporation of complex fluids where solvent loss couples to phase separation, gelation, or vitrification, so that evaporation-driven flows compete with intrinsic coarsening and Ostwald-ripening dynamics \cite{LifshitzSlyozov1961,Wagner1961,Voorhees1992,NaraighGloster2019}. For sessile droplets, these extensions require consistent treatment of substrate geometry and topology, contact-line dynamics, and the weak compensating liquid flow across widely separated capillary and evaporation timescales. From an experimental perspective, the $(\mathrm{Da},\mathrm{Ke})$ regime map suggests systematic tests in which humidity and droplet size are varied to traverse from ambient-undersaturation-dominated behavior to curvature-sensitive regimes. Interfacial coatings provide a possible means of varying transfer resistance, provided their accompanying effects on equilibrium and surface stresses are also accounted for.

\section*{Acknowledgements}
We thank Tiezheng Qian, Xiao-Ping Wang, Zhenlin Guo, and Zhihao Li for some useful discussions, tests, and comments. X. Xu is supported partly by the National Natural Science Foundation of China (NSFC, No.~12131010). 
 
\emph{Use of AI-assisted tools.} During the preparation of this work, the authors used ChatGPT (OpenAI) to assist with literature searches, discussions of model formulation and mathematical derivations, checks of notation and theoretical and numerical consistency, figure presentation, and language editing. The authors reviewed and revised the AI-assisted material and take full responsibility for the scientific content, references, derivations, and numerical results.
 
\section*{Data availability}
The data supporting the findings of this study are available from the corresponding author upon reasonable request.

\appendix 

\section{Sharp-interface (SI) models for evaporation}
\label{Sec:App-SI}

In this appendix section, we formulate the general sharp-interface (SI)  models for the evaporation of a one-component (volatile solvent) liquid film on a solid substrate into the air, as illustrated schematically in Fig.~\ref{Fig:Schematic}. 

\subsection{Two-sided variational formulation}
\label{Sec:App-SI-General}

To formulate the independent two-sided sharp-interface (SI) comparison model, we adopt the same three-constituent description: pure liquid solvent, solvent vapor, and inert carrier air.  
A time-dependent sharp interface $\Gamma(t)=\{(x,y,z)\,:\, z=h(x,y,t)\}$  
separates the pure-liquid domain $\Omega_{\mathrm l}(t)$ from the gas-mixture domain $\Omega_{\mathrm g}(t)$. Let $\hat{\boldsymbol n}$ denote the unit normal on $\Gamma(t)$ pointing from liquid to gas, given by 
\begin{equation}\label{Eq:App-SI-nhat}
\hat{\boldsymbol n}=\frac{(-\nabla_\parallel h,\,1)}{\sqrt{1+|\nabla_\parallel h|^2}},\qquad 
\nabla_\parallel\equiv(\partial_x,\partial_y),
\end{equation}
and we define the twice-mean curvature by $\kappa=\nabla\!\cdot\!\hat{\boldsymbol n}$, so that for small slopes $\kappa\simeq-\nabla_\parallel^2 h$. 
We denote the constituent fields by $(\rho_{\mathrm{l}},\boldsymbol{v}_{\mathrm{l}})$ for the liquid solvent, 
$(\rho_{\mathrm{v}},\boldsymbol{v}_{\mathrm{v}})$ for the solvent vapor, and 
$(\rho_{\mathrm{a}},\boldsymbol{v}_{\mathrm{a}})$ for the inert air constituent. As in the DI model, we impose the following bulk-phase assumptions:
\begin{itemize}
\item \textbf{Liquid phase (pure solvent, no inert air):} The liquid is incompressible with constant density $\rho_{\mathrm l}=\rho_{\mathrm{l0}}$.

\item \textbf{Gas phase (solvent vapor + inert air):} The binary gas mixture is incompressible with constant total density $\rho_{\mathrm g}=\rho_{\mathrm{g0}}=\rho_{\mathrm{v}}+\rho_{\mathrm{a}}$. 
The composition is described solely by the solvent-vapor mass fraction (or equivalently, volume fraction, due to assumed identical gas molecular masses of air and solvent vapor): $c={\rho_{\mathrm{v}}}/{\rho_{\mathrm{g0}}}$. The mass (or volume) fraction of inert air is then given by $1-c={\rho_{\mathrm{a}}}/{\rho_{\mathrm{g0}}}$. 

\item \textbf{Liquid--gas interface:} Solvent can change phase at the interface $\Gamma(t)$, whereas inert air is impermeable through the interface (no air crosses $\Gamma$).
\end{itemize}

To mirror the DI derivation based on Onsager's variational principle~\cite{Doi2011}, we treat the vapor mass fraction $c(\boldsymbol r,t)$ (defined in the moving gas domain $\Omega_{\mathrm g}(t)$) and the interface $\Gamma(t)$ as \emph{state variables}. At fixed $(c,\Gamma)$, Onsager's variational principle selects the instantaneous \emph{rates} by minimizing the SI Rayleighian ${\mathcal R}_{\mathrm{SI}}$
subject to the (linear-in-rate) kinematic constraints listed below. 
The \emph{rate variables} are chosen as:
(i) bulk velocities $\boldsymbol v_{\mathrm l}$ and $\boldsymbol v_{\mathrm g}$ in $\Omega_{\mathrm l}(t)$ and $\Omega_{\mathrm g}(t)$,
(ii) the diffusive flux of vapor mass fraction $\boldsymbol j_{\mathrm c}$ in the gas,
(iii) the interfacial mass flux $J_{\mathrm{ev}}$ (positive for evaporation),
and (iv) the interface velocity $\boldsymbol v_{\mathrm{int}}$ defined on $\Gamma(t)$.

\emph{Mass conservation and kinematic constraints}. The Rayleighian minimization is performed subject to the following conservation/kinematic constraints, all linear in the rates.
\begin{enumerate}[label=\arabic*)]
\item \emph{Bulk phases: Incompressibility and solvent vapor balance}. In the bulk liquid and gas phases, the conservation of the three components gives 
\begin{equation*}
\nabla \cdot \boldsymbol{v}_{\mathrm{l}}=0, \quad 
\partial_t \rho_{\mathrm{v}} + \nabla \cdot \left(\rho_{\mathrm{v}} \boldsymbol{v}_{\mathrm{v}} \right)=0, \quad 
\partial_t \rho_{\mathrm{a}}+ \nabla \cdot \left(\rho_{\mathrm{a}} \boldsymbol{v}_{\mathrm{a}} \right)=0,
\end{equation*} 
which can be cast into the incompressibility conditions:
\begin{subequations}\label{Eq:App-SI-rhoit}
\begin{equation}\label{Eq:App-SI-rhoit1}
\nabla \cdot \boldsymbol{v}_{\mathrm{l}}=0, \quad 
\nabla \cdot \boldsymbol{v}_{\mathrm{g}}=0, 
\end{equation}
in the liquid $\Omega_{\mathrm{l}}(t)$ and the gas $\Omega_{\mathrm{g}}(t)$, respectively, and the advection-diffusion equation:
\begin{equation}\label{Eq:App-SI-rhoit2}
\partial_t c + \boldsymbol{v}_{\mathrm{g}}\cdot \nabla c+\nabla\cdot\boldsymbol j_{\mathrm c}=0,
\end{equation}
\end{subequations}
for solvent vapor in the gas $\Omega_{\mathrm{g}}(t)$. 
Here, we have defined the mass-averaged barycentric velocity $\boldsymbol{v}_{\mathrm{g}}$ of the gas mixture via $\rho_{\mathrm{g0}} \boldsymbol{v}_{\mathrm{g}}\equiv \rho_{\mathrm{v}} \boldsymbol{v}_{\mathrm{v}} +\rho_{\mathrm{a}} \boldsymbol{v}_{\mathrm{a}}$ and the diffusion flux of mass fraction $\boldsymbol{j}_{\mathrm{c}}$ via $\boldsymbol j_{\mathrm c} \equiv c(\boldsymbol v_{\mathrm v}-\boldsymbol v_{\mathrm g})$. 

\item \emph{Liquid-gas interface at $\Gamma(t) $ or $z=h(x,y,t)$: Kinematic evolution}. The scalar height field $h(x,y,t)$ evolves according to the geometric identity $v_{\mathrm{int}, z} = \partial_t h + \boldsymbol{v}_{\mathrm{int}, \parallel} \cdot \nabla_\parallel h$, where $\boldsymbol{v}_{\mathrm{int}}=(\boldsymbol{v}_{\mathrm{int},\parallel},v_{\mathrm{int}, z})$ is the velocity of the interface and $\nabla_\parallel \equiv (\partial_x,\partial_y)$ is the substrate-plane gradient with $\parallel$ representing parallel to the substrate plane (\emph{i.e.}, the x–y plane), not ``tangential to the interface''. The interface velocity $\boldsymbol{v}_{\mathrm{int}}$ can also be decomposed as $\boldsymbol{v}_{\mathrm{int}}=V_{\mathrm{int}}\boldsymbol{\hat{n}}+\boldsymbol v_{\mathrm{int},\tau}$ with $V_{\mathrm{int}}$ and $\boldsymbol v_{\mathrm{int},\tau}$ being the interface speed normal and tangential to the interface $\Gamma(t)$, respectively. Then, we have 
\begin{equation}\label{Eq:App-SI-vnToht}
\partial_t h=V_{\mathrm{int}}\sqrt{1+|\nabla_\parallel h|^2}.
\end{equation}
Note that only the \emph{normal} component of  $\boldsymbol{v}_{\mathrm{int}}$ changes the interface shape; tangential components correspond to a reparameterization of the surface and matter primarily for interfacial transport problems (\emph{\emph{e.g.}}, surfactant advection).  In the long-wave (lubrication) approximation for thin films, one assumes a small aspect ratio $h_0/L \ll 1$ (characteristic film thickness $h_0$ much smaller than a typical lateral scale $L$), which implies small interfacial slopes $|\nabla_\parallel  h|=O(h_0/L)\ll 1$. Then, $\sqrt{1+|\nabla_\parallel h|^2}\approx 1$ and $\hat{\boldsymbol{n}}$ is approximately parallel to the z-axis. At leading order, Eq.~\eqref{Eq:SI-BC3} gives $\partial_t h \simeq v_{\mathrm l,z} -\boldsymbol v_{\mathrm l,\parallel}\cdot\nabla_\parallel h -\frac{J_{\mathrm{ev}}}{\rho_{\mathrm{l0}}}$. 
Furthermore, if we use Eq.~\eqref{Eq:SI-JevDefTot} to be derived later, Eq.~\eqref{Eq:App-SI-vnToht} gives the evolution equation of the interface:
\begin{equation}\label{Eq:SI-BC3}
\frac{\partial h}{\partial t} = \left( \boldsymbol{v}_{\mathrm{l}} \cdot \boldsymbol{\hat{n}} - \frac{J_{\mathrm{ev}}}{\rho_{\mathrm{l0}}} \right) \sqrt{1 + |\nabla_\parallel h|^2}.
\end{equation} 

\item \emph{Liquid-gas interface at $\Gamma(t)$: Stefan flow and Stefan relation}. The interfacial dynamics are governed mostly by conservation laws across the moving discontinuity (Rankine-Hugoniot conditions~\cite{Rankine1870}). From the mass conservation of solvent (liquid to vapor transition) and the impermeability of inert air (no air crosses the interface), we have~\cite{Oron1997,Craster2009}:
\begin{subequations}\label{Eq:SI-JevDef}
\begin{equation}\label{Eq:SI-JevDefs}
J_{\mathrm{ev}}=\rho_{\mathrm{l0}} \left(\boldsymbol{v}_{\mathrm{l}}-\boldsymbol{v}_{\mathrm{int}}\right)\cdot \boldsymbol{\hat{n}}=\rho_{\mathrm{v}} \left(\boldsymbol{v}_{\mathrm{v}}-\boldsymbol{v}_{\mathrm{int}}\right)\cdot \boldsymbol{\hat{n}}, 
\end{equation}
\begin{equation}\label{Eq:SI-JevDefa} 
\rho_{\mathrm{a}} \left(\boldsymbol{v}_{\mathrm{a}}-\boldsymbol{v}_{\mathrm{int}}\right)\cdot \boldsymbol{\hat{n}}=0,
\end{equation}
\end{subequations} 
where $J_{\mathrm{ev}}$ denote the evaporative mass flux of solvent across the interface (mass per unit interfacial area per unit time), taken positive for evaporation (liquid $\to$ gas). 

Firstly, summing Eqs.~\eqref{Eq:SI-JevDefs} and~\eqref{Eq:SI-JevDefa}, and using the definition of $\boldsymbol{v}_{\mathrm{g}}$, we obtain the conservation equation of the total mass at the sharp, phase-changing interface:
\begin{equation}\label{Eq:SI-JevDefTot}
J_{\mathrm{ev}} = \rho_{\mathrm{l0}} (\boldsymbol{v}_{\mathrm{l}} - \boldsymbol{v}_{\mathrm{int}}) \cdot \boldsymbol{\hat{n}} = \rho_{\mathrm{g0}} (\boldsymbol{v}_{\mathrm{g}} - \boldsymbol{v}_{\mathrm{int}}) \cdot \boldsymbol{\hat{n}},
\end{equation}
which is referred to as the Rankine-Hugoniot jump condition across the moving interface~\cite{Leveque1992}. 
Eliminating $\boldsymbol{v}_{\mathrm{int}}$ yields the jump condition for the normal components of the bulk velocities:
\begin{subequations}
\begin{equation}\label{Eq:SI-Jumpv}
(\boldsymbol{v}_{\mathrm{g}} - \boldsymbol{v}_{\mathrm{l}}) \cdot \boldsymbol{\hat{n}} = J_{\mathrm{ev}} \left( \frac{1}{\rho_{\mathrm{g0}}} - \frac{1}{\rho_{\mathrm{l0}}} \right).
\end{equation}
This demonstrates that evaporation acts as an effective ``volume source'' because the same interfacial mass flux corresponds to different volumetric fluxes in the two phases. The resulting discontinuity in the normal velocity is the sharp-interface manifestation of \emph{Stefan flow} or \emph{Stefan convection}: the gas phase must acquire an outward normal velocity to accommodate the vapor produced at the interface, which in turn appears as an advective contribution in the gas-phase species transport. In the common thin-film setting with a large density contrast $\rho_{\mathrm{l}0}\gg\rho_{\mathrm{g}0}$, Eq.~\eqref{Eq:SI-Jumpv} implies $(\boldsymbol{v}_{g}-\boldsymbol{v}_{l})\cdot\hat{\boldsymbol{n}}\approx J_{\mathrm{ev}}/\rho_{\mathrm{g}0}$, so the gas normal velocity can be much larger than the liquid normal velocity. 

Secondly, noting that the absolute air velocity can be written as $\boldsymbol{v}_{\mathrm{a}}=\boldsymbol{v}_{\mathrm{g}}+\boldsymbol{J}_{\mathrm{a}}/\rho_{\mathrm{a}}$ with $\boldsymbol{J}_{\mathrm{a}}\equiv \rho_{\mathrm{a}}\big(\boldsymbol{v}_{\mathrm{a}}-\boldsymbol{v}_{\mathrm{g}}\big)=-\rho_{\mathrm{g0}}\boldsymbol{j}_{\mathrm{c}}$ being the diffusive flux of inert air constituents. Substituting it into the impermeability condition of inert air Eq.~\eqref{Eq:SI-JevDefa}, and using $\rho_{\mathrm{a}}=\rho_{\mathrm{g0}}(1-c)$ and Eq.~\eqref{Eq:SI-JevDefTot} 
yields the sharp-interface Stefan relation in the form
\begin{equation}\label{Eq:App-SI-StefanRelation}
J_{\mathrm{ev}} 
=\frac{\rho_{\mathrm{g0}}\boldsymbol j_{\mathrm c}\cdot\hat{\boldsymbol n}}{1-c_{\mathrm{int}}},
\end{equation}
\end{subequations}
with $c_{\mathrm{int}}$ being the mass fraction of solvent vapor at the interface $\Gamma(t)$. 
\end{enumerate}
 
\emph{Free energy functional and its rate of change}. 
A sharp-interface free energy consistent with the DI free energy in Eq.~\eqref{Eq:DI-F} includes gas free energy and capillary surface energy:
\begin{equation}\label{Eq:App-SI-FreeEnergy}
{\mathcal F}_{\mathrm{SI}}[c,\Gamma]
=
\int_{\Omega_{\mathrm g}(t)} f_{\mathrm g}(c)\,dV+\int_{\Gamma(t)}\gamma\,dA, 
\end{equation}
where $f_{\mathrm g}(c)={k_B T}{\nu_{\mathrm g}^{-1}}[c\ln\left({c}/{c_{\mathrm{sat}}}\right)-(c-c_{\mathrm{sat}})]$ is the free energy density relative to the vapor saturation state, $\gamma$ is the (possibly space-dependent) surface tension (assumed to be constant in this work), and $c_{\mathrm{sat}}$ is the saturation vapor mass fraction at the system temperature and pressure. 
Using the Reynolds transport theorem, the standard first-variation identity for the surface area, $(1/dA)[d(dA)/dt]=\kappa V_{\mathrm{int}}+\nabla_\tau \cdot {\boldsymbol v_{\mathrm{int},\tau}}$,  Eq.~\eqref{Eq:App-SI-rhoit2}, and integrating by parts, we obtain the following local expression, omitting contributions from the fixed external boundary:
\begin{align}\label{Eq:App-SI-dotFraw}
\dot{\mathcal F}_{\mathrm{SI}}[\boldsymbol v_{\mathrm g},\boldsymbol j_{\mathrm c},\boldsymbol v_{\mathrm{int}}]
&=\int_{\Omega_{\mathrm g}(t)}\mu_c\,\partial_t c\,dV
+\int_{\Gamma(t)} f_{\mathrm g}(c_{\mathrm{int}})\,\boldsymbol{v}_{\mathrm{int}}\cdot (-\boldsymbol{\hat{n}})\,dA
+\int_{\Gamma(t)} \gamma 
\left(\kappa V_{\mathrm{int}}+\nabla_\tau \cdot {\boldsymbol v_{\mathrm{int},\tau}}\right) \,dA, \nonumber \\
&=\int_{\Omega_{\mathrm g}(t)} \nabla\mu_c\cdot\boldsymbol j_{\mathrm c}\,dV
+\int_{\Gamma(t)} \left[\mu_c\,\boldsymbol j_{\mathrm c}\cdot\hat{\boldsymbol n} +f_{\mathrm g}(c_{\mathrm{int}}) (\boldsymbol{v}_{\mathrm{g}}-\boldsymbol{v}_{\mathrm{int}}) \cdot \hat{\boldsymbol n} 
+ \Big(\gamma\,\kappa \hat{\boldsymbol{n}}-\nabla_\tau\gamma\Big) \cdot \boldsymbol v_{\mathrm{int}}\right] dA,
\end{align}
where $\mu_c={\partial f_{\mathrm g}}/{\partial c}
=k_B T\nu_{\mathrm g}^{-1}\ln\left({c}/c_{\mathrm{sat}}\right)$ is the chemical potential, $c_{\mathrm{int}}$ is the solvent mass fraction at the interface, and $\nabla_\tau$ is the surface gradient. Note that $\mu_c=0$ at $c=c_{\mathrm{sat}}$, \emph{i.e.}, the saturated state is the reference equilibrium with bulk liquid.

\emph{Dissipation functional}. We prescribe the SI dissipation functional as the sum of bulk viscous dissipation in each phase, vapor-diffusion dissipation in the gas, and interfacial kinetic dissipation with phase change:
\begin{equation}\label{Eq:App-SI-Dissipation}
\Phi_{\mathrm{SI}}[\boldsymbol v_{\mathrm l},\boldsymbol v_{\mathrm g},\boldsymbol j_{\mathrm c}, J_{\mathrm{ev}}]=
\sum_{\alpha\in\{\mathrm l,\mathrm g\}}
\int_{\Omega_\alpha(t)}
\frac{\eta_\alpha}{4}\Big(\nabla\boldsymbol v_\alpha+\nabla\boldsymbol v_\alpha^T\Big)^2\,dV
+\int_{\Omega_{\mathrm g}(t)}\frac{k_B T}{2D_{\mathrm{v}}\nu_{\mathrm g}c}\,\boldsymbol{j}_{\mathrm c}^2\,dV
+\int_{\Gamma(t)}\frac{1}{2M_{\mathrm{ev}}\rho_{\mathrm l0}}\,J_{\mathrm{ev}}^2\,dA.
\end{equation}
Here $\eta_\alpha$ are dynamic viscosities, $D_{\mathrm{v}}$ is the binary diffusion coefficient of vapor in the gas mixture, and $M_{\mathrm{ev}}$ is an interfacial kinetic mobility (the inverse of a kinetic resistance).  

\emph{Rayleighian minimization and governing equation system}. 
Imposing the incompressibility constraints in Eq.~\eqref{Eq:App-SI-rhoit}, we form the SI Rayleighian
\begin{equation}\label{Eq:App-SI-RayleighianDef}
{\mathcal R}_{\mathrm{SI}}[\boldsymbol v_{\mathrm l},\boldsymbol v_{\mathrm g},\boldsymbol j_{\mathrm c},\boldsymbol v_{\mathrm{int}}, J_{\mathrm{ev}}]=\dot{\mathcal F}_{\mathrm{SI}}[\boldsymbol v_{\mathrm g},\boldsymbol j_{\mathrm c},\boldsymbol v_{\mathrm{int}}]+\Phi_{\mathrm{SI}}[\boldsymbol v_{\mathrm l},\boldsymbol v_{\mathrm g},\boldsymbol j_{\mathrm c}, J_{\mathrm{ev}}]-\sum_{\alpha\in\{\mathrm l,\mathrm g\}}\int \left(P_\alpha \nabla\cdot\boldsymbol{v}_\alpha \right)dV,
\end{equation} 
where the multipliers $P_\alpha$ are the mechanical gauge pressures in the two bulk phases. In particular, $P_{\mathrm g}=P|_{\Omega_{\mathrm g}}$, since gas incompressibility has already been used in rewriting Eq.~\eqref{Eq:App-SI-dotFraw}.
Minimizing $\mathcal{R}_{\mathrm{SI}}$ with respect to the rate variables, subject to the bulk and interfacial constraints specified above, yields the following self-consistent two-sided sharp-interface model for evaporation into an incompressible binary gas mixture. In performing the minimization, the instantaneous interface geometry and composition are held fixed, while the admissible variations of the rate variables satisfy
\[
\delta\boldsymbol v_{\mathrm l}\cdot\hat{\boldsymbol n} =\delta V_{\mathrm{int}}+\frac{\delta J_{\mathrm{ev}}}{\rho_{\mathrm{l0}}},\qquad \delta\boldsymbol v_{\mathrm g}\cdot\hat{\boldsymbol n}=\delta V_{\mathrm{int}}+\frac{\delta J_{\mathrm{ev}}}{\rho_{\mathrm{g0}}},\qquad \delta\boldsymbol j_{\mathrm c}\cdot\hat{\boldsymbol n}=\frac{1-c_{\mathrm{int}}}{\rho_{\mathrm{g0}}}\delta J_{\mathrm{ev}}. 
\]
Tangential-velocity continuity, Eq.~\eqref{Eq:SharpLimit-TangVel}, is also imposed on the admissible rates, so that $\delta\boldsymbol v_{\mathrm l,\tau} =\delta\boldsymbol v_{\mathrm g,\tau} =\delta\boldsymbol v_{\mathrm{int},\tau}$.
\begin{itemize}
\item \textbf{Bulk equations}: Minimizing $\mathcal{R}_{\mathrm{SI}}$ with respect to ${\boldsymbol{v}}_{\mathrm{l}}$ and ${\boldsymbol{v}}_{\mathrm{g}}$ in the two bulk phases, and to $\boldsymbol{j}_{\mathrm{c}}$ in the gas phase gives the Stokes equations and the advection-diffusion equation of mass fraction $c$, as shown in Eq.~\eqref{Eq:DI-BulkDyns}.  
\item \textbf{Boundary conditions at the interface $\Gamma(t)$ or $z=h(x,y,t)$:}
(i) With tangential-velocity continuity imposed, minimizing $\mathcal R_{\mathrm{SI}}$ with respect to $\boldsymbol v_{\mathrm{int}}$ gives the traction jump in Eq.~\eqref{Eq:SharpLimit-TractionJump}. Moreover, we assume the continuity of tangential fluid velocities, as shown in Eq.~\eqref{Eq:SharpLimit-TangVel}.  
(ii) Minimizing $\mathcal{R}_{\mathrm{SI}}$ with respect to $J_{\mathrm{ev}}$ gives the kinetic constitutive law for evaporation rate: 
\begin{equation}\label{Eq:App-SI-JevMuLaw}
J_{\mathrm{ev}}=-M_{\mathrm{ev}}\rho_{\mathrm{l0}}\left[\frac{\hat{\boldsymbol n}\cdot \boldsymbol\sigma_{\mathrm l} \cdot\hat{\boldsymbol n}}{\rho_{\mathrm{l0}}}-\frac{\hat{\boldsymbol n}\cdot\boldsymbol\sigma_{\mathrm g}\cdot\hat{\boldsymbol n}}{\rho_{\mathrm{g0}}}+\frac{f_{\mathrm g}(c_{\mathrm{int}}) +(1-c_{\mathrm{int}})\mu_{\mathrm c}}{\rho_{\mathrm{g0}}}\right].
\end{equation}
Here, $\mu_{\mathrm c}$ is evaluated at $c_{\mathrm{int}}$. Since $\Pi_{\mathrm c}=c\mu_{\mathrm c}-f_{\mathrm g}$, the chemical numerator is $\mu_{\mathrm c}-\Pi_{\mathrm c}$. Neglecting normal viscous stresses and using the traction balance reduces this expression to the Onsager-type (linear) kinetic law shown in Eq.~\eqref{Eq:SI-jev-Onsager}. At leading dilute-vapor order and with a negligible gas gauge-pressure correction, linearization about the local curvature-shifted equilibrium gives the Hertz--Knudsen form shown in Eq.~\eqref{Eq:SharpLimit-HKwithCurvature}. Neglecting curvature shift relative to ambient drying then gives the classical Hertz--Knudsen relation in Eq.~\eqref{Eq:SharpLimit-HK}. 

For the prescribed affine benchmark kinetic law $J_{\mathrm{ev}}=k_{\mathrm{ev}} [c_{\mathrm{sat}}^{\mathrm{eq,lin}}(\kappa)-c_{\mathrm{int}}]$ with finite $k_{\mathrm{ev}}$, substitution into Eqs.~\eqref{Eq:SI-Jumpv} and~\eqref{Eq:App-SI-StefanRelation} gives the Stefan jump and species conditions:  
\begin{subequations}\label{Eq:SI-BC123}
\begin{equation}\label{Eq:SI-BC1}
(\boldsymbol v_{\mathrm g}-\boldsymbol v_{\mathrm l})\cdot\hat{\boldsymbol n}\big|_{z=h}=\frac{\alpha_\rho J_{\mathrm{ev}}}{\rho_{\mathrm{l0}}}=\frac{\alpha_\rho k_{\mathrm{ev}}}{\rho_{\mathrm{l0}}}\left[c_{\mathrm{sat}}^{\mathrm{eq,lin}}(\kappa)-c_{\mathrm{int}}\right].
\end{equation}
\begin{equation}\label{Eq:SI-BC2}
-D_{\mathrm v}\nabla c\cdot\hat{\boldsymbol n}\big|_{z=h}=\frac{J_{\mathrm{ev}}}{\rho_{\mathrm{g0}}}(1-c_{\mathrm{int}})= \frac{k_{\mathrm{ev}}}{\rho_{\mathrm{g0}}}\left[c_{\mathrm{sat}}^{\mathrm{eq,lin}} (\kappa)-c_{\mathrm{int}}\right](1-c_{\mathrm{int}}).
\end{equation}
\end{subequations}
Particularly, in the diffusion-control evaporation regime with $k_{\mathrm{ev}} \to \infty$, the two boundary conditions in Eqs.~\eqref{Eq:SI-BC1} and ~\eqref{Eq:SI-BC2} reduces to the simpler boundary conditions:
\begin{equation}
c_{\mathrm{int}}=c_{\mathrm{sat}}^{\mathrm{eq,lin}}(\kappa), \qquad
(\boldsymbol{v}_{\mathrm{g}} - \boldsymbol{v}_{\mathrm{l}}) \cdot \boldsymbol{\hat{n}}|_{z=h} = \alpha_\rho(1+\alpha_\rho)^{-1} \frac{-D_{\mathrm{v}} \nabla c \cdot \boldsymbol{\hat{n}}|_{z=h}}{1-c_{\mathrm{int}}}.
\end{equation}
Substituting the chosen kinetic law into Eq.~\eqref{Eq:SI-BC3} gives the evolution equation for $h(x,y,t)$.
\end{itemize}
Finally, the above system of equations and boundary conditions at the liquid-gas interface is closed by boundary conditions at the solid substrate and at the open atmosphere as follows.  
\begin{itemize} 
\item \textbf{Boundary conditions at the substrate ($z=0$):} The no-slip and impermeability conditions imply $\boldsymbol{v}_{\mathrm{l}}=0$. Note that in this general SI model, although $\boldsymbol{v}_{\mathrm{l}}$ is solenoidal, \emph{i.e.}, $\nabla \cdot \boldsymbol{v}_{\mathrm{l}}=0$, yet $\boldsymbol{v}_{\mathrm{l}}$ is not necessarily zero (\emph{\emph{e.g.}}, due to capillary flows).
     
\item \textbf{Boundary conditions at the open boundary ($z=H$):} For the gas velocity, we impose zero tangential velocity and zero normal traction, consistently with Eq.~\eqref{Eq:DI-BC-Open}: $\boldsymbol v_{\mathrm g,\parallel}=0,\qquad -P_{\mathrm g} +2\eta_{\mathrm g}\partial_z v_{\mathrm g,z}=0$ at $z=H$, where $P_{\mathrm g}$ is the mechanical gauge pressure. 
For the species, we impose a fixed vapor fraction determined by the ambient relative humidity $\mathcal H$:
\begin{equation}\label{Eq:SI-BCH}
c(H)=c_\infty = c_{\mathrm{sat}}\mathcal{H},\qquad 0\leqslant \mathcal H\leqslant 1.
\end{equation}
\end{itemize}

\subsection{One-sided hydrodynamic reduction}
\label{Sec:OneSidedModel}


Many long-wave (lubrication) models of evaporating films and droplets do not solve a gas-phase Stokes problem.
Instead, the gas enters the liquid problem through (i) the vapor-transport problem that determines the evaporative mass flux $J_{\mathrm{ev}}$, and (ii) an approximately uniform ambient pressure. From the viewpoint of the present two-sided sharp-interface formulation, this corresponds to a controlled
\emph{hydrodynamic} reduction in the limit of a small gas-to-liquid viscosity ratio
$\eta_{\mathrm g}/\eta_{\mathrm l}\ll 1$ and the viscosity contrast parameter $\alpha_\eta\equiv \eta_{\mathrm l}/\eta_{\mathrm g} -1 \gg 1$, provided that gas-phase viscous stresses and pressure
variations remain negligible compared with the liquid stresses and capillarity~~\cite{Oron1997,Craster2009,Burelbach1988,SultanBoudaoudBenAmar2005}.

\emph{Two notions of ``one-sidedness''.}
It is helpful to distinguish two independent simplifications that are often conflated in the evaporation literature: 
(i) \emph{hydrodynamic one-sidedness}, in which the gas \emph{momentum} problem is not solved, and the interface is treated as a free surface from the liquid side;
and (ii) \emph{transport one-sidedness}, in which the effect of evaporation-driven gas advection (Stefan flow) on vapor transport is neglected. 
The present subsection concerns (i) hydrodynamic one-sidedness, \emph{i.e.}, the reduction of the \emph{two-sided Stokes coupling} to an effective free-surface boundary condition on the liquid.
The role of density contrast and Stefan flow enters through the \emph{mass-flux} conditions (Sec.~\ref{Sec:App-SI-General}) and is discussed separately. 

\emph{Asymptotic reduction of the interfacial traction conditions.} In the two-sided model, the interfacial traction balance is given in Eq.~\eqref{Eq:SharpLimit-TractionJump}: 
$(\boldsymbol\sigma_{\mathrm g}-\boldsymbol\sigma_{\mathrm l})\cdot\hat{\boldsymbol n}
=\gamma\kappa \hat{\boldsymbol n}-\nabla_\tau \gamma$. Projecting it onto any unit tangent $\hat{\boldsymbol \tau}$ gives the tangential traction condition
\begin{equation}\label{Eq:OneSidedModel-TangTraction}
\hat{\boldsymbol \tau}\cdot\boldsymbol\sigma_{\mathrm l}\cdot\hat{\boldsymbol n}
=\hat{\boldsymbol \tau}\cdot\boldsymbol\sigma_{\mathrm g}\cdot\hat{\boldsymbol n}
+\hat{\boldsymbol \tau}\cdot\nabla_\tau \gamma,
\end{equation}
where the viscous stresses scale as 
$\hat{\boldsymbol \tau}\cdot\boldsymbol\sigma_{\mathrm g}\cdot\hat{\boldsymbol n}\sim \eta_{\mathrm g}V_{\mathrm g}/H_{\mathrm g}$ and $\hat{\boldsymbol \tau}\cdot\boldsymbol\sigma_{\mathrm l}\cdot\hat{\boldsymbol n}\sim \eta_{\mathrm l}V_{\mathrm l}/H_{\mathrm l}$, respectively. Here, $V_\alpha$ and $H_\alpha$ are characteristic velocity and length scales at the $\alpha=\{\mathrm{g}, \mathrm{l}\}$-side near the interface. 
If $\eta_{\mathrm g}/\eta_{\mathrm l}\ll 1$ and the imposed gas shear stress scale remains small compared to the liquid shear stress scale, \emph{i.e.}, $\eta_{\mathrm g}V_{\mathrm g}/H_{\mathrm g}\ll\eta_{\mathrm l}V_{\mathrm l}/H_{\mathrm l}$, then $\hat{\boldsymbol \tau}\cdot\boldsymbol\sigma_{\mathrm g}\cdot\hat{\boldsymbol n}$
is negligible and the tangential stress balance in Eq.~\eqref{Eq:OneSidedModel-TangTraction} reduces to 
\begin{subequations}
\begin{equation}\label{Eq:OneSidedModel-ShearFree}
\hat{\boldsymbol \tau}\cdot\boldsymbol\sigma_{\mathrm l}\cdot\hat{\boldsymbol n}=\hat{\boldsymbol \tau}\cdot\nabla_\tau \gamma.
\end{equation}
where the right-hand-side term, $\nabla_\tau \gamma$, is referred to as the Marangoni stress. For a clean interface with constant surface tension ($\nabla_\tau\gamma=\boldsymbol 0$), Eq.~\eqref{Eq:OneSidedModel-ShearFree} yields the familiar free-surface (shear-free) condition for the liquid: $\hat{\boldsymbol \tau}\cdot\boldsymbol\sigma_{\mathrm l}\cdot\hat{\boldsymbol n}=0$.  

Similarly, the normal projection of Eq.~\eqref{Eq:SharpLimit-TractionJump} yields
\begin{equation*}\label{Eq:OneSidedModel-NormalTraction}
\hat{\boldsymbol n}\cdot\boldsymbol\sigma_{\mathrm l}\cdot\hat{\boldsymbol n}
=\hat{\boldsymbol n}\cdot\boldsymbol\sigma_{\mathrm g}\cdot\hat{\boldsymbol n}-\gamma\kappa,
\end{equation*} 
so that, for negligible gas viscous normal stress and negligible variations about the ambient gauge pressure $P_\infty$ (zero for the reference atmosphere), $\hat{\boldsymbol n}\cdot\boldsymbol\sigma_{\mathrm g}\cdot\hat{\boldsymbol n}\approx -P_{\infty}$,
and one obtains the standard one-sided normal stress condition
\begin{equation}\label{Eq:OneSidedModel-NormalFreeSurface}
\hat{\boldsymbol n}\cdot\boldsymbol\sigma_{\mathrm l}\cdot\hat{\boldsymbol n}= -P_{\infty}-\gamma\kappa.
\end{equation}
\end{subequations}
Equations \eqref{Eq:OneSidedModel-ShearFree} and \eqref{Eq:OneSidedModel-NormalFreeSurface} are precisely the boundary conditions
used in one-sided lubrication theories for volatile films and droplets
~\cite{Oron1997,Craster2009,Burelbach1988,SultanBoudaoudBenAmar2005}.
Importantly, this reduction concerns only \emph{momentum transfer} across the interface; it does not eliminate the interfacial
mass-flux conditions (Stefan flow and the Stefan relation) that remain essential for the evaporation problem.

\emph{Implication for evaporating films and droplets.} 
For evaporation into air, $\eta_{\mathrm g}/\eta_{\mathrm l}\ll 1$ or $\alpha_\eta \gg 1$ is typically satisfied (\emph{\emph{e.g.}}, air--water),
so the gas-phase \emph{hydrodynamic} influence on the liquid can often be represented, to leading order,
by the one-sided free-surface conditions \eqref{Eq:OneSidedModel-ShearFree}--\eqref{Eq:OneSidedModel-NormalFreeSurface}.
However, even under this hydrodynamic reduction, the evaporation problem remains intrinsically two-phase in the \emph{mass transfer} sense:
the interfacial flux $J_{\mathrm{ev}}$ fixes the normal volume flux in the gas through the Stefan-flow jump condition
\eqref{Eq:SI-Jumpv} and couples to vapor transport through the Stefan relation \eqref{Eq:App-SI-StefanRelation}.
Thus, the viscosity-ratio reduction justifies omitting the gas Stokes problem in many settings, but it does \emph{not} remove the
density-ratio-driven kinematic coupling associated with phase change, which is addressed in Appendix~\ref{Sec:EvaporationRegimes1D}. 

\section{Uniform evaporation: Quasi-steady sharp-interface solutions}
\label{Sec:EvaporationRegimes1D}

In this appendix section, we consider the analytical solutions available for the uniform (slow) evaporation of a one-component solvent film in one-dimensional (1D) and a one-component solvent droplet in quasi-1D.   

\subsection{Planar liquid films}
\label{Sec:1D} 

We now specialize the general SI model presented in the Appendix~\ref{Sec:App-SI} to the uniform (slow) evaporation of a liquid film on a planar solid substrate, which can be modeled as a 1D evaporation in a domain $0\le z\le H$. The interface separates the liquid phase and the gas phase at $z=h(t)$.  In this 1D system, the closed equation system presented in the Appendix~\ref{Sec:App-SI} reduces to a much simpler form as follows. 

\emph{(1) Closed 1D equation system.} Firstly, using the incompressibility conditions in Eq.~\eqref{Eq:App-SI-rhoit} and the impermeability of the substrate, $v_{\mathrm{l}}(z=0)=0$, we obtain $v_{\mathrm{l}}=0$ in the liquid phase $0\le z< h(t)$, and the gas velocity $v_{\mathrm{g}}$ is spatially constant in the gap $H_{\mathrm{g}}(t) \equiv H-h(t)$.  Secondly, for typical solvents in ambient air with a small evaporation P{\'e}clet number, ${\mathrm{Pe}}_{\mathrm{ev}} \ll 1$, we can apply the quasi-steady approximation and solve the steady advection-diffusion equation for $c(z)$:
\begin{equation}\label{Eq:SI-1D-ODE}
v_{\mathrm{g}} \frac{d c}{d z} = D_{\mathrm{v}} \frac{d^2 c}{d z^2}, \quad z \in [h, H].
\end{equation}
Thirdly, Eq.~\eqref{Eq:SI-1D-ODE} is closed by the following boundary conditions, directly inherited from the general SI model. 
\begin{itemize}
\item \textbf{Outer boundary ($z=H$):} prescribed ambient humidity, derived from Eq.~\eqref{Eq:SI-BCH}:
\begin{equation} \label{Eq:1D-BCout}
c(H) =c_\infty = c_{\mathrm{sat}}\mathcal{H}.
\end{equation} 

\item \textbf{Interface ($z=h$)}: 

\begin{subequations}\label{Eq:SI-1D-BC123}
(i) normal-velocity jump combined with Hertz--Knudsen relation, derived from Eq.~\eqref{Eq:SI-BC1}:
\begin{equation}\label{Eq:SI-1D-BC2}
{v}_{\mathrm{g}} =\alpha_\rho  J_{\mathrm{ev}} \rho_{\mathrm{l0}}^{-1}=  \alpha_\rho k_{\mathrm{ev}} \rho_{\mathrm{l0}}^{-1} (c_{\mathrm{sat}} -c_{\mathrm{int}}), \qquad 
c_{\mathrm{int}}=c(h);
\end{equation}
(ii) Stefan relation + Hertz--Knudsen relation (Robin condition), derived from Eq.~\eqref{Eq:SI-BC2}:
\begin{equation}\label{Eq:SI-1D-BC1}
-D_{\mathrm{v}} \frac{d c}{d z}\bigg|_{z=h}= J_{\mathrm{ev}} \rho_{\mathrm{g0}}^{-1} (1-c_{\mathrm{int}})=k_{\mathrm{ev}} \rho_{\mathrm{g0}}^{-1}\left(c_{\mathrm{sat}}-c_{\mathrm{int}}\right)(1-c_{\mathrm{int}});
\end{equation} 
(iii) kinematics (with $v_{\mathrm l}\equiv 0$), derived from Eq.~\eqref{Eq:SI-BC3}:
\begin{equation}\label{Eq:SI-1D-BC3}
\frac{dh}{dt} =- J_{\mathrm{ev}} \rho_{\mathrm{l0}}^{-1}=- k_{\mathrm{ev}} \rho_{\mathrm{l0}}^{-1}(c_{\mathrm{sat}} -c_{\mathrm{int}}).
\end{equation}
\end{subequations} 
\end{itemize} 
Equations \eqref{Eq:SI-1D-ODE}--\eqref{Eq:SI-1D-BC3} form a closed 1D description of uniform film
evaporation.

\emph{(2) General quasi-steady solution for $c(z)$ and the transcendental equation for $v_{\mathrm{g}}$.} 
Integrating the bulk equation~\eqref{Eq:SI-1D-ODE}, using Eq.~\eqref{Eq:1D-BCout} and $c_{\mathrm{int}}=c(h)$, we obtain:
\begin{subequations}\label{Eq:SI-1D-Solcv}
\begin{equation}\label{Eq:SI-1D-Sol}
c(z) =c_{\mathrm{sat}}\mathcal{H} + \left(c_{\mathrm{int}} - c_{\mathrm{sat}}\mathcal{H}\right)\frac{1-e^{-v_{\mathrm{g}}(H-z)/D_{\mathrm{v}}}}{1-e^{-v_{\mathrm{g}}H_{\mathrm{g}}/D_{\mathrm{v}}}}.
\end{equation} 
Substituting it into Eq.~\eqref{Eq:SI-1D-BC1} and using ~\eqref{Eq:SI-1D-BC2}, we obtain $c_{\mathrm{int}}$ as a function of $v_{\mathrm{g}}$ and a closed transcendental equation for the unknown $v_{\mathrm{g}}$:
\begin{equation}\label{Eq:SI-1D-cint}
c_{\mathrm{int}} = \frac{e^{v_{\mathrm{g}}H_{\mathrm{g}}/D_{\mathrm{v}}} - 1 + \alpha_\rho(1+\alpha_\rho)^{-1} c_{\mathrm{sat}}\mathcal{H}}{e^{v_{\mathrm{g}}H_{\mathrm{g}}/D_{\mathrm{v}}} - (1 + \alpha_\rho)^{-1}},
\end{equation}
\begin{equation}\label{Eq:SI-1D-vgEqn}
\frac{\rho_{\mathrm{l0}} v_{\mathrm{g}}}{\alpha_\rho k_{\mathrm{ev}}} = c_{\mathrm{sat}} - \frac{e^{v_{\mathrm{g}}H_{\mathrm{g}}/D_{\mathrm{v}}} - 1 + \alpha_\rho(1+\alpha_\rho)^{-1} c_{\mathrm{sat}}\mathcal{H}}{e^{v_{\mathrm{g}}H_{\mathrm{g}}/D_{\mathrm{v}}} - (1 + \alpha_\rho)^{-1}}.
\end{equation}
\end{subequations}
Once $v_{\mathrm{g}}$ is solved from Eq.~\eqref{Eq:SI-1D-vgEqn}, all physical quantities can be derived, for example, the evaporation rate $J_{\mathrm{ev}}$ can be calculated from $J_{\mathrm{ev}}=\rho_{\mathrm{l0}} v_{\mathrm{g}}/\alpha_\rho$, $c_{\mathrm{int}}$ can be found from Eq.~\eqref{Eq:SI-1D-cint}, the profile of the concentration $c(z)$ can be determined from Eq.~\eqref{Eq:SI-1D-Sol}, and the interface position $h(t)$ can be obtained by solving Eq.~\eqref{Eq:SI-1D-BC3}. However, a closed-form solution of $v_{\mathrm{g}}$ can be found only in special cases, and for general cases, one typically solves the implicit transcendental equation~\eqref{Eq:SI-1D-vgEqn} numerically. 

The effective (geometry-dependent) P{\'e}clet number and the Damk{\"o}hler number are defined, respectively, by
\begin{equation}\label{Eq:SI-1D-PeDa}
\mathrm{Pe} \equiv v_{\mathrm g}H_{\mathrm g}/D_{\mathrm v},
\qquad
\mathrm{Da} \equiv k_{\mathrm{ev}}H_{\mathrm g}/(\rho_{\mathrm{g0}}D_{\mathrm v}).
\end{equation}
As discussed in Sec.~\ref{Sec:SharpLimit-RegimeMap}, in the absence of imposed gas flow, $\mathrm{Pe}$ is determined by the evaporation-induced Stefan flow rather than being an independent control parameter. Differentiating Eq.~\eqref{Eq:SI-1D-Sol} at the interface gives
\begin{equation}\label{Eq:AppB-PlanarGradient}
-D_{\mathrm v}\left.\frac{dc}{dz}\right|_{z=h}
=\frac{v_{\mathrm g}(c_{\mathrm{int}}-c_\infty)}
 {e^{\mathrm{Pe}}-1}.
\end{equation}
Using the Stefan condition~\eqref{Eq:SI-1D-BC1} and
$v_{\mathrm g}=\alpha_\rho J_{\mathrm{ev}}/\rho_{\mathrm{l0}}$,
with $\alpha_\rho=\rho_{\mathrm{l0}}/\rho_{\mathrm{g0}}-1>0$, yields
\begin{equation}\label{Eq:AppB-PlanarStefan}
e^{\mathrm{Pe}}-1
=\frac{\alpha_\rho}{1+\alpha_\rho}
 \frac{c_{\mathrm{int}}-c_\infty}{1-c_{\mathrm{int}}}.
\end{equation}
Taking the logarithm and substituting the kinetic law in
Eq.~\eqref{Eq:SI-1D-BC2} therefore gives
\begin{equation}\label{Eq:AppB-PlanarTransport}
\begin{aligned}
\frac{J_{\mathrm{ev}}H_{\mathrm g}}{\rho_{\mathrm{g0}}D_{\mathrm v}}
&=\mathrm{Da}(c_{\mathrm{sat}}-c_{\mathrm{int}})\\
&=\frac{1+\alpha_\rho}{\alpha_\rho}
 \ln\!\left[1+\frac{\alpha_\rho}{1+\alpha_\rho}
 \frac{c_{\mathrm{int}}-c_\infty}{1-c_{\mathrm{int}}}\right].
\end{aligned}
\end{equation}
This is the planar-film form of Eq.~\eqref{Eq:Benchmark-Transport},
with $c_{\mathrm{sat}}^{\mathrm{eq,lin}}=c_{\mathrm{sat}}$ and
$H_{\mathrm g}=H-h$. It retains the finite-density Stefan correction.
In particular, the inert carrier has zero flux relative to the moving
interface; its laboratory-frame flux at $z=h$ is
$\rho_{\mathrm{g0}}[(1-c_{\mathrm{int}})v_{\mathrm g}
+D_{\mathrm v}(dc/dz)_{z=h}]
=\rho_{\mathrm{g0}}(1-c_{\mathrm{int}})\dot h$, which does not vanish
when the interface recedes.

For dilute vapor, $0\le c_\infty<c_{\mathrm{int}}<c_{\mathrm{sat}}\ll1$,
the logarithmic term in Eq.~\eqref{Eq:AppB-PlanarTransport} expands as
\begin{equation}\label{Eq:AppB-PlanarDiluteExpansion}
\frac{1+\alpha_\rho}{\alpha_\rho}
\ln\!\left[1+\frac{\alpha_\rho}{1+\alpha_\rho}
 \frac{c_{\mathrm{int}}-c_\infty}{1-c_{\mathrm{int}}}\right]
=(c_{\mathrm{int}}-c_\infty)[1+O(c_{\mathrm{sat}})].
\end{equation}
Consequently, the concentration differences sustained by interfacial
kinetics and gas-phase diffusion add to the total undersaturation:
\begin{equation}\label{Eq:AppB-PlanarResistances}
\begin{aligned}
c_{\mathrm{sat}}-c_\infty
&\simeq\frac{J_{\mathrm{ev}}}{k_{\mathrm{ev}}}
 +\frac{J_{\mathrm{ev}}H_{\mathrm g}}{\rho_{\mathrm{g0}}D_{\mathrm v}},\\
J_{\mathrm{ev}}
&\simeq\frac{c_{\mathrm{sat}}-c_\infty}
 {k_{\mathrm{ev}}^{-1}+H_{\mathrm g}/(\rho_{\mathrm{g0}}D_{\mathrm v})}.
\end{aligned}
\end{equation}
Here $k_{\mathrm{ev}}^{-1}$ is the interfacial kinetic resistance and
$H_{\mathrm g}/(\rho_{\mathrm{g0}}D_{\mathrm v})$ is the gas diffusion
resistance per unit interfacial area; their ratio, gas to interface,
is $\mathrm{Da}$. Combining the two concentration differences gives
\begin{equation}\label{Eq:AppB-PlanarPartition}
\frac{c_{\mathrm{int}}-c_\infty}{c_{\mathrm{sat}}-c_\infty}
\simeq\frac{\mathrm{Da}}{1+\mathrm{Da}},
\qquad
\frac{c_{\mathrm{sat}}-c_{\mathrm{int}}}{c_{\mathrm{sat}}-c_\infty}
\simeq\frac{1}{1+\mathrm{Da}}.
\end{equation}
Thus $\mathrm{Pe}\simeq[\alpha_\rho/(1+\alpha_\rho)]
[\mathrm{Da}/(1+\mathrm{Da})](c_{\mathrm{sat}}-c_\infty)\ll1$.
Expanding Eq.~\eqref{Eq:SI-1D-Sol} in this small parameter gives
\begin{equation}\label{Eq:AppB-PlanarProfile}
\frac{c(z)-c_\infty}{c_{\mathrm{int}}-c_\infty}
=\frac{H-z}{H-h}+O(\mathrm{Pe}).
\end{equation}
Equations~\eqref{Eq:AppB-PlanarResistances}--\eqref{Eq:AppB-PlanarProfile}
are the planar forms of
Eqs.~\eqref{Eq:Benchmark-Resistance}--\eqref{Eq:Benchmark-ProfileShapes}.
A small Stefan P\'eclet number alone does not justify replacing $1-c_{\mathrm{int}}$ by unity; the resistance law here also assumes dilute-vapor conditions, i.e., $c_\infty,c_{\mathrm{int}},c_{\mathrm{sat}}\ll1$.

Firstly, in the standard limit of $\rho_{\mathrm{l0}} \gg \rho_{\mathrm{g0}}$ ($\alpha_\rho \gg 1$), a closed-form solution of the transcendental equation~\eqref{Eq:SI-1D-vgEqn} can be found by rewriting it into an alternative form: 
\begin{equation}\label{Eq:LambertW}
\mathrm{Pe} \, \mathrm{Da}^{-1}\approx (1-c_{\mathrm{sat}}\mathcal{H}) e^{-\mathrm{Pe}} - (1-c_{\mathrm{sat}}).
\end{equation}
The closed-form solution of Eq.~\eqref{Eq:LambertW} is then given by  
\begin{equation}\label{Eq:LambertW-Exact}
\mathrm{Pe} = {\mathcal W}\left( \mathrm{Da}(1-c_{\mathrm{sat}}\mathcal{H}) e^{\mathrm{Da}(1-c_{\mathrm{sat}})} \right) - \mathrm{Da}(1-c_{\mathrm{sat}}),
\end{equation}
with ${\mathcal W}$ being the Lambert W-function. 

Secondly, asymptotic solutions of Eqs.~\eqref{Eq:SI-1D-vgEqn} can be obtained in two limiting regimes (for any $\alpha_\rho$) identified according to the magnitude of $\mathrm{Da}$, 
which dictates the competition between interfacial kinetics and bulk diffusion as follows. 
\begin{itemize}
\item \emph{Diffusion-Limited Regime} ($\mathrm{Da}\gg1$). When interfacial phase change is much faster than vapor diffusion, the interface approaches local thermodynamic equilibrium, $c_{\mathrm{int}}\approx c_{\mathrm{sat}}$. Substituting this into Eq.~\eqref{Eq:SI-1D-cint}, we obtain the Stefan-flow log-law: $\mathrm{Pe}=\mathrm{Pe}_\infty+O(\mathrm{Da}^{-1})$, where $\mathrm{Pe}_\infty\equiv \ln\left[1+\frac{\alpha_\rho}{1+\alpha_\rho} \mathcal B_{\mathrm M}\right]$. The corresponding gas velocity, evaporation rate, and concentration profile are 
\begin{subequations}
\begin{equation}\label{Eq:SI-1D-vg}
v_{\mathrm{g}}=\frac{D_{\mathrm{v}}}{H-h} \ln \left[1+\alpha_\rho(1+\alpha_\rho)^{-1} {\mathcal B}_{\mathrm{M}}\right][1+O(\mathrm{Da}^{-1})],
\end{equation}
\begin{equation}\label{Eq:SI-1D-jev} 
J_{\mathrm{ev}}=\alpha_\rho^{-1}v_{\mathrm{g}}\rho_{\mathrm{l0}} =\frac{D_{\mathrm{v}}\rho_{\mathrm{l0}}}{\alpha_\rho (H-h)} \ln \left[1+\alpha_\rho(1+\alpha_\rho)^{-1} {\mathcal B}_{\mathrm{M}}\right][1+O(\mathrm{Da}^{-1})],
\end{equation}
\begin{equation}\label{Eq:SI-1D-cz} 
c(z)= c_{\mathrm{sat}}-c_{\mathrm{sat}}(1-\mathcal{H}) \frac{\exp \left[{v_{\mathrm{g}}(z-h)}/D_{\mathrm{v}}\right]-1}
{\exp \left[ {v_{\mathrm{g}} (H-h)}/{D_{\mathrm{v}}}\right]-1}+O(\mathrm{Da}^{-1}),
\end{equation}
\end{subequations}
which is the standard ``Stefan-flow exponential profile''. Here, ${\mathcal B}_{\mathrm{M}}$ is the \emph{Spalding mass transfer number}~\cite{Spalding1960}:
\begin{equation}
{\mathcal B}_{\mathrm{M}} = \frac{c_{\mathrm{sat}} -c_\infty}{1 - c_{\mathrm{sat}}}= \frac{c_{\mathrm{sat}} (1- \mathcal{H})}{1 - c_{\mathrm{sat}}},
\end{equation}
which represents the thermodynamic driving force for mass transfer that naturally encodes the nonlinearity associated with Stefan flow. Substituting Eq.~\eqref{Eq:SI-1D-jev} into the height evolution equation~\eqref{Eq:SI-1D-BC3}, we recover the 1D version of the $D^2$-evaporation-law (due to $J_{\mathrm {ev}}\sim (H-h)^{-1}$):
\begin{equation}\label{Eq:AppB-PlanarDiffusionRecession}
[H-h(t)]^2\approx (H-h_0)^2+ 2\alpha_\rho^{-1}D_\mathrm{v} \ln \left[1+\alpha_\rho(1+\alpha_\rho)^{-1} {\mathcal B}_{\mathrm{M}}\right]t.
\end{equation}
In the dilute-vapor limit, the flux scales as $J_{\mathrm{ev}}\sim D_{\mathrm v}\rho_{\mathrm{g0}}c_{\mathrm{sat}}(1-\mathcal H)/H_{\mathrm g}$. Consequently, $\tau_{\mathrm{ev}}\sim \rho_{\mathrm{l0}}h_0/J_{\mathrm{ev}}$ and $\mathrm{Pe}_{\mathrm{ev}} \sim\rho_{\mathrm{g0}}c_{\mathrm{sat}}(1-\mathcal H)H_{\mathrm g}/(\rho_{\mathrm{l0}}h_0)$. Quasi-steady vapor transport requires this ratio, including the geometric factor $H_{\mathrm g}/h_0$, to be small.

\item \emph{Phase-Transition-Limited or Kinetic-Limited Regime} ($\mathrm{Da} \ll 1$ and $\mathrm{Pe} \sim O(\mathrm{Da})$). When diffusion occurs much faster than the interface equilibration ($\mathrm{Da} \ll 1$), the concentration gradients in the gas phase vanish, \emph{i.e.}, $c(z) \approx c_{\mathrm{sat}}\mathcal{H}$, and $\mathrm{Pe}$ is small, assuming $\mathrm{Pe} \sim O(\mathrm{Da})$. 
In this limit, we expand Eq.~\eqref{Eq:SI-1D-cint} in series of $\mathrm{Pe}$ as: $c_{\mathrm{int}} =c_{\mathrm{sat}}\mathcal{H} +(1+\alpha_\rho^{-1}) (1-c_{\mathrm{sat}}\mathcal{H})\mathrm{Pe}+O({\mathrm{Pe}}^2)$. Then, from Eq.~\eqref{Eq:SI-1D-BC2}, we get ${\mathrm{Pe}}= {\mathrm{Pe}}_\epsilon \equiv \alpha_\rho(1+\alpha_\rho)^{-1} c_{\mathrm{sat}}(1-\mathcal{H}) {\mathrm{Da}}+O({\mathrm{Da}}^2)$ or equivalently the gas velocity, the evaporation rate, and the concentration profile as
\begin{subequations}
\begin{equation}
v_{\mathrm{g}}= \alpha_\rho k_{\mathrm{ev}} \rho_{\mathrm{l0}}^{-1} c_{\mathrm{sat}}(1-\mathcal{H})[1+O(\mathrm{Da})], 
\end{equation}  
\begin{equation} 
J_{\mathrm{ev}}=\alpha_\rho^{-1}v_{\mathrm{g}}\rho_{\mathrm{l0}} = k_{\mathrm{ev}} c_{\mathrm{sat}}(1-\mathcal{H})[1+O(\mathrm{Da})],
\end{equation} 
\begin{equation}\label{Eq:1D-Sharp-Solution2-rhos}
c(z) = c_{\mathrm{sat}} \mathcal{H} + {\mathrm{Da}} c_{\mathrm{sat}}(1-\mathcal{H}) (1-c_{\mathrm{sat}}\mathcal{H}) \frac{H-z}{H-h}+O({\mathrm{Da}}^2).
\end{equation} 
\end{subequations}
Substituting this into Eq.~\eqref{Eq:SI-1D-BC3}, we find the interface recedes linearly with time:
\begin{equation}\label{Eq:AppB-PlanarKineticRecession}
h(t) \approx h_0-k_{\mathrm{ev}} \rho_{\mathrm{l0}}^{-1} c_{\mathrm{sat}} (1-\mathcal{H}) t.
\end{equation} 
The evaporation flux scales as $J_{\mathrm{ev}}\sim k_{\mathrm{ev}}c_{\mathrm{sat}}(1-\mathcal H)$. The corresponding drying time and evaporation P\'eclet number are $\tau_{\mathrm{ev}}\sim{\rho_{\mathrm{l0}}h_0}/ [{k_{\mathrm{ev}}c_{\mathrm{sat}}(1-\mathcal H)}]$, and $\mathrm{Pe}_{\mathrm{ev}}\sim \mathrm{Da} \, {\rho_{\mathrm{g0}}c_{\mathrm{sat}}(1-\mathcal H)H_{\mathrm g}}/({\rho_{\mathrm{l0}}h_0})$.  
\end{itemize}
The dilute-vapor law~\eqref{Eq:AppB-PlanarResistances} also gives a
film-thickness evolution equation without assuming either limit of
$\mathrm{Da}$. Since $\dot H_{\mathrm g}=-\dot h
=J_{\mathrm{ev}}/\rho_{\mathrm{l0}}$, separation of variables gives
\[
\left(H_{\mathrm g}+\frac{\rho_{\mathrm{g0}}D_{\mathrm v}}
 {k_{\mathrm{ev}}}\right)dH_{\mathrm g}
\simeq\frac{\rho_{\mathrm{g0}}D_{\mathrm v}(c_{\mathrm{sat}}-c_\infty)}
 {\rho_{\mathrm{l0}}}\,dt.
\]
Integrating from $H-h_0$ to $H-h$ yields
\begin{equation}\label{Eq:AppB-PlanarRecession}
\begin{aligned}
\frac{(H-h)^2-(H-h_0)^2}{2}
+\frac{\rho_{\mathrm{g0}}D_{\mathrm v}}{k_{\mathrm{ev}}}(h_0-h)
\simeq\frac{\rho_{\mathrm{g0}}D_{\mathrm v}c_{\mathrm{sat}}
 (1-\mathcal H)}{\rho_{\mathrm{l0}}}\,t.
\end{aligned}
\end{equation}
For $\mathrm{Da}\gg1$, the quadratic term dominates and gives the
dilute-vapor limit of Eq.~\eqref{Eq:AppB-PlanarDiffusionRecession}.
For $\mathrm{Da}\ll1$, the linear term dominates and gives
Eq.~\eqref{Eq:AppB-PlanarKineticRecession}. The squared quantity in
the diffusion-limited case is the gas gap $H-h$, not the liquid-film
thickness $h$. The dilute-vapor and quasi-steady assumptions must hold
throughout the interval considered.

At finite vapor fractions, an interpolation that matches the leading
kinetic and diffusion limits at a fixed interface position is
\begin{equation}\label{Eq:Approx-Interpolation}
\mathrm{Pe} \approx \ln \left[ 1 + \frac{\alpha_\rho(1+\alpha_\rho)^{-1}{\mathcal B}_{\mathrm{M}}}{1 +  \mathrm{Da}^{-1} (1-c_{\mathrm{sat}})^{-1}} \right],
\end{equation}
which represents the kinetic reduction of the effective mass-transfer driving. The finite-parameter SI reference curves use Eq.~\eqref{Eq:SI-1D-vgEqn}, rather than this interpolation.
Furthermore, if $\alpha_\rho(1+\alpha_\rho)^{-1}{\mathcal B}_{\mathrm{M}}\ll 1$ (which is valid for many solvents at room temperature), the interpolation~\eqref{Eq:Approx-Interpolation} is simplified and gives
\begin{equation}
v_{\mathrm{g}}\approx \frac{\alpha_\rho D_{\mathrm{v}}{\mathcal B}_{\mathrm{M}}}{(1+\alpha_\rho)(H_{\mathrm{g}} +\ell_*)}, \qquad 
\ell_* \equiv \frac{\rho_{\mathrm{g0}}  D_{\mathrm{v}}}{k_{\mathrm{ev}} (1-c_{\mathrm{sat}})}
\end{equation}
where $\ell_*$ is the kinetic characteristic length. 
Substituting this into the evolution equation~\eqref{Eq:SI-1D-BC3}, we obtain the closed-form quadratic evolution law:
\begin{equation}\label{Eq:Closed-Form-H}
(H-h+\ell_*)^2-(H-h_0+\ell_*)^2 \simeq \frac{2D_{\mathrm v}\mathcal B_{\mathrm M}} {1+\alpha_\rho}\,t.
\end{equation} 
In the dilute-vapor limit, $\mathcal B_{\mathrm M}\simeq c_{\mathrm{sat}}-c_\infty$ and $\ell_*\simeq\rho_{\mathrm{g0}}D_{\mathrm v}/k_{\mathrm{ev}}$, so Eq.~\eqref{Eq:Closed-Form-H} reduces to Eq.~\eqref{Eq:AppB-PlanarRecession}. This relation captures the crossover between the two limits: (i) when $H_{\mathrm g} =H-h\ll\ell_*$, the interface recedes approximately linearly, $h_0-h(t)\propto t$, recovering the kinetics-limited regime; (ii) when $H_{\mathrm g}\gg\ell_*$, the square of the gas gap grows approximately linearly, $[H-h(t)]^2-[H-h_0]^2\propto t$, recovering the diffusion-limited regime.


\subsection{Cylindrical droplets with Kelvin correction}
\label{Sec:1D-Diff-quasi1D}

We now specialize the general two-sided sharp-interface (SI) model in Appendix~\ref{Sec:App-SI} to the uniform (quasi-1D) evaporation of a suspended 2D cylindrical droplet of radius $R(t)$. The gas occupies a (large but finite) circular
domain $R(t)\le r\le R_{\mathrm{e}}$, where $R_{\mathrm{e}}$ is an outer length scale at which the vapor fraction is prescribed by the ambient relative humidity. (A finite outer scale is essential in 2D: a strictly steady diffusion problem in an unbounded 2D domain does not admit a bounded solution with nonzero flux; physically,  $R_{\mathrm{e}}$ may be a container size or an effective diffusion length on the time scales of interest.)

In addition to the kinetic--diffusive crossover discussed in Sec.~\ref{Sec:1D}, we consider the \emph{Kelvin/Gibbs--Thomson curvature correction} to the local interfacial equilibrium. For an isothermal ideal vapor in the dilute limit, the curvature-shifted saturation mass fraction is given by Eq.~\eqref{Eq:SI-csateq-Kelvin}, which for a cylindrical droplet with curvature $\kappa=1/R$ becomes
\begin{equation}\label{Eq:quasi1D2D-csatKelvin-exp}
c_{\mathrm{sat}}^{\mathrm{eq}}(R)=c_{\mathrm{sat}}\exp\left(\frac{\ell_{\mathrm K}}{R}\right).
\end{equation}
For consistency with the numerical benchmarks, however, we adopt the prescribed linear curvature correction
\begin{equation}\label{Eq:quasi1D2D-csatKelvin}
c_{\mathrm{sat}}^{\mathrm{eq,lin}}(R) =c_{\mathrm{sat}}\left(1+\frac{\ell_{\mathrm K}}{R}\right),
\end{equation}
as specified in Eq.~\eqref{Eq:Benchmark-Transport}. Here, $\ell_{\mathrm K}$ is a prescribed coefficient independent of the mechanical surface tension in the benchmark calculations. The affine law agrees with the exponential Kelvin relation to first order for $\ell_{\mathrm K}/R\ll1$. In the present reference calculations, including the enhanced-curvature cases, it is used as the prescribed kinetic closure with a fixed $k_{\mathrm{ev}}$.

As in Sec.~\ref{Sec:1D}, we assume slow evaporation (${\mathrm{Pe}}_{\mathrm{ev}},\, {\mathrm{Ev}}\ll 1$) so that the gas-phase vapor field is quasi-steady at each instant, and we focus on the quasi-1D radially symmetric regime in which all fields depend only on $r$ and $t$. The unknowns are the gas velocity $v_{\mathrm g}(r)$ (barycentric), the vapor mass fraction $c(r)$ (including its interfacial value $c_{\mathrm{int}}=c(R)$), and the droplet radius $R(t)$.

\emph{(1) Closed quasi-1D equation system.}
Firstly, incompressibility in each phase implies $\nabla\cdot\boldsymbol{v}_\alpha=0$ ($\alpha=\{\mathrm l,\mathrm g\}$).
For radially symmetric flow in 2D (cylindrical symmetry), this reduces to
\begin{equation}\label{Eq:quasi1D2D-incomp}
\frac{1}{r}\frac{d}{dr}\big(r v_\alpha\big)=0
\quad\Longrightarrow\quad
v_\alpha(r)=\frac{C_\alpha}{r},
\end{equation}
with $C_\alpha$ being integration constants to be determined. 
Regularity at the droplet center requires $v_{\mathrm l}(0)$ to be finite, which forces $C_{\mathrm l}=0$ and hence
\begin{equation}\label{Eq:quasi1D2D-vl0}
v_{\mathrm l}(r)\equiv 0 \quad (0\le r\le R).
\end{equation}
In the gas, Eq.~\eqref{Eq:quasi1D2D-incomp} gives
\begin{equation}\label{Eq:quasi1D2D-vg}
v_{\mathrm g}(r)=\frac{C_{\mathrm g}}{r}
=\frac{R\,v_{\mathrm{g,int}}}{r},
\qquad
v_{\mathrm{g,int}}\equiv v_{\mathrm g}(R^+),
\end{equation}
so the gas velocity decays as $1/r$ and is entirely determined by its interfacial value.

Secondly, under the quasi-steady approximation, the steady advection--diffusion equation for the vapor fraction in the gas becomes
\begin{equation}\label{Eq:quasi1D2D-ODE}
v_{\mathrm g}(r)\,\frac{dc}{dr}
=
D_{\mathrm{v}}\left[\frac{1}{r}\frac{d}{dr}\left(r\frac{dc}{dr}\right)\right],
\qquad r\in[R,R_{\mathrm{e}}].
\end{equation}

Thirdly, Eq.~\eqref{Eq:quasi1D2D-ODE} is closed by the following boundary conditions, inherited from the general SI model,
but with the Kelvin-shifted saturation $c_{\mathrm {sat}}^{\mathrm {eq,lin}}(R)$ in the kinetic driving:
\begin{itemize}
\item \textbf{Outer boundary ($r=R_{\mathrm{e}}$):} prescribed ambient humidity,
\begin{equation}\label{Eq:quasi1D2D-BCout}
c(R_{\mathrm{e}})=c_\infty=c_{\mathrm{sat}}\mathcal{H}.
\end{equation}

\item \textbf{Interface ($r=R$):} 
\begin{subequations}
(i) normal-velocity jump combined with Hertz--Knudsen, derived from Eq.~\eqref{Eq:SI-BC1}: 
\begin{equation}\label{Eq:quasi1D2D-BC2}
v_{\mathrm{g,int}}=\alpha_\rho  J_{\mathrm{ev}} \rho_{\mathrm{l0}}^{-1}=\alpha_\rho k_{\mathrm{ev}} \rho_{\mathrm{l0}}^{-1}\big(c_{\mathrm {sat}}^{\mathrm {eq,lin}}(R)-c_{\mathrm{int}}\big),
\qquad c_{\mathrm{int}}=c(R);
\end{equation}
(ii) Stefan relation + Hertz--Knudsen relation (Robin condition), derived from Eq.~\eqref{Eq:SI-BC2}: 
\begin{equation}\label{Eq:quasi1D2D-BC1}
-D_{\mathrm{v}}\frac{dc}{dr}\bigg|_{r=R}
= J_{\mathrm{ev}} \rho_{\mathrm{g0}}^{-1} (1-c_{\mathrm{int}})=
k_{\mathrm{ev}} \rho_{\mathrm{g0}}^{-1}\big(c_{\mathrm {sat}}^{\mathrm {eq,lin}}(R)-c_{\mathrm{int}}\big)\big(1-c_{\mathrm{int}}\big);
\end{equation}
(iii) kinematics (with $v_{\mathrm l}\equiv 0$), derived from Eq.~\eqref{Eq:SI-BC3}:
\begin{equation}\label{Eq:quasi1D2D-BC3}
\frac{dR}{dt}=
-{J_{\mathrm{ev}}}\rho_{\mathrm{l0}}^{-1}
=- k_{\mathrm{ev}} \rho_{\mathrm{l0}}^{-1}\big(c_{\mathrm {sat}}^{\mathrm {eq,lin}}(R)-c_{\mathrm{int}}\big).
\end{equation}
\end{subequations}
\end{itemize}
Equations \eqref{Eq:quasi1D2D-vg}--\eqref{Eq:quasi1D2D-BC3} form a closed quasi-1D description of uniform droplet
evaporation in 2D, now including Kelvin curvature corrections through $c_{\mathrm {sat}}^{\mathrm {eq,lin}}(R)$ given in Eq.~\eqref{Eq:quasi1D2D-csatKelvin}.

\emph{(2) General quasi-steady solution for $c(r)$ and the transcendental equation for $v_{\mathrm{g,int}}$.} 
Substituting Eq.~\eqref{Eq:quasi1D2D-vg} into Eq.~\eqref{Eq:quasi1D2D-ODE}, multiplying by $r$, introducing $u(r)\equiv r\,dc/dr$, integrating twice, and using $c_{\mathrm{int}}=c(R)$, we obtain
\begin{subequations}
\begin{equation}\label{Eq:quasi1D2D-csol}
c(r)=c_{\mathrm{sat}}\mathcal{H}
+\left(c_{\mathrm{int}}-c_{\mathrm{sat}}\mathcal{H}\right)\frac{R_{\mathrm{e}}^{\beta}-r^{\beta}}{R_{\mathrm{e}}^{\beta}-R^{\beta}}, 
\end{equation}
with $\beta \equiv {v_{\mathrm{g,int}}}R/{D_{\mathrm{v}}}$.  
This is the 2D analogue of the ``Stefan-flow exponential profile'': for $\beta\ne 0$ in cylindrical geometry it appears as a \emph{Stefan-flow power-law profile} $c(r)=A+B(r/R)^\beta$ rather than an exponential in $r$, where the boundary conditions determine $A$ and $B$. For evaporation, $B<0$.

Substituting Eq.~\eqref{Eq:quasi1D2D-csol} into Eq.~\eqref{Eq:quasi1D2D-BC1} and using Eq.~\eqref{Eq:quasi1D2D-BC2}, we obtain $c_{\mathrm{int}}$ as a function of $v_{\mathrm{g,int}}$ via $\beta={v_{\mathrm{g,int}}}R/{D_{\mathrm{v}}}$ and a closed transcendental equations for the unknown $v_{\mathrm{g,int}}$:
\begin{equation}\label{Eq:quasi1D2D-cint_m}
c_{\mathrm{int}} =
\frac{(R_{\mathrm{e}}/R)^{{v_{\mathrm{g,int}}}R/{D_{\mathrm{v}}}}-1+ \alpha_\rho(1+\alpha_\rho)^{-1} \,c_{\mathrm{sat}}\mathcal{H}}{(R_{\mathrm{e}}/R)^{{v_{\mathrm{g,int}}}R/{D_{\mathrm{v}}}}-(1+\alpha_\rho)^{-1}},
\end{equation}
\begin{equation}\label{Eq:quasi1D2D-BC1b}
\frac{\rho_{\mathrm{l0}}v_{\mathrm{g,int}}}{\alpha_\rho k_{\mathrm{ev}}}
= c_{\mathrm {sat}}^{\mathrm {eq,lin}}(R)-\frac{(R_{\mathrm{e}}/R)^{{v_{\mathrm{g,int}}}R/{D_{\mathrm{v}}}}-1+ \alpha_\rho(1+\alpha_\rho)^{-1} \,c_{\mathrm{sat}}\mathcal{H}}{(R_{\mathrm{e}}/R)^{{v_{\mathrm{g,int}}}R/{D_{\mathrm{v}}}}-(1+\alpha_\rho)^{-1}}.
\end{equation}
\end{subequations}
Kelvin physics enters the problem through the \emph{kinetic driving} in Eq.~\eqref{Eq:quasi1D2D-BC2}--Eq.~\eqref{Eq:quasi1D2D-BC3},
and hence through the relation between $\beta \equiv {v_{\mathrm{g,int}}}R/{D_{\mathrm{v}}}$ and $c_{\mathrm {sat}}^{\mathrm {eq,lin}}(R)-c_{\mathrm{int}}$.   

Similarly to the case of 1D film evaporation in Sec.~\ref{Sec:1D}, once $v_{\mathrm{g,int}}$ is solved from Eq.~\eqref{Eq:quasi1D2D-BC1b}, all physical quantities can be derived. However, a closed-form solution of $v_{\mathrm{g,int}}$ can be found only in special cases, and for general cases, one typically solves the implicit transcendental equation~\eqref{Eq:quasi1D2D-BC1b} numerically. 

To express this solution directly in terms of the evaporation mass flux,
we introduce the effective gas diffusion length and the corresponding
P\'eclet and Damk{\"o}hler numbers,
\begin{equation}\label{Eq:quasi1D2D-PeDa}
H_{\mathrm g}=R\ln\!\left(\frac{R_{\mathrm e}}{R}\right),
\qquad
\mathrm{Pe}=\frac{v_{\mathrm{g,int}}H_{\mathrm g}}{D_{\mathrm v}},
\qquad
\mathrm{Da}=\frac{k_{\mathrm{ev}}H_{\mathrm g}}
 {\rho_{\mathrm{g0}}D_{\mathrm v}}.
\end{equation}
Here $H_{\mathrm g}/(\rho_{\mathrm{g0}}D_{\mathrm v})$ is the
gas diffusion resistance per unit interfacial area; $H_{\mathrm g}$
is not the radial gap $R_{\mathrm e}-R$.
Differentiating Eq.~\eqref{Eq:quasi1D2D-csol} at $r=R$, and using
$(R_{\mathrm e}/R)^\beta=e^{\mathrm{Pe}}$, gives
\begin{equation}\label{Eq:AppB-CylinderGradient}
\left.\frac{dc}{dr}\right|_{r=R}
=-\frac{v_{\mathrm{g,int}}}{D_{\mathrm v}}
 \frac{c_{\mathrm{int}}-c_\infty}{e^{\mathrm{Pe}}-1}.
\end{equation}
Substitution into the Stefan condition~\eqref{Eq:quasi1D2D-BC1},
followed by use of Eq.~\eqref{Eq:quasi1D2D-BC2}, yields
\begin{equation}\label{Eq:AppB-CylinderStefan}
e^{\mathrm{Pe}}-1
=\frac{\alpha_\rho}{1+\alpha_\rho}
 \frac{c_{\mathrm{int}}-c_\infty}{1-c_{\mathrm{int}}}.
\end{equation}
Since $\mathrm{Pe}=[\alpha_\rho/(1+\alpha_\rho)]
J_{\mathrm{ev}}H_{\mathrm g}/(\rho_{\mathrm{g0}}D_{\mathrm v})$,
the equivalent implicit evaporation mass-flux relation is
\begin{equation}\label{Eq:AppB-CylinderTransport}
\begin{aligned}
\frac{J_{\mathrm{ev}}H_{\mathrm g}}
 {\rho_{\mathrm{g0}}D_{\mathrm v}}
&=\mathrm{Da}\,[c_{\mathrm{sat}}^{\mathrm{eq,lin}}(R)
                 -c_{\mathrm{int}}]\\
&=\frac{1+\alpha_\rho}{\alpha_\rho}
 \ln\!\left[1+\frac{\alpha_\rho}{1+\alpha_\rho}
 \frac{c_{\mathrm{int}}-c_\infty}{1-c_{\mathrm{int}}}\right].
\end{aligned}
\end{equation}
This is the cylindrical form of Eq.~\eqref{Eq:Benchmark-Transport};
the planar form is derived in Eq.~\eqref{Eq:AppB-PlanarTransport}.
No large density-ratio approximation has been made.

For the dilute-vapor approximation, we require
$0\le c_\infty<c_{\mathrm{int}}
<c_{\mathrm{sat}}^{\mathrm{eq,lin}}(R)\ll1$, including the
curvature-induced increase in the equilibrium concentration.
The same logarithm expansion as in
Eq.~\eqref{Eq:AppB-PlanarDiluteExpansion} then gives
\begin{equation}\label{Eq:AppB-CylinderDiluteExpansion}
\frac{J_{\mathrm{ev}}H_{\mathrm g}}
 {\rho_{\mathrm{g0}}D_{\mathrm v}}
=(c_{\mathrm{int}}-c_\infty)
 \bigl[1+O(c_{\mathrm{sat}}^{\mathrm{eq,lin}}(R))\bigr].
\end{equation}
Adding this concentration difference across the gas to
$c_{\mathrm{sat}}^{\mathrm{eq,lin}}(R)-c_{\mathrm{int}}
=J_{\mathrm{ev}}/k_{\mathrm{ev}}$ across the interface gives
\begin{equation}\label{Eq:AppB-CylinderResistances}
\begin{aligned}
c_{\mathrm{sat}}^{\mathrm{eq,lin}}(R)-c_\infty
&\simeq\frac{J_{\mathrm{ev}}}{k_{\mathrm{ev}}}
 +\frac{J_{\mathrm{ev}}H_{\mathrm g}}
 {\rho_{\mathrm{g0}}D_{\mathrm v}},\\
J_{\mathrm{ev}}
&\simeq\frac{c_{\mathrm{sat}}^{\mathrm{eq,lin}}(R)-c_\infty}
 {k_{\mathrm{ev}}^{-1}+H_{\mathrm g}/(\rho_{\mathrm{g0}}D_{\mathrm v})}.
\end{aligned}
\end{equation}
The ratio of gas diffusion resistance to interfacial kinetic
resistance is $\mathrm{Da}$. Solving for the interfacial concentration
therefore gives
\begin{equation}\label{Eq:AppB-CylinderPartition}
\begin{aligned}
\frac{c_{\mathrm{int}}-c_\infty}
 {c_{\mathrm{sat}}^{\mathrm{eq,lin}}(R)-c_\infty}
&\simeq\frac{\mathrm{Da}}{1+\mathrm{Da}},\\
\frac{c_{\mathrm{sat}}^{\mathrm{eq,lin}}(R)-c_{\mathrm{int}}}
 {c_{\mathrm{sat}}^{\mathrm{eq,lin}}(R)-c_\infty}
&\simeq\frac{1}{1+\mathrm{Da}}.
\end{aligned}
\end{equation}
Moreover, $\mathrm{Pe}\simeq
[\alpha_\rho/(1+\alpha_\rho)]
[\mathrm{Da}/(1+\mathrm{Da})]
[c_{\mathrm{sat}}^{\mathrm{eq,lin}}(R)-c_\infty]\ll1$.
Expanding the powers in Eq.~\eqref{Eq:quasi1D2D-csol} consequently
gives the logarithmic vapor concentration profile
\begin{equation}\label{Eq:AppB-CylinderProfile}
\frac{c(r)-c_\infty}{c_{\mathrm{int}}-c_\infty}
=\frac{\ln(R_{\mathrm e}/r)}{\ln(R_{\mathrm e}/R)}
 +O(\mathrm{Pe}).
\end{equation}
Equations~\eqref{Eq:AppB-CylinderResistances}--\eqref{Eq:AppB-CylinderProfile}
give the cylindrical forms used in
Eqs.~\eqref{Eq:Benchmark-Resistance}--\eqref{Eq:Benchmark-ProfileShapes}.
The small-$\mathrm{Pe}$ profile approximation alone does not justify setting $1-c_{\mathrm{int}}$ to unity; the resistance and concentration partition formulas here also use dilute-vapor assumption, $c_\infty,c_{\mathrm{int}}, c_{\mathrm{sat}}^{\mathrm{eq,lin}}(R)\ll1$.

The exact relation~\eqref{Eq:AppB-CylinderTransport} also determines
whether $c_{\mathrm{int}}$ exceeds the planar saturation fraction
$c_{\mathrm{sat}}$. At fixed $R$, its kinetic side decreases with
$c_{\mathrm{int}}$, whereas the derivative of its gas-transport side is
$(1+\alpha_\rho)(1-c_\infty)/
\{(1-c_{\mathrm{int}})
[1+\alpha_\rho-c_{\mathrm{int}}-\alpha_\rho c_\infty]\}>0$.
For $c_\infty<c_{\mathrm{sat}}<c_{\mathrm{sat}}^{\mathrm{eq,lin}}(R)$,
the unique intersection lies above $c_{\mathrm{sat}}$ precisely when
the kinetic side evaluated there is larger:
\begin{equation}\label{Eq:AppB-CylinderThreshold}
\begin{aligned}
c_{\mathrm{int}}>c_{\mathrm{sat}}
\quad\Longleftrightarrow\quad
\mathrm{Da}\,[c_{\mathrm{sat}}^{\mathrm{eq,lin}}(R)-c_{\mathrm{sat}}]
&>\frac{1+\alpha_\rho}{\alpha_\rho}
 \ln\!\left[1+\frac{\alpha_\rho}{1+\alpha_\rho}
 \frac{c_{\mathrm{sat}}-c_\infty}{1-c_{\mathrm{sat}}}\right].
\end{aligned}
\end{equation}
Dividing by $c_{\mathrm{sat}}-c_\infty>0$ and using
$\mathrm{Ke}_c(R)=[c_{\mathrm{sat}}^{\mathrm{eq,lin}}(R)
-c_{\mathrm{sat}}]/(c_{\mathrm{sat}}-c_\infty)$ gives
Eq.~\eqref{Eq:Benchmark-PlanarThreshold}; the threshold approaches
unity in the dilute limit. Exceeding planar saturation still permits
evaporation because $c_{\mathrm{int}}<c_{\mathrm{sat}}^{\mathrm{eq,lin}}(R)$.

Firstly, in the standard limit of $\rho_{\mathrm{l0}} \gg \rho_{\mathrm{g0}}$ ($\alpha_\rho \gg 1$), a closed-form solution of the transcendental equation~\eqref{Eq:quasi1D2D-BC1b} can be found by rewriting it into an alternative form: 
\begin{equation}\label{Eq:Quasi1D-LambertW}
\mathrm{Pe} \, \mathrm{Da}^{-1}\approx (1-c_{\mathrm{sat}}\mathcal{H}) e^{\mathrm{-Pe}}-(1-c_{\mathrm {sat}}^{\mathrm {eq,lin}}(R)),
\end{equation}
with $\mathrm{Pe}$ and $\mathrm{Da}$ defined in Eq.~\eqref{Eq:quasi1D2D-PeDa}. 
As in the 1D film problem, the closed-form solution of Eq.~\eqref{Eq:Quasi1D-LambertW} is given by  
\begin{equation}\label{Eq:quasi1D2D-LambertW}
\mathrm{Pe}={\mathcal W}\!\left(
\mathrm{Da}\,(1-c_{\mathrm{sat}}\mathcal H)\,e^{\mathrm{Da}[1-c_{\mathrm{sat}}^{\mathrm{eq,lin}}(R)]}
\right)-\mathrm{Da}(1-c_{\mathrm {sat}}^{\mathrm {eq,lin}}(R)),
\end{equation}
with ${\mathcal W}$ being the Lambert W-function. 
  
Secondly, as in Sec.~\ref{Sec:1D}, the competition between interfacial kinetics and vapor diffusion is controlled by the Damk{\"o}hler number $\mathrm{Da}$ defined in Eq.~\eqref{Eq:quasi1D2D-PeDa}. In an open system, the Kelvin number $\mathrm{Ke}$ compares the curvature-induced chemical-potential shift with ambient undersaturation. For the prescribed affine concentration law, the relative curvature contribution is measured directly by $\mathrm{Ke}_c(R)=\ell_{\mathrm K}/[R(1-\mathcal H)]$ for $0\le\mathcal H<1$.
Combining Eq.~\eqref{Eq:AppB-CylinderResistances} with the kinematic
condition~\eqref{Eq:quasi1D2D-BC3} gives the dilute-vapor radius equation
used in Eq.~\eqref{Eq:Benchmark-RadiusODE}:
\begin{equation}\label{Eq:AppB-CylinderDiluteRadiusODE}
-\rho_{\mathrm{l0}}\frac{dR}{dt}
\simeq
\frac{c_{\mathrm{sat}}(1-\mathcal H+\ell_{\mathrm K}/R)}
 {k_{\mathrm{ev}}^{-1}
  +R\ln(R_{\mathrm e}/R)/(\rho_{\mathrm{g0}}D_{\mathrm v})}.
\end{equation}
The following asymptotic solutions distinguish the two limiting
values of $\mathrm{Da}$; their drying- and curvature-dominated
sub-limits give the four laws in Table~\ref{Tab:CylindricalLaws}. 

\begin{itemize}
\item \emph{Diffusion-limited regime} ($\mathrm{Da}\gg1$). When interfacial equilibration is fast, the interface approaches local equilibrium, $c_{\mathrm{int}}\approx c_{\mathrm{sat}}^{\mathrm{eq,lin}}(R)$. Substituting this into Eq.~\eqref{Eq:quasi1D2D-cint_m}, we obtain the Stefan-flow log-law: $\mathrm{Pe}=\mathrm{Pe}_\infty+O(\mathrm{Da}^{-1})$, where $\mathrm{Pe}_\infty\equiv \ln\left[1+\frac{\alpha_\rho}{1+\alpha_\rho} \mathcal B_{\mathrm M}^{\mathrm{eq}}(R)\right]$. The corresponding interfacial gas velocity, evaporation rate, and concentration profile are
\begin{subequations}
\begin{equation}\label{Eq:quasi1D2D-vg_DL_Kelvin}
v_{\mathrm{g,int}}=
\frac{D_{\mathrm{v}}}{R\ln(R_{\mathrm{e}}/R)}\,
\ln\!\left[1+ \alpha_\rho({1+\alpha_\rho})^{-1}\,{\mathcal B}_{\mathrm{M}}^{\mathrm{eq}}(R)\right][1+O(\mathrm{Da}^{-1})], 
\end{equation}
\begin{equation}\label{Eq:quasi1D2D-Jev_DL_Kelvin}
J_{\mathrm{ev}}=\frac{\rho_{\mathrm{l0}}}{\alpha_\rho}v_{\mathrm{g,int}} =
\frac{D_{\mathrm{v}}\rho_{\mathrm{l0}}}{\alpha_\rho R\ln(R_{\mathrm{e}}/R)}\,
\ln\!\left[1+\frac{\alpha_\rho}{1+\alpha_\rho}{\mathcal B}_{\mathrm{M}}^{\mathrm{eq}}(R)\right][1+O(\mathrm{Da}^{-1})].
\end{equation} 
\begin{equation}\label{Eq:quasi1D2D-csolDaLarge}
c(r)=c_{\mathrm {sat}}^{\mathrm {eq,lin}}(R)-
\bigl[c_{\mathrm {sat}}^{\mathrm {eq,lin}}(R)-c_\infty\bigr]
\frac{r^{\beta}-R^{\beta}}{R_{\mathrm{e}}^{\beta}-R^{\beta}}+O({\mathrm{Da}}^{-1}),
\end{equation}
\end{subequations}
where $\beta \equiv {v_{\mathrm{g,int}}}R/{D_{\mathrm{v}}}$ and ${\mathcal B}_{\mathrm{M}}^{\mathrm{eq}}(R)$ is the curvature-shifted \emph{Spalding mass transfer number}~\cite{Spalding1960}:
\begin{equation}
{\mathcal B}_{\mathrm{M}}^{\mathrm{eq}}(R)\equiv \frac{c_{\mathrm {sat}}^{\mathrm {eq,lin}}(R)-c_{\mathrm{sat}}\mathcal{H}}{1-c_{\mathrm{sat}}^{\mathrm{eq,lin}}(R)}.
\end{equation}
Using the kinematic law in Eq.~\eqref{Eq:quasi1D2D-BC3}, the radius evolution is
\begin{equation}\label{Eq:quasi1D2D-R_DL_ODE_Kelvin}
\frac{dR}{dt}
\approx
-\frac{1}{\alpha_\rho}\,
\frac{D_{\mathrm{v}}}{R\ln(R_{\mathrm{e}}/R)}\,
\ln\!\left[1+ \alpha_\rho({1+\alpha_\rho})^{-1}\,{\mathcal B}_{\mathrm{M}}^{\mathrm{eq}}(R)\right].
\end{equation}  
For the functions $F_m(R)$ defined in the caption of
Table~\ref{Tab:CylindricalLaws}, direct differentiation gives
\begin{equation}\label{Eq:AppB-CylinderPrimitives}
F_m'(R)=R^{m-1}\ln\!\left(\frac{R_{\mathrm e}}{R}\right),
\qquad m=2,3.
\end{equation}
When $\mathrm{Ke}_c(R)\ll1$ throughout the radius interval considered, the curvature correction to the concentration driving is negligible, so that $c_{\mathrm{sat}}^{\mathrm{eq,lin}}(R)\simeq c_{\mathrm{sat}}$
and $\mathcal B_{\mathrm M}^{\mathrm{eq}}(R)\simeq\mathcal B_{\mathrm M}$. Multiplying Eq.~\eqref{Eq:quasi1D2D-R_DL_ODE_Kelvin} by $R\ln(R_{\mathrm e}/R)=F_2'(R)$ and integrating gives the implicit ``2D $D^2$-law with logarithmic correction'':
\begin{equation}\label{Eq:quasi1D2D-R_DL_law}
\frac{R^2}{2}\ln\!\left(\frac{R_{\mathrm{e}}}{R}\right)+\frac{R^2}{4}
\approx
\frac{R_0^2}{2}\ln\!\left(\frac{R_{\mathrm{e}}}{R_0}\right)+\frac{R_0^2}{4}
-\alpha_\rho^{-1}D_{\mathrm{v}}\ln\left[1+\alpha_\rho(1+\alpha_\rho)^{-1} {\mathcal B}_{\mathrm{M}}\right]\,t,
\end{equation}
where $R_0=R(0)$. In the dilute-vapor limit,
$\alpha_\rho^{-1}D_{\mathrm v}
\ln[1+\alpha_\rho(1+\alpha_\rho)^{-1}\mathcal B_{\mathrm M}]
\simeq\rho_{\mathrm{g0}}D_{\mathrm v}c_{\mathrm{sat}}(1-\mathcal H)
/\rho_{\mathrm{l0}}$, so this is the $F_2(R_0)-F_2(R)$ law
in Table~\ref{Tab:CylindricalLaws} and
Eq.~\eqref{Eq:Benchmark-LogRadiusSquared}.
If $\ln(R_{\mathrm e}/R)$ varies little over the interval considered, Eq.~\eqref{Eq:quasi1D2D-R_DL_law} gives an approximately linear $R^2$ law over that interval.

For the prescribed affine kinetic law, the dilute-vapor limit $c_{\mathrm{sat}}^{\mathrm{eq,lin}}(R)\ll1$ gives 
\begin{equation}\label{Eq:quasi1D2D-R_DL_scaling_Kelvin}
\frac{dR}{dt}\approx -\frac{D_{\mathrm v}c_{\mathrm{sat}}} {(1+\alpha_\rho)R\ln(R_{\mathrm e}/R)} \left(1-\mathcal H+\frac{\ell_{\mathrm K}}{R}\right).
\end{equation}
This approximation does not require curvature to be small relative to ambient undersaturation. For $\mathrm{Ke}_c(R)\gg1$, the curvature term dominates. Multiplying by $R^2\ln(R_{\mathrm e}/R)=F_3'(R)$ and integrating gives
\begin{equation}\label{Eq:AppB-CylinderDiffusionCurvature}
\frac{R_0^3}{3} \left[\ln\!\left(\frac{R_{\mathrm e}}{R_0}\right)+\frac13\right] -\frac{R^3}{3}\left[\ln\!\left(\frac{R_{\mathrm e}}{R}\right)+\frac13\right]\simeq \frac{D_{\mathrm v}c_{\mathrm{sat}}\ell_{\mathrm K}} {1+\alpha_\rho}\,t.
\end{equation}
Since $(1+\alpha_\rho)^{-1}=\rho_{\mathrm{g0}}/\rho_{\mathrm{l0}}$,
this is the $F_3$ law in Table~\ref{Tab:CylindricalLaws}.

\item \emph{Phase-transition-limited (kinetic-limited) regime} ($\mathrm{Da}\ll1$ and  $\mathrm{Pe}=O(\mathrm{Da})$). 
    For $\mathrm{Da}\ll1$, the vapor concentration remains close to its ambient value, $c(r)\approx c_\infty=c_{\mathrm{sat}}\mathcal H$, with weak concentration gradients and $\mathrm{Pe}=O(\mathrm{Da})\ll1$. Expanding Eq.~\eqref{Eq:quasi1D2D-cint_m} in powers of $\mathrm{Pe}$ gives $c_{\mathrm{int}}=c_\infty+(1+\alpha_\rho^{-1})(1-c_\infty)\mathrm{Pe}+O(\mathrm{Pe}^2)$. Then, from Eq.~\eqref{Eq:quasi1D2D-BC2}, we obtain $\mathrm{Pe}=\alpha_\rho(1+\alpha_\rho)^{-1} [c_{\mathrm{sat}}^{\mathrm{eq,lin}}(R)-c_\infty]\mathrm{Da}+O(\mathrm{Da}^2)$. The corresponding gas velocity, evaporation rate, and concentration profile are
\begin{subequations}\label{Eq:quasi1D2D-vg_smallDa_Kelvin}
\begin{equation}\label{Eq:quasi1D2D-vg_smallDa_Kelvin1}
v_{\mathrm{g,int}}=\frac{\alpha_\rho k_{\mathrm{ev}}}{\rho_{\mathrm{l0}}} \big[c_{\mathrm{sat}}^{\mathrm{eq,lin}}(R)-c_\infty\big]\big[1+O(\mathrm{Da})\big],
\end{equation}
\begin{equation}\label{Eq:quasi1D2D-vg_smallDa_Kelvin2}
J_{\mathrm{ev}}=\frac{\rho_{\mathrm{l0}}}{\alpha_\rho}v_{\mathrm{g,int}}=k_{\mathrm{ev}} \big[c_{\mathrm{sat}}^{\mathrm{eq,lin}}(R)-c_\infty\big]\big[1+O(\mathrm{Da})\big],
\end{equation}
\begin{equation}\label{Eq:quasi1D2D-vg_smallDa_Kelvin3}
c(r)=c_\infty+\mathrm{Da}\big[c_{\mathrm{sat}}^{\mathrm{eq,lin}}(R)-c_\infty\big](1-c_\infty) \frac{\ln(R_{\mathrm e}/r)}{\ln(R_{\mathrm e}/R)}+O(\mathrm{Da}^2).
\end{equation}
\end{subequations}
The radius evolution follows from Eq.~\eqref{Eq:quasi1D2D-BC3}:
\begin{equation}\label{Eq:quasi1D2D-R_smallDa_Kelvin}
\frac{dR}{dt}\approx -\frac{k_{\mathrm{ev}}}{\rho_{\mathrm{l0}}} \left[c_{\mathrm{sat}}^{\mathrm{eq,lin}}(R)-c_\infty\right]= -\frac{k_{\mathrm{ev}}c_{\mathrm{sat}}}{\rho_{\mathrm{l0}}} \left(1-\mathcal H+\frac{\ell_{\mathrm K}}{R}\right).
\end{equation} 
When $\mathrm{Ke}_c(R)\ll1$ throughout the radius interval considered, the curvature correction to the concentration driving is negligible, and the radius evolution reduces to an approximately linear law:
\begin{equation}\label{Eq:AppB-CylinderKineticDry}
R(t)\approx R_0- k_{\mathrm{ev}} \rho_{\mathrm{l0}}^{-1}c_{\mathrm{sat}}(1-\mathcal H)\,t.   
\end{equation}
In the joint limits $\mathrm{Da}\ll1$ and $\mathrm{Ke}_c(R)\gg1$, the curvature term dominates
Eq.~\eqref{Eq:quasi1D2D-R_smallDa_Kelvin}. Multiplying by $R$ and integrating gives 
\begin{equation}\label{Eq:AppB-CylinderKineticCurvature}
R_0^2-R^2\simeq \frac{2k_{\mathrm{ev}}c_{\mathrm{sat}}\ell_{\mathrm K}} {\rho_{\mathrm{l0}}}\,t.
\end{equation}
\end{itemize}

For each limiting radius law summarized in Table~\ref{Tab:CylindricalLaws}, the corresponding kinetic or diffusion limit
($\mathrm{Da}\ll1$ or $\mathrm{Da}\gg1$) and drying or curvature limit ($\mathrm{Ke}_c\ll1$ or $\mathrm{Ke}_c\gg1$) must hold throughout the radius interval used. The diffusion-controlled
$F_2$ and $F_3$ coefficients in Table~\ref{Tab:CylindricalLaws}
additionally use the dilute-vapor limit. If the affine curvature law
is interpreted as a linearization of the physical exponential Kelvin
law, $|\ell_{\mathrm K}/R|\ll1$ is an additional requirement; it is
not required when the affine law is the prescribed constitutive law.

For finite $\mathrm{Da}$, the radius is instead obtained by integrating
the kinematic condition with the instantaneous evaporation mass flux:
\begin{equation}\label{Eq:AppB-CylinderRadiusQuadrature}
\begin{aligned}
t&=\alpha_\rho\int_R^{R_0}\frac{dr}{v_{\mathrm{g,int}}(r)}
 =\rho_{\mathrm{l0}}\int_R^{R_0}\frac{dr}{J_{\mathrm{ev}}(r)}\\
&\simeq\frac{\rho_{\mathrm{l0}}}{c_{\mathrm{sat}}}
\int_R^{R_0}
\frac{k_{\mathrm{ev}}^{-1}
 +r\ln(R_{\mathrm e}/r)/(\rho_{\mathrm{g0}}D_{\mathrm v})}
 {1-\mathcal H+\ell_{\mathrm K}/r}\,dr.
\end{aligned}
\end{equation}
In the first line, $J_{\mathrm{ev}}(r)$ and $v_{\mathrm{g,int}}(r)$
are evaluated for a droplet of radius $r$ using
Eq.~\eqref{Eq:AppB-CylinderTransport} or, equivalently,
Eq.~\eqref{Eq:quasi1D2D-BC1b}. This is the full quasi-steady SI
reference. The second line follows from
Eq.~\eqref{Eq:AppB-CylinderResistances} in the dilute-vapor limit
and is the quadrature of Eq.~\eqref{Eq:AppB-CylinderDiluteRadiusODE}.

As in Sec.~\ref{Sec:1D}, an interpolation that matches the leading kinetic and diffusion limits at fixed $R$ is
\begin{equation}\label{Eq:quasi1D2D-PeInterp}
\mathrm{Pe}\approx
\ln\!\left[
1+\frac{{\alpha_\rho}(1+\alpha_\rho)^{-1} \,{\mathcal B}_{\mathrm{M}}^{\mathrm{eq}}(R)}{1+ \mathrm{Da}^{-1}\,(1-c_{\mathrm {sat}}^{\mathrm {eq,lin}}(R))^{-1}}
\right],
\end{equation}
This expression matches the leading-order limits as $\mathrm{Da}\to0$ and $\mathrm{Da}\to\infty$ at fixed $R$. The finite-parameter SI reference curves use the implicit transport equation~\eqref{Eq:quasi1D2D-BC1b} rather than this interpolation.
Furthermore, if $\alpha_\rho(1+\alpha_\rho)^{-1}{\mathcal B}_{\mathrm{M}}^{\mathrm{eq}} \ll 1$, the interpolation~\eqref{Eq:quasi1D2D-PeInterp} is simplified and gives 
\begin{equation}\label{Eq:quasi1D2D-vgInterp}
v_{\mathrm{g,int}}
\approx
\frac{{\alpha_\rho} D_{\mathrm{v}}\,{\mathcal B}_{\mathrm{M}}^{\mathrm{eq}}(R)}{({1+\alpha_\rho})\left[R\ln(R_{\mathrm{e}}/R)+\ell_*(R)\right]},
\qquad
\ell_*(R)\equiv \frac{\rho_{\mathrm{g0}}D_{\mathrm{v}}}{k_{\mathrm{ev}}[\,1-c_{\mathrm {sat}}^{\mathrm {eq,lin}}(R)\,]}.
\end{equation}
Here, $\ell_*(R)$ is the kinetic length, whose curvature dependence enters through $c_{\mathrm{sat}}^{\mathrm{eq,lin}}(R)$. The full quasi-steady reference is given by the first line of Eq.~\eqref{Eq:AppB-CylinderRadiusQuadrature}. The small-Spalding-number interpolation instead gives
\[
t\simeq\frac{1+\alpha_\rho}{D_{\mathrm v}}
\int_R^{R_0}
\frac{r\ln(R_{\mathrm e}/r)+\ell_*(r)}
{\mathcal B_{\mathrm M}^{\mathrm{eq}}(r)}\,dr.
\]
In the dilute-vapor limit, this reduces to the second line of Eq.~\eqref{Eq:AppB-CylinderRadiusQuadrature}. When $\ell_{\mathrm K}=0$, $\mathcal B_{\mathrm M}^{\mathrm{eq}}=\mathcal B_{\mathrm M}$ and $\ell_*$ are independent of $R$, and the integral gives
\begin{equation}\label{Eq:quasi1D2D-RInterpLaw}
\frac{R^2}{2}\ln\!\left(\frac{R_{\mathrm e}}{R}\right)+\frac{R^2}{4}+\ell_*R \simeq \frac{R_0^2}{2}\ln\!\left(\frac{R_{\mathrm e}}{R_0}\right)+\frac{R_0^2}{4}+\ell_*R_0 -\frac{D_{\mathrm v}\mathcal B_{\mathrm M}} {1+\alpha_\rho}\,t.
\end{equation}
This relation gives the kinetic limit when $R\ln(R_{\mathrm e}/R)\ll\ell_*$ and the diffusion-limited, logarithmically corrected $R^2$ law when $R\ln(R_{\mathrm e}/R)\gg\ell_*$.

Finally, the effect of decreasing gas diffusion resistance can be
distinguished from the effect of increasing curvature during shrinkage.
At fixed material parameters, $k_{\mathrm{ev}}$, and total concentration
difference $c_{\mathrm{sat}}^{\mathrm{eq,lin}}-c_\infty$,
logarithmic differentiation of Eq.~\eqref{Eq:AppB-CylinderResistances}
gives
\begin{equation}\label{Eq:AppB-CylinderGasSensitivity}
\left.\frac{\partial\ln J_{\mathrm{ev}}}{\partial\ln H_{\mathrm g}}
\right|_{c_{\mathrm{sat}}^{\mathrm{eq,lin}}-c_\infty,\,k_{\mathrm{ev}}}
\simeq-\frac{\mathrm{Da}}{1+\mathrm{Da}}.
\end{equation}
This partial derivative becomes small for $\mathrm{Da}\ll1$.
Along a shrinking cylindrical droplet, however, the concentration
difference also changes through the curvature contribution
$c_{\mathrm{sat}}\ell_{\mathrm K}/R$.
At fixed $R_{\mathrm e}$, $k_{\mathrm{ev}}$, $c_{\mathrm{sat}}$,
$\mathcal H$, and $\ell_{\mathrm K}$, using
$d\ln H_{\mathrm g}/d\ln R=1-1/\ln(R_{\mathrm e}/R)$ gives
\begin{equation}\label{Eq:AppB-CylinderRadiusSensitivity}
\frac{d\ln J_{\mathrm{ev}}}{d\ln R}
\simeq-\frac{\mathrm{Ke}_c}{1+\mathrm{Ke}_c}
-\frac{\mathrm{Da}}{1+\mathrm{Da}}
 \left[1-\frac{1}{\ln(R_{\mathrm e}/R)}\right].
\end{equation}
Thus, for $\mathrm{Da}\ll1$ and $\mathrm{Ke}_c\gg1$,
$J_{\mathrm{ev}}\propto R^{-1}$ to leading order even though
its sensitivity to gas diffusion resistance is small. For
$R<R_{\mathrm e}/e$, decreasing gas diffusion resistance and
increasing curvature both increase $J_{\mathrm{ev}}$ during shrinkage.
When $\ell_{\mathrm K}=0$, the mass flux per unit interfacial area
still increases in this interval, but the total evaporation mass-loss
rate per unit axial length, $2\pi R J_{\mathrm{ev}}$, decreases:
\begin{equation}\label{Eq:AppB-CylinderTotalLossSlope}
\frac{d\ln(2\pi R J_{\mathrm{ev}})}{d\ln R}
\simeq\frac{1+\mathrm{Da}/\ln(R_{\mathrm e}/R)}{1+\mathrm{Da}}>0.
\end{equation}
The same sign holds for the full SI relation, without the dilute
approximation. At fixed ambient and material parameters with
$\ell_{\mathrm K}=0$, implicit differentiation of
Eq.~\eqref{Eq:AppB-CylinderTransport} gives
$-1<\partial\ln J_{\mathrm{ev}}/\partial\ln H_{\mathrm g}<0$
for finite positive $k_{\mathrm{ev}}$, because its gas-transport
side increases with $c_{\mathrm{int}}$. Since
$0<d\ln H_{\mathrm g}/d\ln R<1$ for $R<R_{\mathrm e}/e$,
it follows that $d\ln(RJ_{\mathrm{ev}})/d\ln R>0$.

 
\bibliography{references}

\end{document}